\documentclass[11pt,a4paper]{article}
\usepackage[left=27mm,right=27mm,top=24mm,bottom=27mm]{geometry}
\usepackage{amsmath,amsthm,amssymb,graphicx,booktabs,needspace}
\usepackage[authoryear,round]{natbib}

\usepackage[hidelinks,pdfencoding=auto,bookmarksnumbered=true]{hyperref}
\hypersetup{pdftitle={Loops, cusps and minimum peak specific charge for circular orbit reversal in a corotating dipole field},
pdfauthor={Nahiz Hestaphin},pdfsubject={Celestial mechanics and dynamical astronomy},
pdfkeywords={Lorentz force, charged particles, orbit reversal, optimal control, interval analysis}}
\newtheorem{theorem}{Theorem}[section]
\newtheorem{proposition}[theorem]{Proposition}

\theoremstyle{definition}
\newtheorem{definition}[theorem]{Definition}
\newcommand{\dd}{\mathrm{d}}
\newcommand{\Bmin}{B_0}
\newcommand{\Bin}{B_i}
\newcommand{\Bd}{B_{\mathrm L}}
\newcommand{\Haz}{H_Z}
\newcommand{\Tmin}{T_{\mathrm{kin}}}
\newcommand{\Tleg}{\mathcal{T}}
\newcommand{\cunit}{\mathrm{C\,kg^{-1}}}
\newcommand{\Bdir}{B_{\mathrm D}}

\newcommand{\zenododoi}{10.5281/zenodo.25705071}
\newcommand{\archive}{\href{https://doi.org/\zenododoi}{\nolinkurl{https://doi.org/10.5281/zenodo.25705071}}}
\begin{document}
\begingroup
\centering
{\LARGE\bfseries Loops, cusps and minimum peak specific charge\\[3pt]for circular orbit reversal in a corotating dipole field\par}
\vspace{12pt}
{\large Nahiz Hestaphin\textsuperscript{1,2,*}\par}
\vspace{6pt}
{\small
\textsuperscript{1}Yusuf Hamied Department of Chemistry, University of Cambridge,\\
Lensfield Road, Cambridge CB2 1EW, UK\\[2pt]
\textsuperscript{2}Department of Physics and Astronomy, The University of Manchester,\\
Manchester M13 9PL, UK\\[3pt]
\textsuperscript{*}Corresponding author\quad \href{mailto:zh389@cantab.ac.uk}{\texttt{zh389@cantab.ac.uk}}\par}
\endgroup

\begin{abstract}
A particle can reverse its azimuthal motion without having the velocity required for a retrograde circular orbit. We ask when an initially prograde particle can reach the exact retrograde Kepler state by varying its specific charge in an aligned corotating dipole field. The mechanical Jacobi integral fixes the target radius. A finite transfer exists precisely when this circle is accessible and the initial circle lies inside synchronous orbit. On each radial leg, specific charge is proportional to the slope of angular momentum against reciprocal radius. A triangular region in this plane yields a sharp lower bound on peak charge for paths that stay at or outside the target radius, with any finite number of radial reversals. An outward loop or an upper cusp preserves the minimum. A lower cusp requires a strict local acceleration inequality. For an inward loop with one radial minimum we derive a necessary and sufficient angular closure test. Analytic comparisons and interval bounds give all four time--charge relations for a reference pair. They distinguish loss of reflection symmetry from loss of a fastest transverse loop. On specified ranges of initial radius, an intermediate turn outperforms both endpoint choices.
\end{abstract}

\section{Introduction}\label{sec:intro}

Suppose a charged particle reaches the bottom of a small loop and its charge is removed. Its radial velocity already vanishes there. Will it stay on the circle through that point? Only one retrograde tangential velocity will give a circular orbit. Removing the charge preserves the velocity, so the preceding charged flight must supply both the direction and the speed. A second question arises if the loop itself matters. Release at the bottom interrupts the path before its returning side has been flown.

The distinction arises naturally in studies of charged circumplanetary grains. In an aligned dipole, the joint effects of gravity and corotation can be examined through a radial potential \citep{HoranyiBurns1991,Schaffer1994} or the generalized St\"ormer problem \citep{Dullin2002}. Epicyclic motion, turning radii and stability have been studied for grains launched near Kepler speed \citep{Mitchell2003,Jontof2012}. Passage through a shadow can change a grain's charge and hence its orbital evolution \citep{HoranyiBurns1991,Hamilton1993}. A grain's charging history depends on its plasma and radiation environment \citep{Horanyi2016}. Allowing all bounded charging histories gives a way to obtain lower bounds against which a specified charging model can be tested.

A related line of work treats charge as a control variable. Examples include Jovian insertion \citep{Atchison2009}, propellantless capture \citep{Gangestad2011}, the evolution of orbital elements \citep{Gangestad2010} and control at the two extreme charge values \citep{Streetman2010}. \citet{Zhang2015} studied time-optimal transfers between libration points in a Jovian model. More recent studies examine orbital stabilization under a varying charge \citep{Klyushin2025a} and relative motion with a harmonic charging law \citep{Klyushin2025b}. Here the endpoints are oppositely directed circular orbits. We minimize the largest absolute specific charge over the entire flight. The terminal longitude is free, and the number of radial excursions is finite but has no prescribed upper bound.

Three observations determine the order of the analysis. First, a change of sign of angular momentum is a local event, whereas a loop requires the path to revisit a point. We therefore specify the geometry before optimizing it (Section~\ref{sec:geometry}). Second, the electric work and the magnetic torque are related. Their relation selects the target circle and reveals a barrier to reaching it (Section~\ref{sec:reach}). Third, a radial excursion changes the angular momentum by an amount that depends on its charge and radial span. This raises the possibility of accumulating many small changes at progressively lower peak charge. Section~\ref{sec:control} establishes the exact limit of this strategy.

A time limit introduces a further distinction. For the reference pair, an outward loop and an upper cusp have the same peak infimum at a deadline of 150 min. Only the cusp attains it. Sections~\ref{sec:time} and~\ref{sec:looplow} derive the time bounds and explain this example. Sections~\ref{sec:critical} and~\ref{sec:competition} then ask which changes reflect the geometry of a particular loop and which change the fastest route.

The reachability and unrestricted-time results apply to the full family of admissible initial circles. The complete deadline curves refer to one specified pair. Comparisons between competing routes at varying initial radius have the more restricted domains given in Section~\ref{sec:competition}. We distinguish analytic deductions, inequalities verified by interval arithmetic and numerical illustrations throughout. The supplementary material contains the detailed comparisons, identified as Notes I--X.

\section{Dynamics and the geometry of a reversal}\label{sec:geometry}
\subsection{Forces, mechanical invariants and admissible histories}

The charge history changes the electromagnetic acceleration. To identify the quantities that this freedom leaves fixed, we first write the torque and power in the same inertial frame. A dot denotes differentiation with respect to physical time.

Consider an equatorial point particle of fixed mass in a central gravitational field with parameter $\mu>0$. Let $\boldsymbol\Omega=\Omega\mathbf e_z$ with $\Omega>0$, $\mathbf B=(D/r^3)\mathbf e_z$ and $\mathbf E=-(\boldsymbol\Omega\times\mathbf r)\times\mathbf B$. Choose $D>0$. Reversing $D$ reverses all quoted charge signs. The specific charge $\alpha=Q/M$ is a bounded control. Changing it gives no mechanical impulse. We neglect the dynamics of charging, dissipation and back reaction. The longitude $\theta$ is inertial and is accumulated continuously. With $h=r^2\dot\theta$ and $v_r=\dot r$,
\begin{align}
 \dot r &=v_r, &\dot\theta&= h/r^2,\nonumber\\
 \dot v_r&=\frac{h^2}{r^3}-\frac{\mu}{r^2}
   +\frac{\alpha D}{r^3}\left(\frac{h}{r}-\Omega r\right),
 &\dot h&=-\frac{\alpha D}{r^2}v_r. \label{eq:motion}
\end{align}
For $\varepsilon=(v_r^2+h^2/r^2)/2-\mu/r$, substitution gives $\dot\varepsilon=\Omega\dot h$. Hence
\begin{equation}
 \mathcal J=\varepsilon-\Omega h=\mathrm{const},\qquad
 \dd h=\alpha D\,\dd(1/r). \label{eq:invariants}
\end{equation}
The magnetic force is perpendicular to the instantaneous velocity. The electric work per unit time and mass is $-\alpha D\Omega v_r/r^2$, exactly $\Omega$ times the axial torque per unit mass. Neither expression contains $\dot\alpha$. Integration through a switch therefore preserves both relations in Eq.~\eqref{eq:invariants} as long as the velocity is continuous. The first relation constrains the endpoints. The second constrains the path between them. In particular, remaining at one radius cannot change $h$. Reversing the radial motion and reversing the charge together allows successive changes in $h$ to add.

\paragraph{Admissible motion.}
A \emph{radial stop} is an instant with $v_r=0$. A \emph{turn} is a stop at which the sign of $v_r$ changes. A \emph{leg} is a piece of the flight between successive stops on which $r$ varies monotonically. We call a constant-radius interval a \emph{dwell}. It must satisfy the radial equation throughout.

On regular legs we allow bounded measurable controls of either sign, including zero. The number of radial turns and isolated zero-speed contacts is finite on each flight, with no uniform upper bound. This excludes an accumulation of radial turns in finite time. The number of charge switches is unrestricted. The terminal longitude is free. Both the initial prograde and final retrograde circles are neutral Kepler orbits. We end the transfer at the designated neutralization. An earlier charged visit to the same radius and velocity is allowed. We will identify where this choice affects the construction.

\subsection{Radial turns, loops and cusps}

\begin{figure}[tb]
\centering
\includegraphics[width=.91\linewidth]{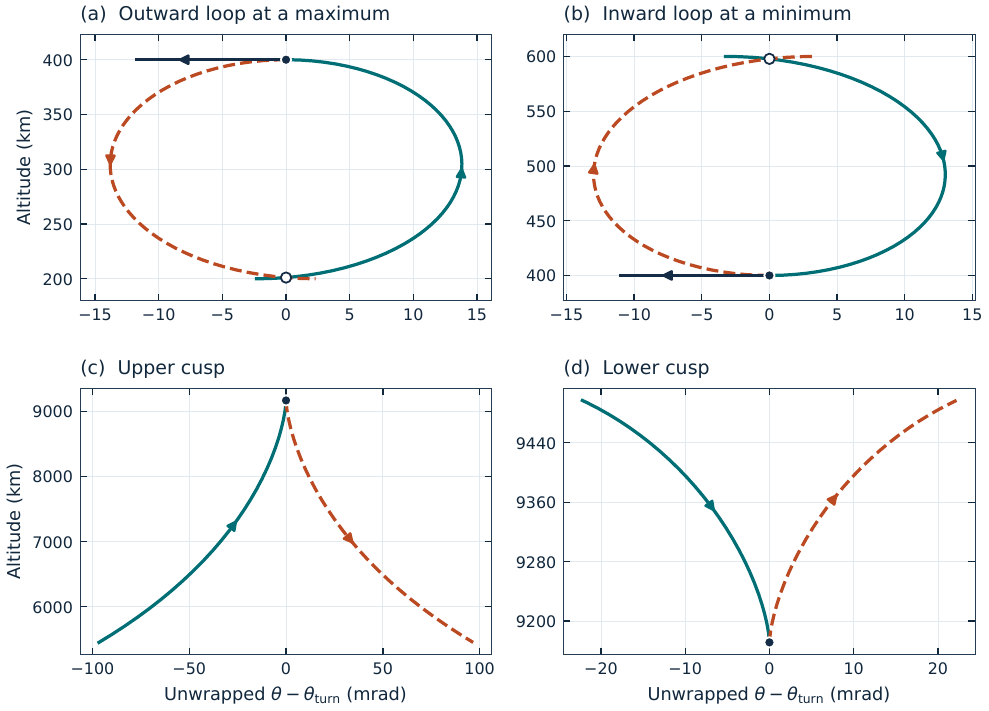}
\caption{Four events in the inertial longitude--altitude plane for the reference pair of Section~\ref{sec:case}. Arrows indicate increasing time. A solid incoming arc and a dashed outgoing arc meet at a filled point. In (a) and (b), continued charging gives the returning arc and a transverse intersection (open circle). Neutralization gives the horizontal circular arc instead. In (c) and (d) both velocity components vanish at the filled point. The panels use different scales. Slopes in the panels cannot be compared as physical angles.}\label{fig:events}
\end{figure}

A vanishing angular momentum gives a radial tangent when $v_r\ne0$ and instantaneous rest when $v_r=0$. Neither condition alone identifies a loop. For a self-intersection one must compare two visits. We record the \emph{unwrapped longitude}, the continuous integral of $\dot\theta$ without reduction modulo $2\pi$. This convention excludes closure by an extra revolution. In Fig.~\ref{fig:events} the vertical coordinate increases outwards. Moving to the right indicates prograde motion and moving to the left indicates retrograde motion.

\begin{definition}\label{def:loop}
A loop has two visits to the same $(\theta,r)$ with nonzero radial velocities of opposite signs and nonparallel tangent lines. The two portions between the crossing and the turn are called flanks. Between the visits there are two radially monotone flanks joined at one radial extremum with $h<0$. An \emph{outward} (positive) loop has a maximum of $r$ and an \emph{inward} (negative) loop a minimum. A stop without reversal or an admissible dwell is compatible with weak monotonicity on a flank. Additional turns outside the designated loop are unrestricted. We call the intersection \emph{transverse} when the two velocity vectors are linearly independent.
\end{definition}

\begin{definition}
An ordinary cusp has $h=v_r=0$, a nonzero constant charge in a neighbourhood of the event and prograde motion on both adjacent arcs. An \emph{upper} (positive) cusp has a radial maximum and a \emph{lower} (negative) cusp a radial minimum. Both arcs must be traversed.
\end{definition}

The crossing in panels (a) and (b) can be checked by finding a common altitude and reading off the two longitudes. The horizontal tangent at the turn means that only the radial velocity vanishes. In the lower panels the particle comes momentarily to rest. The following expansion distinguishes a genuine cusp from a particle that stays at rest.

The adjectives refer to the event geometry. The charge may have either sign elsewhere. At rest the invariant fixes a single radius. For $\Delta=t-t_*$, Eq.~\eqref{eq:motion} and the locally constant charge give
\begin{align}
 r_*&=-\mu/\mathcal J,\qquad
 a_*=\ddot r_*=-\frac{\mu+\alpha_*D\Omega}{r_*^2},\nonumber\\
 r-r_*&=\tfrac12a_*\Delta^2+O(\Delta^4),\qquad
 \theta-\theta_*=-\frac{\alpha_*D a_*}{6r_*^4}\Delta^3+O(\Delta^5).
 \label{eq:cusp}
\end{align}
Indeed $h=\alpha_*D(1/r-1/r_*)$ locally, and the radial equation is autonomous in $r$. The two expansions describe a semicubical cusp when $\alpha_*D a_*\ne0$. The prograde-flank condition gives $\alpha_*D>0$ for an upper cusp and $\alpha_*D<-\mu/\Omega$ for a lower cusp. Equality in the latter condition gives a stationary solution. A cusp can separate a smooth prograde turn from a turn with local retrograde motion. A different loss of a loop occurs when its crossing becomes tangential while the angular momentum at the turn remains negative.

For a neutral prograde start at $r_i$, set $n_i=\sqrt{\mu/r_i^3}$ and $\eta=\Omega/n_i$. If a single constant charge is used from departure to a cusp, Eq.~\eqref{eq:invariants} requires
\begin{equation}
 \frac{r_*}{r_i}=\frac{2}{1+2\eta},\qquad
 \frac{\alpha_*D}{\sqrt{\mu r_i^3}}=\frac{2}{1-2\eta}.
 \label{eq:onechargecusp}
\end{equation}
The candidate has the upper sign for $0<\eta<1/2$ and the lower sign for $1/2<\eta<1$. At $\eta=1/2$ no finite constant charge can change $h$ at that same radius. In using a turning-point equation one must also check access to the proposed root along the flight path.

These local conditions leave two questions open. Does the prescribed retrograde orbit have the correct value of $\mathcal J$? If it does, can every intermediate radius actually be reached? We address them in that order.

\section{Which circles can be connected?}\label{sec:reach}

\subsection{The paired circles and the admissible region}

We use the word \emph{release} for switching the charge to zero. At release the particle must already have the required Keplerian velocity. The energy of a neutral circle is $-\mu/(2r)$ for either sense of motion, whereas the sign of $h$ changes with the sense of motion.

The initial state has $h_i=\sqrt{\mu r_i}$ and the requested neutral retrograde circle has $h_f=-\sqrt{\mu r_f}$. Equating their Jacobi integrals gives
\begin{equation}
 -\frac{\mu}{2r_i}-\Omega\sqrt{\mu r_i}
 =-\frac{\mu}{2r_f}+\Omega\sqrt{\mu r_f},\quad
 q=\sqrt{\frac{r_f}{r_i}}=\frac{2}{1+\sqrt{1+8\eta}},\quad
 1-q=2\eta q^2. \label{eq:pair}
\end{equation}
The ratio $\eta$ compares the angular velocity of corotation with the initial mean motion. Equation~\eqref{eq:pair} gives a smaller final radius even if the particle first moves outwards. The loss of mechanical energy is fixed by the required change of angular momentum. The timing and magnitude of the individual charges remain free.

Let $R_{\min}$ denote the smallest permitted radius and assume $R_{\min}\le r_f$. We first retain this freedom to allow approaches from below $r_f$. Use the target radius as the length scale and set
\begin{align}
 t_0&=\sqrt{r_f^3/\mu},\quad \tau=t/t_0,\quad
 u=r_f/r,\quad w=v_r\sqrt{r_f/\mu},\quad j=h/\sqrt{\mu r_f},\nonumber\\
 s&=q^2,\quad k=\Omega t_0=\eta q^3=q(1-q)/2,\quad
 \lambda=-2\mathcal J r_f/\mu=1-2k,\quad z=\lambda/2, \nonumber\\
 b&=\frac{\alpha D}{\sqrt{\mu r_f^3}},\qquad
 \sigma=\frac{\sqrt{\mu r_f^3}}{|D|},\qquad
 |b|\le B,\qquad A=\sigma B. \label{eq:units}
\end{align}
Here $B$ denotes a dimensionless bound on the control, and $A$ the corresponding dimensional peak allowance. With primes denoting differentiation with respect to $\tau$, the equations become
\begin{align}
 u'&=-u^2w,\qquad j'=b u',\qquad \theta'=u^2j,\nonumber\\
 w^2&=F(u,j)=2u-\lambda+2kj-u^2j^2
 =W(u)-u^2[j-c(u)]^2,\label{eq:F}\\
 c(u)&=k/u^2,\qquad W(u)=2u-\lambda+k^2/u^2.\nonumber
\end{align}
Each radial leg is a graph with $|\dd j/\dd u|\le B$. Conversely, an absolutely continuous graph satisfying this bound, with $F>0$ inside and integrable travel time, reconstructs a leg by Eq.~\eqref{eq:F}. At an endpoint of zero radial speed a simple root gives a regular finite-time arrival or departure. One may differentiate $w^2=F$ in the open leg to recover the acceleration equation.

Write $P=c+\sqrt W/u$, $N=c-\sqrt W/u$ for the two zero-radial-speed boundaries, and $P_v=(v,P(v))$, $N_v=(v,N(v))$. Part of $N$ is prograde. The initial, terminal, upper target and rest states are respectively
\begin{equation}
 S=(s,1/q),\qquad G=N_1=(1,-1),\qquad
 U=P_1=(1,1+2k),\qquad Z=N_z=(z,0).
 \label{eq:states}
\end{equation}
A path through $U$ is still prograde. Merely reaching $r_f$ does not complete the transfer.

\paragraph{Reading the reduced state plane.}
The horizontal axis $u$ increases as the particle moves inwards. Each monotone leg has one graph $j(u)$, and different legs can have different graphs above the same $u$. The magnitude of the slope gives the charge requirement. At fixed $u$, the vertical distance to the centre $c$ controls the radial speed. The boundary curves $P$ and $N$ are the two roots of $F=0$, and $W$ is the greatest allowed squared radial speed. The sign of the radial velocity and the accumulated longitude must be recovered along the leg. Thus an intersection of graphs in this reduced plane does not by itself indicate an intersection in physical space.

\begin{figure}[htbp]
\centering
\includegraphics[width=.98\linewidth]{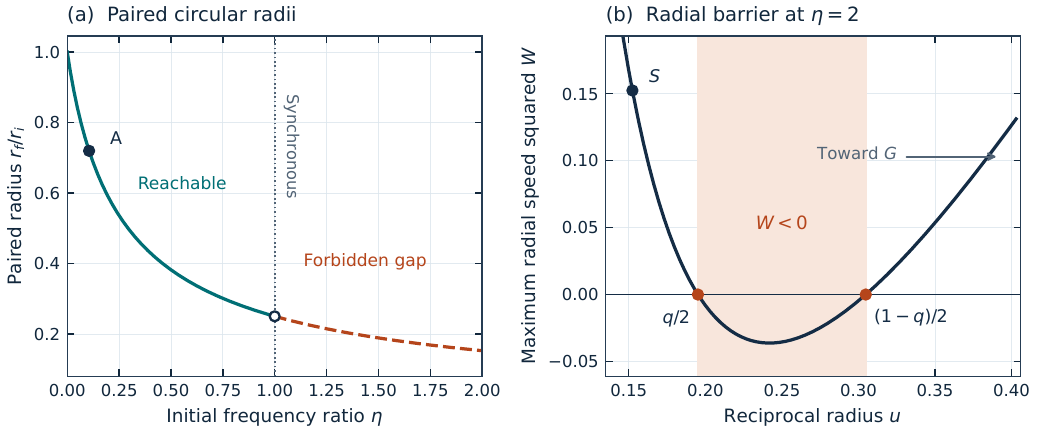}
\caption{Pairing and radial accessibility. (a) The positive solution of Eq.~\eqref{eq:pair} is plotted against the initial frequency ratio. The filled point locates case A, the open point the synchronous orbit. The dashed part satisfies the endpoint equation but is inaccessible. (b) For $\eta=2$ a flight from $S$ towards $G$ would have to cross the shaded interval where $W<0$. Only the part of the radial range near the barrier is shown.}\label{fig:pairing}
\end{figure}

Figure~\ref{fig:pairing} shows why the algebraic pairing is only the first test. A negative value of $W$ excludes \emph{every} angular momentum at that radius, independently of the control bound.

\begin{theorem}[Circular reachability]\label{th:pair}
For $\Omega>0$ a finite-time, finite-peak transfer between the specified neutral circles exists if and only if Eq.~\eqref{eq:pair} holds, $R_{\min}\le r_f$ and $0<\eta<1$.
\end{theorem}
\begin{proof}
The factorization
\begin{equation}
 u^2W=2(u+k)(u-q/2)\bigl(u-(1-q)/2\bigr)
 \label{eq:barrier}
\end{equation}
separates two components when $\eta>1$, since $s<q/2<(1-q)/2<1$. Traversing the intervening region would require $W<0$. At $\eta=1$ the initial synchronous circular state has zero velocity relative to the field. The same circular solution persists under every bounded control. Local uniqueness of Eq.~\eqref{eq:motion} rules out departure.

For $0<\eta<1$, put $\ell=q/2$. Then $1/4<\ell<1/2$, $s>\ell$, $k=\ell(1-2\ell)<1/8$, and $S=P_s$. In the component $u\ge\ell$ the chord $SG$ is
\begin{equation}
 b_{\rm dir}=-\frac1{2k},\qquad
 \alpha_{\rm dir}=-\frac{\mu}{2D\Omega},\qquad
 j(u)=\frac{\lambda-u}{2k}. \label{eq:direct}
\end{equation}
On it $F=u[1-u(\lambda-u)^2/(4k^2)]$. Since $s>\lambda/3$, $\sqrt u(\lambda-u)$ decreases strictly from $2k$ to $-2k$ on $[s,1]$. Both roots are simple and $F>0$ between them. The particle descends to $G$ and can be neutralized there.
\end{proof}

With our field orientation the parameter of \citet{Jontof2012} is $L_*=-\alpha\Omega D/\mu$. Equation~\eqref{eq:direct} corresponds to $L_*=1/2$ and gives $v_r^2+(h/r)^2=\mu/r$ throughout the flight. The specific charge in Eq.~\eqref{eq:direct} is also forced by the two endpoint values if the charge is constant. More generally every monotonically descending transfer satisfies $B\ge (1+1/q)/(1-s)=1/(2k)$. Allowing radial reversals changes this bound.

The direct chord solves the endpoint problem without a radial reversal. Continuing the same charge beyond $G$ gives a returning branch. To test whether these two branches cross, we need an angular integral in addition to the radial graph.

\subsection{Angular closure and the direct inward loop}

For a radial leg define the dimensional time and signed angle
\begin{equation}
 T[j]=t_0\int\frac{|\dd u|}{u^2\sqrt{F(u,j)}},\qquad
 \Theta[j]=\int g(u,j)|\dd u|,\qquad
 g(u,j)=\frac{j}{\sqrt{F(u,j)}}. \label{eq:integrals}
\end{equation}
The unsigned radial differential preserves the sign of the angular motion on the return leg. If $x$ is the common crossing coordinate and $y$ the turn, and there is no dwell, closure and transversality read
\begin{equation}
 \int_{\min(x,y)}^{\max(x,y)}
  \bigl[g(u,j_1(u))+g(u,j_2(u))\bigr]\,\dd u=0,\qquad
 g(x,j_1(x))+g(x,j_2(x))\ne0. \label{eq:closure}
\end{equation}
The second condition follows from differentiating the angular separation with respect to the common crossing radius. A dwell of length $\Delta\tau$ adds $y^2j(y)\Delta\tau$ to the angular balance. It requires a control that maintains radial equilibrium.

The direct chord actually produces an inward loop if its charge is retained. To see this, set $\rho=r/r_i$, $d=q^2/(1-q)^2>1$ and $J_i=h/\sqrt{\mu r_i}=1-(1/\rho-1)/(2\eta)$. Then
\begin{equation}
 \frac{r_i v_r^2}{\mu}=\frac{(1-\rho)(\rho-s)(d-\rho)}{\rho^4},\quad
 \Theta_{\rm dir}=2\int_0^{\pi/2}\frac{J_i(\rho)}{\sqrt{d-\rho}}\,\dd t,
 \quad \rho=s+(1-s)\sin^2 t. \label{eq:directangle}
\end{equation}
Both factors in the integrand are increasing, and $\int_0^{\pi/2}J_i(\rho)\,\dd t=\pi(1-q)/2>0$. Their covariance under uniform measure is positive, so $\Theta_{\rm dir}>0$. As $j$ changes sign exactly once, the angle from a variable point on the incoming leg to $G$ is negative close to $G$ and vanishes once in the prograde interior. The identical return graph doubles this integral. Its zero is a transverse crossing by Eq.~\eqref{eq:closure}.

\begin{figure}[htbp]
\centering
\includegraphics[width=.98\linewidth]{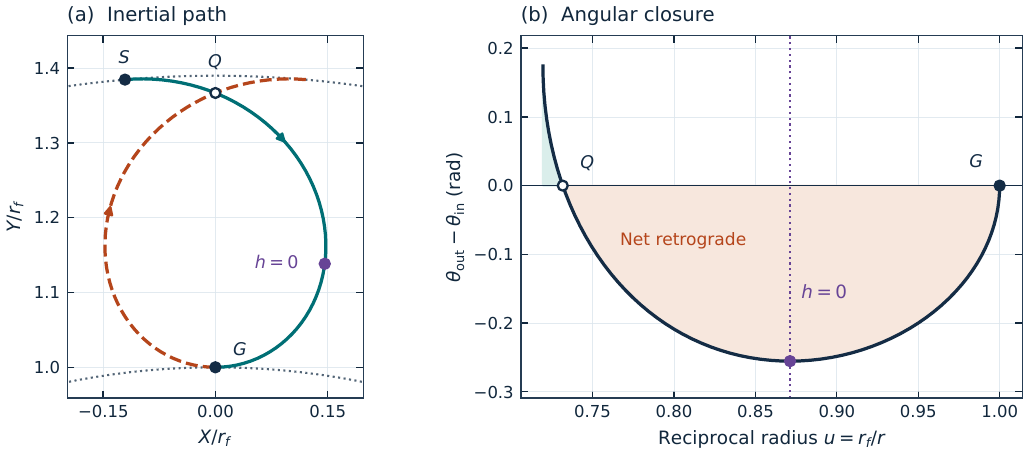}
\caption{Direct transfer and charged return for the parameters of Section~\ref{sec:case}. (a) Equal-length axes show the incoming path (solid) from $S$ to $G$ and the charged continuation (dashed). Dotted arcs are portions of the two Kepler circles. The first zero of $h$ occurs while the particle is still descending. (b) The longitude on the returning side minus that on the incoming side is evaluated at equal radii. At $Q$ it changes sign. The endpoint at $G$ is the common turn, so it does not count as a crossing.}\label{fig:direct}
\end{figure}

Figure~\ref{fig:direct} illustrates the difference between reversal, a turn and a crossing for the direct transfer in case A. The capital letters $X,Y$ in this figure denote physical lengths, with the $Y$ axis through $G$ and the $X$ axis in the local prograde direction. At a fixed radius the two longitudes are separated by twice the remaining signed angle to the turn. The zero at the turn is automatic. A second, simple zero at a regular point gives the loop.

\subsection{Neutralization at the two types of turn}\label{sec:local}

At the instant of neutralization one must have $r=r_f$, $v_r=0$ and $h=h_f$. The acceleration just before release under a constant final charge $\alpha_f$ is
\begin{equation}
 \ddot r_f^-=-\frac{\alpha_f D}{r_f^2}(n_f+\Omega),\qquad
 n_f=\sqrt{\mu/r_f^3}. \label{eq:accrelease}
\end{equation}
The charged continuation has a radial maximum for positive $\alpha_f$ and a minimum for negative $\alpha_f$. After neutralization $\ddot r_f^+=0$, and the state follows the neutral retrograde circle. In particular, a first outward excursion from $r_i$ cannot end at a maximum at $r_f<r_i$. A local maximum at $r_f$ requires earlier access to radii below $r_f$.

Suppose the last leg starts with zero radial velocity at $(r_p,h_p)$, $h_p>0$. The only possible constant specific charge is
\begin{equation}
 \alpha_f=\frac{h_f-h_p}{D(1/r_f-1/r_p)}. \label{eq:chord}
\end{equation}
The starting state must lie on the same Jacobi level. If the chord stays in $F>0$ in the open interval and has simple endpoint roots, this choice suffices. Integrating Eq.~\eqref{eq:invariants} proves that $|\alpha_f|$ is the least peak over \emph{all} monotone legs with these endpoints.

\begin{theorem}[Short terminal arcs on both sides]\label{th:short}
Fix $0<\eta<1$. Let the final prograde radial rest state be $P_x$, where $x=r_f/r_p$ is sufficiently close to, and distinct from, one. The straight segment $P_xG$ is feasible on either side of the target whenever its radial interval is allowed. Its charged continuation through $G$ has exactly one transverse crossing between the two adjacent flanks. The minimum peak for the last monotone leg satisfies
\begin{equation}
 b_x=\frac{1+P(x)}{x-1},\qquad
 A_{\rm leg}=\sigma |b_x|\sim
 \frac{2\sigma(1+k)r_f}{|r_p-r_f|}.\label{eq:asym}
\end{equation}
The outward loop corresponds to $x>1$ and the inward loop to $x<1$.
\end{theorem}
\begin{proof}
Parametrize the segment by $u=1+(x-1)t$, $j=-1+[1+P(x)]t$, $0\le t\le1$. The polynomial $F$ has the two endpoint factors $t(1-t)$. After division its quotient $Q_x(t)$ converges uniformly to $(2+2k)^2$ as $x\to1$, since $F(1,j)=(1+2k-j)(1+j)$. This proves strict positivity and simplicity for nearby $x$. Equation~\eqref{eq:chord} gives the sharp slope bound and Eq.~\eqref{eq:asym}. The same factorization gives by dominated convergence
\begin{equation}
 |b_x|\Theta[P_xG]\longrightarrow\pi k,\qquad
 |b_x|T[P_xG]/t_0\longrightarrow\pi . \label{eq:smallangle}
\end{equation}
In the angle integral the limiting numerator is $-1+(2+2k)t$ with weight $[t(1-t)]^{-1/2}$. The total angle is positive for sufficiently small spans. The unique sign change of $j$ and the symmetric charged return yield precisely one transverse zero, as for Eq.~\eqref{eq:directangle}.
\end{proof}

Both short arcs admit preparation by an initial descent. For $x>1$ descend to $P_x$ and climb to $G$, requiring $R_{\min}<r_f$. For $s<x<1$ descend to $U$, turn outwards to $P_x$ and then descend to $G$. A distinct radial minimum followed immediately by a climb cannot end at a second strict radial minimum. The intermediate maximum supplies the missing reversal. One can instead switch during descent if the preceding minimum is dispensed with.

For completeness, a prograde connection between any two of these upper boundary points can be made with a sufficiently large finite $B$. On the intervening compact interval $W>0$. Follow a straight line of slope magnitude $B$ from each endpoint towards $c$ and use $c$ in the middle. For large $B$ the lines meet $c$ before they meet each other, the endpoint roots are simple, and $|c'|<B$. The construction works in either radial direction.

At the first $G$ the particle has flown only the incoming flank. To complete the designated loop before release, keep the same charge through $G$, return to $P_x$ and continue once more to $G$. This adds exactly $2T[P_xG]$ to the flight time without changing its peak. Radial periodicity suffices because the terminal longitude is free.

\subsection{Reference circle pair and numerical tests of release}\label{sec:case}
We use a reference case, denoted A, to compare the two signs in physical units. The parameters are $\mu=398600.436\ {\rm km^3\,s^{-2}}$, $\Omega=7.292115\,10^{-5}\ {\rm s^{-1}}$, $r_f=6771\ {\rm km}$ and $D/r_f^3=30\,\mu{\rm T}$. Heights are measured above $6371\ {\rm km}$. The paired initial radius is $9409.780433\ {\rm km}$, giving $\eta=0.1054274880$, $k=0.0643522661$, $t_0=882.4911\ {\rm s}$ and $\sigma=37.7718633\ \cunit$. These numbers specify an ideal dipole test.

This scale is used for every time in minutes and every charge quoted in $\cunit$ below. For example, the direct transfer starts at about $+6.5085$ km\,s$^{-1}$ and ends at $-7.6726$ km\,s$^{-1}$ in the azimuthal direction. The increase in speed is compatible with a decrease in mechanical energy of $8.2543$ MJ\,kg$^{-1}$, because the particle has fallen deeper into the gravitational potential. The state of rest lies at $r_f/z\simeq15542$ km.

\begin{figure}[tb]
\centering
\includegraphics[width=.96\linewidth]{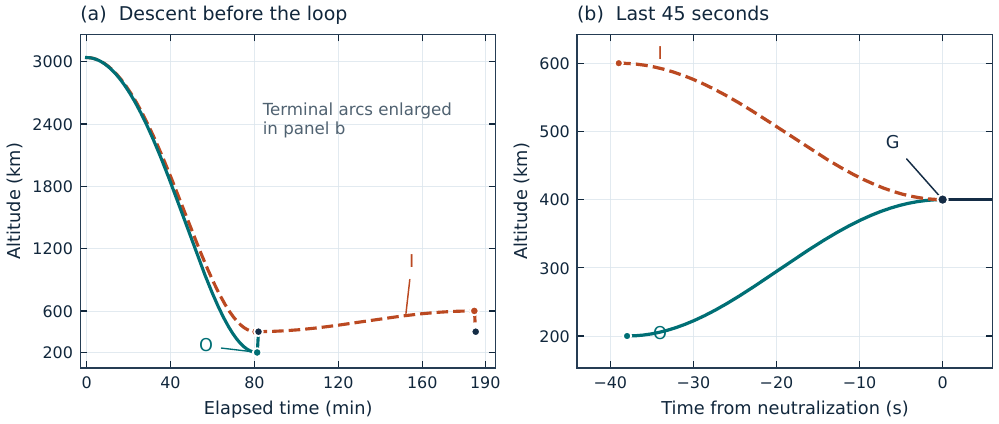}
\caption{Descent before the terminal arc in case A. Path O (solid) dips below the target and returns from below. Path I (dashed) makes an additional prograde climb and returns from above. In panel (b) time is shifted separately for each path so that the first neutralization is at zero.}\label{fig:descent}
\end{figure}

We use two preparations to isolate the sign of the terminal acceleration. In O the particle first descends below the target. In I it descends to the target radius while still prograde, then climbs before returning. In Fig.~\ref{fig:descent} the right panel resets the clock separately for each trajectory. The two similar terminal durations therefore say little about the duration of the entire transfer.

\begin{table}[tb]
\caption{Constant-charge legs ending at the retrograde circle at 400 km. Intermediate heights give the sequence of prograde zero-radial-speed states on $P$. The first time $T_1$ assumes release on the first arrival at $G$. The later time $T_{\rm full}$ includes a completed loop. $H_\times$ is the crossing height for the charged continuation.}\label{tab:release}
\centering\small\medskip
\begin{tabular}{@{}llrrrrr@{}}
\toprule
Path & Heights & $\alpha_f$ & Last leg & $T_1$ & $T_{\rm full}$ & $H_\times$\\
 & (km) & ($\cunit$) & (s) & (min) & (min) & (km)\\
\midrule
D & none       & $-293.48$  & 617.32 & 10.289 & 30.866 & 2882.22\\
O & 200        & $+2631.90$ & 37.98  & 81.937 & 83.204 & 201.09\\
I & 400, 600   & $-2812.14$ & 38.98  &185.462 &186.761 & 597.78\\
J & 200, 600   & $-2812.14$ & 38.98  &191.544 &192.844 & 597.78\\
K & 600        & $-2812.14$ & 38.98  & 80.544 & 81.843 & 597.78\\
L & 400, 8833.54 & $-120.87$ &2930.77&197.721 &295.414 &8814.95\\
\bottomrule
\end{tabular}
\end{table}

Figure~\ref{fig:descent} and Table~\ref{tab:release} compare a direct descent D with five prepared paths. In O the first specific charge is $-7.05469\ \cunit$. In I the first two values are $-6.75599$ and $-9.62009\ \cunit$. Their final half-angles are $0.00232648$ and $0.00325103$ rad. J starts with the same descent as O and ends with the same inward arc as I. At the intermediate contact in K the radial speed vanishes without a change in the direction of descent. L illustrates the effect of allowing a much wider final excursion. All tabulated final charges dominate the earlier charges in magnitude.

The leg times were first obtained by quadrature. An independent Cartesian propagation used $r_f,t_0$ as units, $u=(X^2+Y^2)^{-1/2}$ and
\begin{equation}
 X''=u^3[-X+b(Y'-kX)],\qquad
 Y''=u^3[-Y-b(X'+kY)] . \label{eq:cart}
\end{equation}
The propagator continued the numerical state across switches without resetting it to the intended endpoint. Each path was then propagated both for a neutral period and for two more charged half-periods. Across the six tests the largest computed eccentricity at release was $4.18\,10^{-13}$. The largest sampled radius error over a neutral period was below $3\,10^{-9}$ km. For the charged continuations the angular discrepancy at the crossing was below $2.2\,10^{-14}$ rad, with opposite nonzero radial velocities and nonparallel tangents. These residuals describe numerical consistency. They give no estimate of the precision achievable in a physical field.

For a second check we recomputed the flight times with 144-point Gauss--Legendre quadrature and propagated the Cartesian equations with the DOP853 integrator in SciPy \citep{Virtanen2020}. This calculation used the unrounded second height $8833.544234659$ km for L. Its largest eccentricity and largest sampled radial deviation over one neutral period were $1.95\times10^{-12}$ and $1.36\times10^{-8}$ km, respectively (upper rounded values). The separation of the two computed visits to the crossing was below $1.5\times10^{-12}r_f$. The times agree to the precision of Table~\ref{tab:release}.

The examples illustrate the cost of insisting on a short terminal arc. Decreasing the radial span raises the required slope by Theorem~\ref{th:short}. This suggests a converse strategy. One could increase the total radial distance by making repeated excursions, using smaller charges on each pass. The next section identifies the obstruction to continuing this strategy indefinitely.

\section{Minimum peak specific charge with unrestricted flight time}\label{sec:control}

\subsection{The global minimum with radial reversals}\label{sec:global}

For the rest of the paper impose $R_{\min}=r_f$, hence $\ell\le u\le1$. In particular, O and J in Table~\ref{tab:release} belong to the preceding, more permissive problem. An outward loop is still possible at a radius greater than $r_f$. All peak and time costs include preparation, the designated event and final circularization. No minimum loop width, crossing angle or cusp excursion is prescribed.

Here and below a \emph{cap} $B$ is a prescribed upper bound on the dimensionless magnitude $|b|$. The cost of a flight is the essential supremum of $|b|$, multiplied by $\sigma$. Changing a control at isolated times has no effect on this cost. An \emph{infimum} is the greatest lower bound of the feasible costs. We call it a \emph{minimum} only if at least one admissible flight realizes it.

For a single descent, the slope between $S$ and $G$ gives a lower bound immediately. Summing slope bounds over an arbitrary number of legs loses that information because the total radial variation is unconstrained. Instead we follow just one passage through a horizontal line that every reversal has to cross.

Define the outer radial turn at fixed angular momentum $p$ by the smaller root of $F(v,p)=0$,
\begin{equation}
 v(p)=\frac{\lambda-2kp}{1+\sqrt{1-p^2(\lambda-2kp)}},\qquad
 a=v(k),\quad C=(a,k),\quad \Bmin=\frac{1+k}{1-a}. \label{eq:global}
\end{equation}
Only values for which the root is real and accessible are used below.

\begin{figure}[tb]
\centering
\includegraphics[width=.97\linewidth]{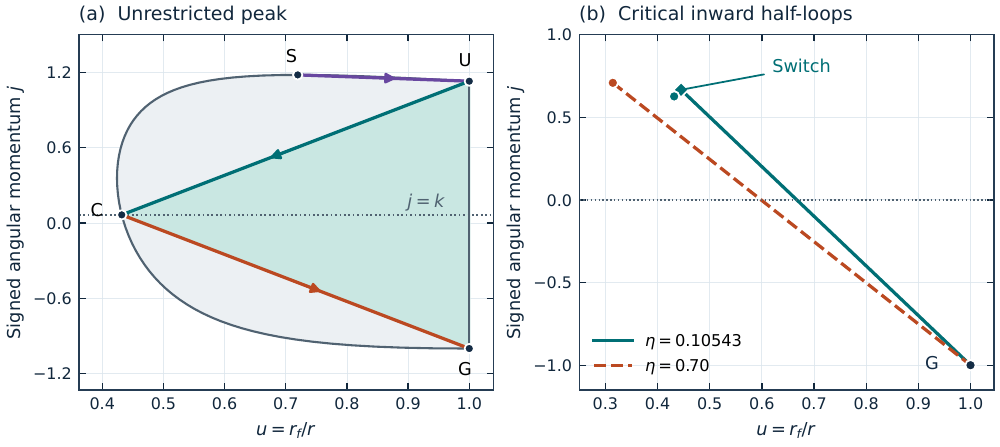}
\caption{Geometry of the peak bounds. (a) The allowed region in case A and the triangle with vertices $U,C,G$. The upper path from $S$ to $U$ is one possible preparation. (b) Limiting inward flanks for two initial frequency ratios. At the smaller ratio the initial positive segment is short. The other flank uses negative charge throughout. Both are at tangency.}\label{fig:triangle}
\end{figure}

The choice $j=k$ is fixed by the midpoint of the two allowed terminal ordinates $P(1)=1+2k$ and $N(1)=-1$. In Fig.~\ref{fig:triangle}a the slopes of $CU$ and $CG$ have equal magnitude. A smaller bound traps the next inward segment inside the triangle until it meets the radial floor.

\begin{theorem}[Free geometry]\label{th:global}
For each $0<\eta<1$ the minimum peak specific charge is $\sigma \Bmin$. Every minimizing transfer includes the two full chords $U\to C\to G$.
\end{theorem}
\begin{proof}
Every reversal from $j=1/q$ to $j=-1$ crosses $j=k$ at some $u\ge a$. With $d=1+k$, the two sides of the triangle in Fig.~\ref{fig:triangle} satisfy
\begin{equation}
 F(u,k\pm\Bmin(u-a))=(u-a)(1-u)
 [k^2+\Bmin^2u^2+\Bmin(1+u)(d\pm2k)] .\label{eq:triangle}
\end{equation}
The bracket is positive. Strict concavity of $F$ in $j$ leaves only the three vertices at zero radial speed in the closed triangle. From a crossing at $u_*$ trace the trajectory in the time direction of increasing $u$. Until the next radial stop, $|j-k|\le B(u-u_*)$. If $u_*=a$, the derivatives $F_u\pm\Bmin F_j$ at $C$ are positive by Eq.~\eqref{eq:triangle}, so both adjacent legs leave $C$ towards larger $u$ when traced away from it. In particular no dwell at $C$ is possible for $B\le\Bmin$.

For $B<\Bmin$ the trajectory cannot turn before reaching $u=1$, where it has nonzero radial speed and would violate the constraint. The same obstruction holds for $B=\Bmin$ if $u_*>a$. At equality a crossing from above $k$ to below must therefore occur at $C$. On each side the only way to stop at $u=1$ is to exhaust the slope allowance along the entire side. This forces $U\to C\to G$.

It remains to reach $U$. In fact any positive allowance suffices for this preparation. A short negative charge initiates inward motion and reduces $j$ slightly below $1/q$. On a neutral leg with $1+2k<j<1/q$,
\[
 F(1/j^2,j)=1/j^2-\lambda+2kj>0,\qquad F(1,j)<0 .
\]
The first expression decreases to zero at $1/q$, since $k/q^3=\eta<1$. The two radial ends of the neutral ellipse lie in the allowed component with $u<1$. At $j=1+2k$ the inner end is $U$. On the compact interval of momenta from the post-departure value down to $1+2k$, each level has an open rectangle about an interior point with $F>0$. A finite subcover and a sufficiently fine subdivision allow successive small decreases of $j$ along short bounded-slope chords in these rectangles. Between changes, neutral motion reaches the desired rectangle with the desired radial direction. A final neutral leg reaches $U$. The two chords in Eq.~\eqref{eq:triangle} then attain the bound in finite time.
\end{proof}

\subsection{The two cusps and the outward loop}\label{sec:easy}

The minimum already fixes two complete legs. We must therefore ask whether an event can be inserted without increasing the cap. At $G$ the particle can remain charged and move back out. The unique rest state $Z$ in the reduced problem supplies a way of introducing a small change in geometry.

\begin{proposition}\label{prop:easy}
A prescribed upper cusp or outward loop has minimum peak $\sigma\Bmin$. A lower cusp has peak infimum $\sigma\Bd$ with $\Bd=1/k$, and equality is impossible.
\end{proposition}
\begin{proof}
Continue the minimizing transfer beyond its first charged visit to $G$. The chord $GZ$ has slope magnitude $1/(1-z)<\Bmin$, since $z-a=k^2(1-a^2/2)<k(1-z)$. For any line through $Z$ with $j=m(u-z)$,
\begin{equation}
 F=(u-z)[2(1+km)-m^2u^2(u-z)] .\label{eq:Zline}
\end{equation}
Thus $ZG$ and $ZU$ have simple ends and positive $F$ inside. Choose $0<b_c<\Bmin$ and set $T=(z+\delta,b_c\delta)$ for small $\delta>0$. The chord $GT$ remains inside the slope limit, with $F>0$ on the open segment. This follows by continuity at its simple roots in the limit and positivity on compact interior intervals. The path $G\to T\to Z\to T\to G$ has the required upper cusp.

For an outward loop replace $Z$ by $N_v$ with $z<v<z+\delta$ near $z$, and change the ordinate of $T$ to $N(v)+b_c(z+\delta-v)$. The angle of $N_vT$ stays positive by continuity, while $j<0$ next to the maximum of $r$. Its linear $j$ has a single zero. The symmetric pair of flanks therefore has a transverse crossing. Final neutralization at $G$ completes either construction.

For a lower cusp, Eq.~\eqref{eq:cusp} requires $b_*<-1/k$. Let $L>1/k$ approach $1/k$ from above and take $b=-L$ about $Z$. Equation~\eqref{eq:Zline} becomes
\[
 F=(z-u)[2(kL-1)-L^2u^2(z-u)] .
\]
The bracket has a nearby root $y<z$ with $y\uparrow z$ and is positive on $(y,z)$. Put $Y=(y,L(z-y))$. The path $U\to Y\to Z\to Y\to G$ works for sufficiently small $L-1/k$. The connecting chords tend to $UZ$ and $ZG$, both with slope magnitudes below $1/k$. Their open-leg positivity persists at the perturbed endpoints. The preparation of Theorem~\ref{th:global} finishes the proof.
\end{proof}

Both preceding constructions approach the outer part of the allowed radial range. At an inward turn the particle must instead accumulate a negative angle near a minimum of radius. Whether it can return to a previously visited point depends on how much positive angle remains elsewhere.

\subsection{An inward loop with one radial minimum}\label{sec:inward}

The inward loop requires enough prograde turning angle to offset the retrograde motion near the minimum. The following scalar test makes this requirement independent of the preceding and subsequent turns. Introduce
\begin{equation}
 p_0=k/\ell^2=1/\ell-2,\quad p_U=0.6+1.65k,\quad
 \mathcal B(p)=\frac{1+p}{1-v(p)},\qquad B_U=\mathcal B(p_U).
 \label{eq:search}
\end{equation}
The auxiliary value $p_U$ sets an upper search bound. For $\Bmin\le B\le B_U$ let $p_c$ solve $\mathcal B(p_c)=B$ on $[k,p_U]$, put $v_c=v(p_c)$ and set
\begin{equation}
 I_B=\begin{cases}
 \{p_c\},&p_c\le p_0,\\
 [p_0,p_c],&p_c>p_0.
 \end{cases} \label{eq:interval}
\end{equation}
For $p\in I_B$, write $v=v(p)$ and define a candidate incoming graph ending at $G$,
\begin{align}
 E(u)&=B(1-u)-1,\qquad H_p(u)=\min\{p+B(u-v),E(u)\},\nonumber\\
 d_p&=\frac{B-1-p+Bv}{2B},\qquad
 \Phi(B,p)=\int_{v(p)}^1 g(u,H_p(u))\,\dd u,\qquad
 M_k(B)=\max_{p\in I_B}\Phi(B,p). \label{eq:phi}
\end{align}
The slope is $+B$ up to $d_p$ and $-B$ thereafter. For $p=p_c$ the first segment has zero length.

The two terms in $H_p$ have different origins. The first is the largest ordinate accessible from the outer stop at slope $+B$. The second is the upper bound imposed by arrival at $G$ with the remaining radial distance. Their intersection fixes the switch. A negative value of the best half-angle leaves a deficit even after using the entire prograde part. A positive value allows us to shorten that part until a regular zero remains. Establishing that these particular graphs bound \emph{all} flanks requires the comparison in Appendix~\ref{app:angle}. Pointwise maximization of $j$ alone would be insufficient because $g_j$ can change sign for $u<z$.

\begin{theorem}[Inward-loop threshold]\label{th:inward}
For $0<\eta<1$ the function $M_k$ is continuous and strictly increasing on $[\Bmin,B_U]$, with a unique zero $\Bin$ in its interior. A transfer containing a transverse inward loop in the sense of Definition~\ref{def:loop} exists exactly when
\begin{equation}
 B>\Bin,\qquad M_k(\Bin)=0 .\label{eq:bin}
\end{equation}
The two flanks may use independent controls. The critical incoming graph has one switch if $0<\eta<\eta_t$ and constant negative charge if $\eta_t\le\eta<1$, where
\[
 0.24495969449<\eta_t<0.24495969453 .
\]
\end{theorem}

\begin{proof}
Appendix~\ref{app:angle} compares each flank of an arbitrary inward loop with Eq.~\eqref{eq:phi}. The unavoidable negative angle is smallest at $G$. The greatest compensating positive angle comes from the stated family of graphs. If $M_k(B)<0$, closure is impossible. Equality requires both crossings to be radial rest points, so transversality fails.

Conversely, if $\Phi(B,p)>0$, the contribution near $G$ is negative and there is a unique interior $x$ in the prograde portion for which $\int_x^1 g(u,H_p)\,\dd u=0$. Flying the graph to $G$ and back gives a transverse crossing. Reach its outer end $(v,p)$ from $U$ along a chord. Its slope lies in $[0,B]$ because $p\ge k$ and $B(1-v)\ge1+p$. On this chord $j$ is positive and increasing as a function of $u$, so $F(u,j(u))$ is strictly concave. The endpoint roots are simple. After the return, fly $H_p$ once more and neutralize at $G$. Larger allowances can reuse any smaller feasible allowance. The monotonicity, endpoint signs and change in the maximizing control are established in Appendices~\ref{app:angle} and~\ref{app:interval}.
\end{proof}

\begin{figure}[htbp]
\centering
\includegraphics[width=.98\linewidth]{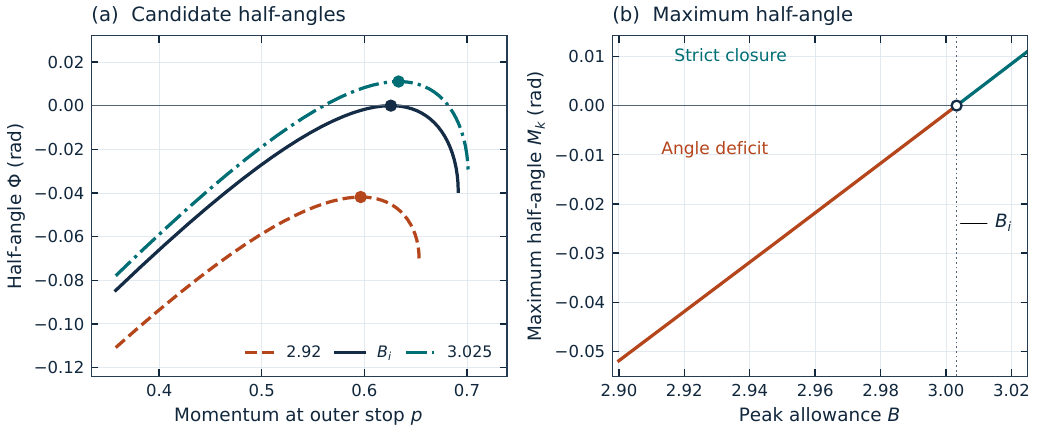}
\caption{Angular closure for an inward loop in case A. (a) The three curves give $\Phi(B,p)$ at the indicated charge caps. The dot on each curve is its maximum. The changing right endpoints correspond to a vanishing positive-charge segment. (b) The upper envelope crosses zero at $B_i$. The open circle marks the exclusion of the critical graph from the class of transverse loops. These samples illustrate the test. The sign enclosures are given in Appendix~\ref{app:looplow}.}\label{fig:angles}
\end{figure}

Figure~\ref{fig:angles} visualizes the two scalar operations. At fixed $B$, take the maximum over $p$ in panel (a). Plotting these maxima gives panel (b). At the horizontal intercept the best two flanks would need to use the whole available angular interval. Their second meeting occurs at a radial stop. This explains why the inequality in Theorem~\ref{th:inward} is strict.

\begin{table}[tb]
\caption{Peak costs with $R_{\min}=r_f$. Each event is required at least once before final neutralization. Values in the last column use case A.}\label{tab:peak}
\centering\medskip
\begin{tabular}{@{}llcr@{}}
\toprule
Required event & Dimensionless infimum & Attained & Peak ($\cunit$)\\
\midrule
None & $(1+k)/(1-a)$ & yes & 70.76581\\
Outward loop & $\Bmin$ & yes & 70.76581\\
Inward loop & $\Bin$ from Eq.~\eqref{eq:bin} & no & 113.43800\\
Upper cusp & $\Bmin$ & yes & 70.76581\\
Lower cusp & $1/k$ & no & 586.95467\\
\bottomrule
\end{tabular}
\end{table}

Table~\ref{tab:peak} separates attained minima from strict thresholds. In case A the critical half-loop has $\Bin\simeq3.00324065$, $p\simeq0.62588655$ and $v\simeq0.43190852$. For $\eta=0.70$, $\Bin\simeq2.49119874$, $p=p_c\simeq0.70800464$ and $v\simeq0.31438443$. Figure~\ref{fig:triangle}b shows the control change. The critical loop in this comparison has a large radial span. Imposing a narrow span as in Theorem~\ref{th:short} changes the cost substantially.

\subsection{The role of a single turn}\label{sec:compound}
The restriction in Definition~\ref{def:loop} affects the value of the peak, even if the only prescribed sign is that of the innermost turn. The following construction precludes extending Theorem~\ref{th:inward} to an arbitrary self-intersection surrounding a retrograde minimum. In case A, reach $U$ as in Theorem~\ref{th:global}, then traverse
\[
 U\longrightarrow C\longrightarrow G\longrightarrow C
 \longrightarrow U\longrightarrow C\longrightarrow G .
\]
Every chord uses $|b|=B_0$. Let $A_1=\Theta[UC]$ and $A_2=\Theta[CG]$. Substitution of the two sides of Eq.~\eqref{eq:triangle} in Eq.~\eqref{eq:integrals} gives
\[
 .73420<A_1<.73421,\qquad -.60330<A_2<-.60329 .
\]
These bounds follow by applying the regularized interval quadrature of Appendix~\ref{app:interval} to the two chords. On the first and reversed $UC$ legs the angular separation at $x\in[a,1]$ is
\[
 2\left(A_2+\int_a^x g(u,k+B_0(u-a))\,\dd u\right).
\]
It has opposite endpoint signs and a strictly positive derivative in the interior. At its zero the two radial velocities are opposite and nonzero, and both momenta are positive. There is a transverse intersection. Between these visits the particle passes through $C,G,C$, with two radial maxima and one retrograde minimum. The relaxed requirement therefore costs exactly $\sigma B_0$ in case A. The original single-turn threshold remains strict. This distinction concerns the marked part of the flight. The number of additional turns outside it is free in both problems.
\section{Time bounds and optimal cusp transfers}\label{sec:time}

The minimum-peak construction may visit $G$ several times. It therefore leaves unanswered how much charge is needed if the first part of the flight consumes most of the available time. We start by holding the cap fixed. This keeps the feasible sets nested, so that every flight at the lower cap remains feasible at a higher one.

\subsection{From a time bound to a charge requirement}

For an event $X$, let $\Tleg_X(B)$ denote the infimum of the full flight time at bound $B$, with value $+\infty$ if infeasible. It is nonincreasing. The deadline cost is
\begin{equation}
 \mathcal A_X(T)=\sigma\inf\{B:\ \Tleg_X(B)<T\ \text{or}\
  [\Tleg_X(B)=T\ \text{and the time is attained}]\}. \label{eq:inverse}
\end{equation}
Equation~\eqref{eq:inverse} distinguishes two equalities. At a given cap, a strict gap between the time infimum and the deadline leaves room to approximate the infimum by a feasible flight. At equality there is no room for that approximation. Once the set of feasible caps has been determined, its lower endpoint may in turn be excluded. We will encounter both possibilities for the outward loop.

\subsection{The fastest leg and the role of an angular constraint}

The duration of a radial leg decreases when its radial speed increases. Equation~\eqref{eq:F} therefore favours the centre $c(u)$ of each allowed vertical interval. The endpoint and slope constraints determine how closely one can follow it. In the formula below a \emph{slope cone} is the set of ordinates within $B|u-a|$ of a prescribed ordinate at $a$. The envelopes combine the cones from the two endpoints with those required by the turning boundaries.

Write $f(u,j)=1/(u^2\sqrt{F(u,j)})$ for the dimensionless time density. Let $C_B(X,Y)$ be the fastest monotone radial time, interpreted as an infimum. For $X=(a_1,j_1)$, $Y=(a_2,j_2)$, $a_1<a_2$, introduce the feasible envelopes on this interval,
\begin{align}
 L(u)&=\max\{j_1-B(u-a_1),j_2-B(a_2-u),\sup_t[N(t)-B|t-u|]\},\nonumber\\
 H(u)&=\min\{j_1+B(u-a_1),j_2+B(a_2-u),\inf_t[P(t)+B|t-u|]\}.
 \label{eq:envelope}
\end{align}
Both extrema over $t$ use the same interval. Every admissible graph lies between $L$ and $H$. If $L>H$ anywhere the leg is impossible. When $|c'|\le B$ the fastest graph, subject to open-leg positivity and integrable endpoint times, is
\begin{equation}
 j_f(u)=\min\{H(u),\max\{L(u),c(u)\}\},\qquad C_B(X,Y)=T[j_f].
 \label{eq:fast}
\end{equation}
Indeed both envelopes are $B$-Lipschitz. The displayed projection is feasible whenever any regular finite-time graph is, and it maximizes $F$ at every coordinate. If $|c'|>B$ on part of the interval a one-parameter extension is given in Appendix~\ref{app:projection}.

This operation is the pointwise \emph{projection} onto the interval $[L,H]$. Wherever the centre is feasible the charge follows $c'(u)=-2k/u^3$. A straight part with slope $+B$ or $-B$ is called saturated because it uses the full available charge. A law that alternates between the two saturated values is often termed bang--bang control. An interval on the centre generally requires continuously varying charge.

Write $D_B(X,Y)$ for the infimum of sums of $C_B$ along finite sequences of admissibly joined legs, with internal stops on $P$ or $N$. Reading a graph backwards changes the sign of $w$ and leaves $j$ fixed. Unconstrained longitude makes the cost independent of where the first leg starts in angle. Dwell intervals are unnecessary for $D_B$.

A cusp and a loop impose different matching conditions. A cusp can be isolated by cutting out two short, identical constant-charge pieces next to $Z$. A loop cannot be specified by its turn and the two crossing radii alone, since the signed angles of the two flanks must cancel. The next two decompositions display precisely which parts carry that constraint.

For cusps, let $\epsilon=+1$ for upper and $-1$ for lower. Take $0<b_c\le B$ or $-B\le b_c<-1/k$, respectively. Set $Y_\delta=(z+\epsilon\delta,\epsilon b_c\delta)$ for $\delta>0$ such that the local straight leg to $Z$ exists. Denote its time by $L_c(\delta)$ and constrain the arrival in $D_B^\epsilon(\cdot,Y_\delta)$ to have the direction continuing towards $Z$. Cutting out a constant-charge neighbourhood and joining two independent approaches gives
\begin{equation}
 \Tleg_{{\rm cusp},\epsilon}(B)=
 \inf_{b_c,\delta}\{D_B^\epsilon(S,Y_\delta)+2L_c(\delta)+D_B^\epsilon(G,Y_\delta)\}.
 \label{eq:cusptime}
\end{equation}
In this expression the path from $G$ is read in reverse for the actual departure from the cusp. Every ordinary cusp admits such a cut, and the reverse construction preserves velocity.

For loops let $\mathcal K_B(X,Y;\psi)$ denote the monotone time infimum with prescribed angle $\psi$. Write $Q_i=(x,j_i)$ for the two crossing states, $Y=N_y$ for the extremum with $y>z$, and $V_i$ for the nearest exterior radial stops, with coordinates $v_i$. For regular flanks define
\begin{align}
 \mathcal L_B={}&D_B(S,V_1)+C_B(V_1,Q_1)+\mathcal K_B(Q_1,Y;\psi)\nonumber\\
 &+\mathcal K_B(Y,Q_2;-\psi)+C_B(Q_2,V_2)+D_B(V_2,G),\nonumber\\
 \Tleg_{{\rm loop},+}(B)={}&\inf_{y<x<\min(v_1,v_2)}\mathcal L_B,\qquad
 \Tleg_{{\rm loop},-}(B)=\inf_{\max(v_1,v_2)<x<y}\mathcal L_B .\label{eq:looptime}
\end{align}
The infima range also over $V_i,y,x,j_i,\psi$, with $F(x,j_i)>0$ and the nonzero derivative in Eq.~\eqref{eq:closure}. A permitted dwell at $Y$ adds $t_0\Delta\tau$ and replaces $-\psi$ by $-\psi-y^2 N(y)\Delta\tau$, with $|N'(y)|\le B$. Any additional same-direction zero-speed contacts can be handled by splitting the leg and adding its angles. Cutting and rejoining at the five states proves Eq.~\eqref{eq:looptime}. The two angular constraints concern only the flanks.

For a transverse crossing the crossing radius itself can move. The derivative in Eq.~\eqref{eq:closure} is nonzero, so an angular zero survives a sufficiently small perturbation. This gives a stronger conclusion for an attained optimum than for a sequence approaching a tangency.

\begin{proposition}[Necessary condition for an attained loop optimum]\label{prop:attain}
If a regular transverse loop attains the time minimum, every full leg between consecutive radial stops must minimize the monotone flight time for its own endpoints.
\end{proposition}
\begin{proof}
If a faster graph $\widetilde j$ exists, replace $j$ by $(1-\xi)j+\xi\widetilde j$ for small $\xi>0$. The slope bound and interior feasibility persist. Convexity of $1/\sqrt{F}$ in $j$ gives a strict time decrease. The angle integrals converge to the original ones by dominated convergence, using the integrable time densities and bounded $j$. The transverse root in Eq.~\eqref{eq:closure} persists nearby because the angular separation changes sign there and its derivative stays nonzero on a small interval. The extremum retains its momentum. This contradicts optimality.
\end{proof}

Tangencies and coalescing turns need not satisfy this argument. On an angle-constrained open leg the time and angle multipliers $\gamma,\nu$ give the integrand $(\gamma/u^2+\nu j)/\sqrt F$. A nonsaturated interior arc must satisfy
\begin{equation}
 \gamma(j-c)+\nu(2u-\lambda+kj)=0,\qquad
 j=\frac{\gamma c-\nu(2u-\lambda)}{\gamma+\nu k}\quad(\gamma+\nu k\ne0).
 \label{eq:singular}
\end{equation}
This follows from the first variation on a portion with strict slope slack. The angular maximum in Theorem~\ref{th:inward} does not by itself minimize flight time.

\paragraph{Three steps in an optimality proof.}
A candidate flight supplies an upper bound on the infimum. A lower bound must cover arbitrary preparations, both sides of the event and every admissible return. If their common limit violates a strict condition, a further construction must approach that limit through valid flights. We first illustrate the three steps when the charge cap becomes large.

\subsection{Time bounds and limiting constructions}\label{sec:limit}

Define the kinematic transit time and two reference times by
\begin{equation}
 K(x,y)=t_0\left|\int_x^y\frac{\dd u}{u^2\sqrt{W(u)}}\right|,\qquad
 \Tmin=K(s,1),\qquad T_Z=K(s,z)+K(z,1).
 \label{eq:kin}
\end{equation}
Every transfer containing a loop takes longer than $\Tmin$ and every transfer containing a cusp longer than $T_Z$ at finite $B$. The bound $F\le W$ must hold at every traversed layer. In addition, continuity and the slope bound exclude immediate travel at $j=c$ near the circular endpoints. For $\eta<1/2$ one has $s>z$ and the rest point entails an extra limiting time $2K(z,s)$. For $1/2\le\eta<1$ the rest layer lies between the initial and final layers.

A stronger estimate accounts for the angular loss of a loop. Write $n=-N(y)>0$, $d=n/B$, $u_a=y+\epsilon a$ and $J(a)=-n+Ba$, with $\epsilon=+1$ for an outward loop and $-1$ for an inward loop. Each flank obeys $j\le J$ and $|x-y|>d$ is necessary for closure. Put
\begin{equation}
 I_t(y)=\int_0^d\frac{\dd a}{u_a^2\sqrt{F(u_a,J(a))}},\qquad
 I_\theta(y)=\int_0^d\frac{-J(a)\,\dd a}{\sqrt{F(u_a,J(a))}} .
\end{equation}
On $j\le0$ both $F$ and $g$ increase with $j$. The two negative portions take at least $2t_0I_t$ and lose at least $2I_\theta$ in angle. Compensating this loss needs disjoint prograde time since $\theta'\le k+u\sqrt W\le1+2k$. Consequently
\begin{equation}
 T\ge K(s,x)+K(x,1)+2t_0\left[I_t(y)+\frac{I_\theta(y)}{1+2k}\right].
 \label{eq:anglebound}
\end{equation}
This estimate allows unequal angular compensation on the two sides.

\begin{proposition}\label{prop:limit}
For each fixed $0<\eta<1$, the two loop time infima tend to $\Tmin$ as $B\to\infty$. Both cusp time infima tend to $T_Z$.
\end{proposition}
\begin{proof}
Between two fixed radial layers strictly above $\ell$, join the endpoint states to $c$ by saturated slopes and follow $c$ between these short portions. Their widths and times are $O(B^{-1})$, as follows by integrating in $j$ at a simple boundary root. Thus the transit time tends to $K$.

For each loop choose a fixed $x_0\in(\max\{s,z\},1)$, so $N(x_0)<0$. Fly from $S$ to $P_{x_0}$. From that point take slope $+B$ towards smaller $u$ for an outward loop, or $-B$ towards larger $u$ for an inward loop. Turn at the nearby lower boundary and return on the same graph to $P_{x_0}$, then proceed to $G$. The auxiliary excursion has width $O(B^{-1})$. Integrating over $j$ gives, for each half of it,
\begin{equation}
 B\Delta\theta\longrightarrow \frac{\pi c(x_0)}{x_0}>0,\qquad
 B\Delta t\longrightarrow\frac{\pi t_0}{x_0^3}, \label{eq:local}
\end{equation}
because $F$ tends to $x_0^2(P(x_0)-j)(j-N(x_0))$ with two simple roots. The negative angle adjacent to the turn ensures a transverse crossing. Placing this excursion at $x_0>z$ is important if $s\le z$, since a small excursion at $S$ could remain prograde.

For an upper cusp choose $Y=P_{z+\delta}$ and for a lower cusp choose $Y=N_{z-\delta}$, with $\delta>0$ small and the coordinate of $Y$ distinct from $s$. Use the sequence $S\to Y\to Z\to Y\to G$ with the saturated connections to $c$ just described. At $Z$ the two adjacent pieces have the same slope, $+B$ or $-B$, respectively. First let $B$ grow at fixed $\delta$, then let $\delta$ tend to zero. The sums of the four $K$ terms tend to $T_Z$. The lower bounds in Eq.~\eqref{eq:kin} complete both arguments.
\end{proof}

The two limiting times depend on which radii are compulsory. A small loop may collapse towards an ordinary point of a fast transfer. A cusp must still visit the unique rest radius. For case A this radius lies outside both circles, so even an arbitrarily large charge leaves a substantial time penalty. We next keep $B$ finite.

\subsection{The lower-cusp curve and the common high-peak limit}\label{sec:deadline}

For case A, $s>z$, $|c'|<1.688<\Bmin$ throughout the allowed component. Write
\begin{equation}
 \Haz(B)=C_B(S,Z)+C_B(Z,G),\qquad T_{\rm d}=\Haz(\Bd),\qquad \Bd=1/k.
 \label{eq:HZ}
\end{equation}

\begin{theorem}[Cusp times in case A]\label{th:time}
For $B\ge\Bd$ the minimum time for an upper cusp equals $\Haz(B)$. For $B>\Bd$ the lower cusp has the same time infimum, which is unattained. For $B\le\Bd$ the lower cusp is impossible. Its full deadline relation is
\begin{equation}
 \mathcal A_{{\rm cusp},-}(T)=
 \begin{cases}
 +\infty, &T\le T_Z,\\
 \sigma\Haz^{-1}(T),&T_Z<T<T_{\rm d},\\
 \sigma/k,&T\ge T_{\rm d}.
 \end{cases} \label{eq:deadline}
\end{equation}
Every finite value in Eq.~\eqref{eq:deadline} is a strict lower bound. For $T_Z<T\le T_{\rm d}$ the upper cusp attains $\sigma\Haz^{-1}(T)$.
\end{theorem}
\begin{proof}
Appendix~\ref{app:time} rules out faster sequences of radial excursions on either side of $Z$. The two projected legs in Eq.~\eqref{eq:HZ} both use $+B$ near $Z$, so they realize the upper cusp. A lower cusp must first pass to $u<z$. The comparison is then strict. For fixed $B>\Bd$ put $Y=N_{z-\delta}$ and use the fastest legs in $S\to Y\to Z\to Y\to G$. The two short legs have slope $-B$ next to $Z$ because $N'(z)=-1/k$ leaves strict slope slack. They take $O(\sqrt\delta)$ in total, and the remaining costs converge to Eq.~\eqref{eq:HZ}. Hence the bound is sharp. The endpoint layers in the projection vary continuously and strictly shrink in cost as $B$ increases. This gives a continuous strictly decreasing $\Haz$ with limit $T_Z$. The departure comparison at $Z$ is strict for any smaller allowance than $\Bd$ at $T_{\rm d}$. Inverting gives the assertions.
\end{proof}

\begin{figure}[tb]
\centering
\includegraphics[width=.98\linewidth]{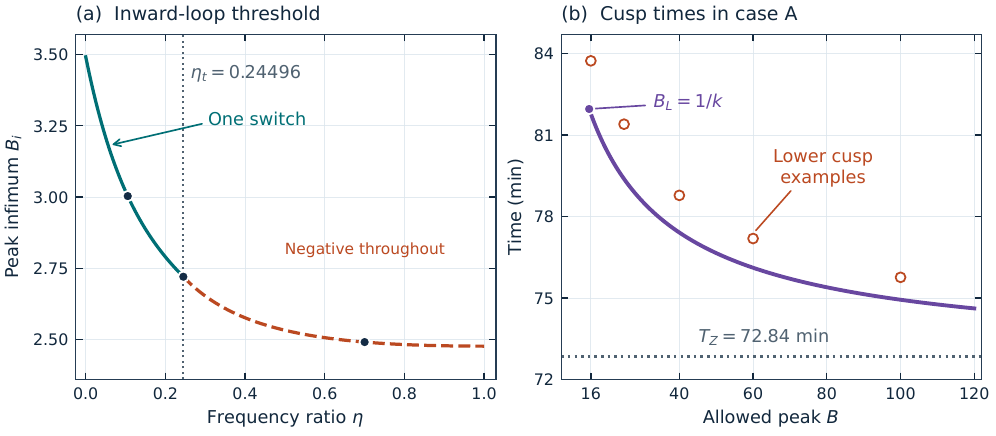}
\caption{Feasibility and time are different tests. (a) The least cap in the sense of an infimum for a single inward turn varies with $\eta$. The switch in the critical half-loop disappears at $\eta_t$. The synchronous endpoint is excluded. (b) For case A the upper cusp realizes the curve. To the right of $B_{\rm L}$ a lower cusp approaches the same curve from above. The open symbols show feasible lower cusps of nonzero width.}\label{fig:times}
\end{figure}

In case A, $\Tmin=6.40627$ min, $T_Z=72.84095$ min and $T_{\rm d}=81.95763$ min. At a deadline of 80 min the common peak boundary is approximately $833.5951\ \cunit$. The upper cusp attains the unrounded value and the lower cusp requires a strict excess. At $B=16$, $\Haz=81.78154$ min. Reducing the outward overshoot of the lower cusp from $2.05404$ km to $0.82151$ m reduces a feasible flight time from $91.64510$ to $81.97618$ min. The limiting event at zero overshoot would lose the required orientation. Figure~\ref{fig:times} compares the two different meanings of a threshold in the loop and cusp problems.

\subsection{The upper-cusp curve for every deadline in case A}\label{sec:upper}

At a critical charge the fastest upper-cusp path loses one radial cycle. It is useful to express a path by its sequence of radial stops and to write $[X_0,\ldots,X_n]_B=\sum_{i=1}^n C_B(X_{i-1},X_i)$. An edge of zero length between identical states costs zero. Set
\begin{equation}
 B_s=\frac{P(s)}{s-z}=4.1520558555\ldots,\qquad
 \frac{P(1)}{1-z}=2.
\end{equation}
For $\Bmin\le B<2$, let $v_B$ be the unique root in $[\ell,z)$ of $P(1)-N(v_B)=B(1-v_B)$. For $2\le B\le B_s$, let $t_B\in[s,1]$ solve $P(t_B)=B(t_B-z)$.

The first threshold follows from the slope of $UZ$. Until that chord is available, the trajectory has to make an additional radial excursion. Once the slope of $SZ$ is also available, even the intermediate prograde stop can be removed. The following result compares these possibilities with all other finite sequences of stops.

\Needspace{11\baselineskip}
\begin{theorem}[All upper-cusp deadlines in case A]\label{th:upper}
The minimum time, including both sides of the upper cusp, is
\begin{equation}
 H_+(B)=
 \begin{cases}
 +\infty,& B<\Bmin,\\
 [S,U,N_{v_B},G,Z,G]_B,&\Bmin\le B<2,\\
 [S,P_{t_B},Z,G]_B,&2\le B<B_s,\\
 [S,Z,G]_B,& B\ge B_s.
 \end{cases}\label{eq:upperall}
\end{equation}
All finite values are attained. The function is continuous and strictly decreasing on each of $[\Bmin,2)$ and $[2,\infty)$, with a downward jump at 2. In particular,
\begin{align}
 T_+^0&=H_+(\Bmin)\simeq240.765744\ {\rm min},&
 T_s&=H_+(B_s)\simeq93.716374\ {\rm min},\nonumber\\
 T_2&=H_+(2)\simeq123.733236\ {\rm min},&
 T_{2-}&=H_+(2^-)\simeq231.008919\ {\rm min}.
 \label{eq:jumptimes}
\end{align}
The jump is $T_{2-}-T_2=2C_2(Z,G)$. Write $H_{\rm lo}$ and $H_{\rm hi}$ for the restrictions to the two continuous parts in order of increasing $B$. The minimum peak at deadline $T$ is
\begin{equation}
 \mathcal A_{{\rm cusp},+}(T)=
 \begin{cases}
 +\infty,&T\le T_Z,\\
 \sigma H_{\rm hi}^{-1}(T),&T_Z<T<T_2,\\
 2\sigma,&T_2\le T\le T_{2-},\\
 \sigma H_{\rm lo}^{-1}(T),&T_{2-}<T<T_+^0,\\
 \sigma\Bmin,&T\ge T_+^0 .
 \end{cases}\label{eq:upperinverse}
\end{equation}
\end{theorem}
\begin{proof}
Appendix~\ref{app:upper} compares arbitrary paths with paths having at most the displayed stops, and proves the signs of the derivatives that select the minimizing stops. At $B=2$, $t_B=1$ and $v_B\to z$ from the low side. The latter path contains a trip from $Z$ to $G$ and back which can be removed at equality. At $B=B_s$ the initial detour shrinks to zero. Continuity on either side follows from the simple endpoint integrals, with a vanishing $S P_t$ leg as $t\downarrow s$. Increasing the cap strictly improves at least the projection on $ZG$ in a neighbourhood of $G$. The other legs can retain their old controls near the designated cusp if needed. Equivalently one can use the same stops and project all legs at the larger allowance. The slope on each side of $Z$ then equals the new positive cap. This proves strict decrease and gives Eq.~\eqref{eq:upperinverse}.
\end{proof}

\begin{figure}[tb]
\centering
\includegraphics[width=.987\linewidth]{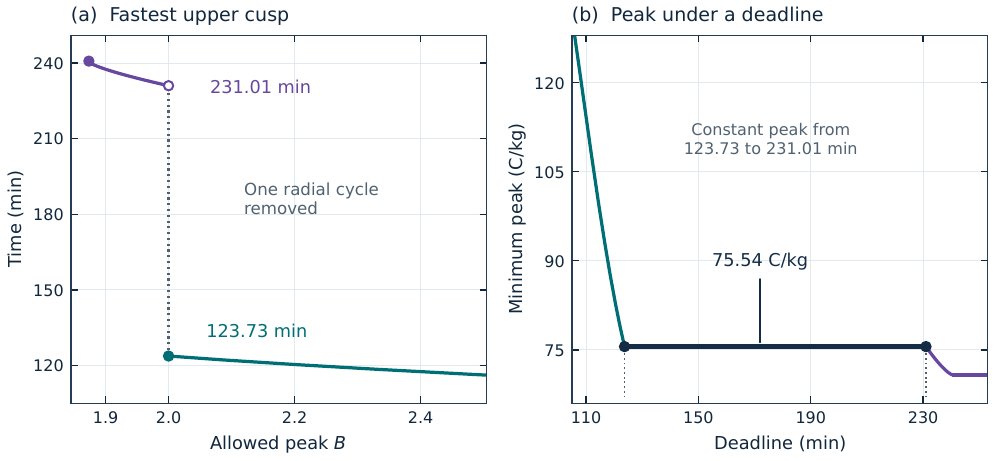}
\caption{The upper cusp in case A. (a) At $B=2$ the shorter path becomes feasible. The open point records the left limit. (b) The same change gives an interval of constant peak charge when the deadline is the independent variable. The plot omits the divergent part near $T_Z$.}\label{fig:upper}
\end{figure}

Figure~\ref{fig:upper} shows the same optimization with the axes interchanged. In panel (a) the drop at $B=2$ is the time saved by eliminating a complete radial excursion. To use a deadline, draw a horizontal line at that time and move from the smallest cap to the right until a feasible flight is reached. Every line between $T_2$ and $T_{2-}$ first reaches a feasible flight at the same cap. This produces the horizontal segment in panel (b).

For example, deadlines of 100, 150 and 235 min give minimum peaks of approximately $146.5841$, $75.5437$ and $73.0724\ \cunit$. In the middle example the flight ends after $123.7332$ min. Waiting is unnecessary. The two cusp peak infima agree for deadlines from $T_Z$ (excluded) to $T_{\rm d}$, with different attainment properties.

\section{Fastest loops and limiting flights}\label{sec:looplow}

A cusp is pinned to a single point of the reduced plane. For a loop both the turn and the crossing can move. The faster of two proposed paths may fail the angular test, and improving a sequence can drive the crossing to a radial stop. We first identify the limits at low charge, then the intervals with a genuine minimum. The last step is to bound short flights even when the limiting crossing is no longer transverse.

\subsection{The low-charge ends of the time curves}

The distinction between touching a cusp and forming a loop also changes which endpoint of a time branch is included. Keep the case A parameters. For $\Bmin\le B\le2$ let $u_1=1-1/B$ and
\begin{equation}
 L_y^+(u)=\min\{N(y)+B(u-y),E(u)\},\qquad
 \Psi_B(y)=\int_y^{u_1}g(u,L_y^+(u))\,\dd u .
 \label{eq:outangle}
\end{equation}
Let $y_0$ solve $N(y_0)+B(1-y_0)=1$ with $z<y_0<0.445$. There is one root $y_*(B)$ of $\Psi_B=0$ in $(z,y_0)$. At $B=2$ define $v_2=z$ for the following formula only.

\Needspace{9\baselineskip}
\begin{theorem}[Outward loop at low peak]\label{th:outer}
For $\Bmin\le B\le2$ the time infimum is
\begin{equation}
 H_o(B)=[S,U,N_{v_B},G]_B+2C_B(N_{y_*(B)},G).
 \label{eq:outerexact}
\end{equation}
It is strictly decreasing and continuous on this closed interval. No transverse loop attains it. The infima at $\Bmin$ and at $2$ are approximately $239.890444$ and $229.421447$ min, respectively. The right limit at $2$ is $T_2$.
\end{theorem}
\begin{proof}
Appendix~\ref{app:looplow} proves the angular comparison and the lower time bound. For $y<y_*(B)$ near the root the two symmetric fastest flanks $G\to N_y\to G$ cross transversely. Their crossing tends to a tangency at $u_1$ when $y\uparrow y_*$. The strict decrease follows from the increase in the maximum angular contribution at fixed $y$ and the improvement of the time projections. At $B=2$ the extra approach to $G$ is still required. Immediately above $2$ an incoming chord from $U$ can end at a retrograde maximum. The right limit follows from Theorem~\ref{th:shortout} below.
\end{proof}

Consequently the outward-loop peak infimum is $\sigma\Bmin$ for $T\ge H_o(\Bmin)$, $\sigma H_o^{-1}(T)$ for $H_o(2)<T<H_o(\Bmin)$, and $2\sigma$ for $T_2\le T\le H_o(2)$. It is attained on this range only for $T>H_o(\Bmin)$. In particular, at 150 min the upper cusp attains $2\sigma$ whereas a transverse outward loop requires a strict excess.

For the inward loop let $B_i=\Bin$ in case A, let $p_i$ maximize $\Phi(B_i,p)$, and put $V=P_{v(p_i)}$. Denote by $T[H_{p_i}]$ the time on the critical flank in Eq.~\eqref{eq:phi} at $B_i$.

\begin{theorem}[Inward-loop limiting time]\label{th:innerlimit}
The right-hand time limit at the strict peak threshold is
\begin{equation}
 T_i=\lim_{B\downarrow B_i}\Tleg_{{\rm loop},-}(B)
     = C_{B_i}(S,V)+2T[H_{p_i}]+C_{B_i}(V,G)
     \simeq219.145914\ {\rm min}. \label{eq:innertime}
\end{equation}
At every deadline $T\ge T_i$ the peak infimum is $\sigma B_i$ and is unattained. At any shorter deadline the required peak is bounded strictly away from $\sigma B_i$.
\end{theorem}
\begin{proof}
Appendix~\ref{app:looplow} gives the compactness and endpoint comparisons. The limiting trajectory touches itself at the outer end. With any positive extra allowance, a small increase in momentum on a prograde part of the critical flank makes the angle positive. Faster connecting legs provide a strict saving in time, so the limiting deadline itself is included.
\end{proof}

\Needspace{9\baselineskip}
\subsection{Two intervals with attained loop minima}\label{sec:attained}

These two comparisons illustrate the method on intervals where the transverse path exists. Appendices~\ref{app:looplow} and~\ref{app:attained} give the detailed bounds. The treatment beyond these intervals follows in Section~\ref{sec:allloops}.

For $2<B\le2.4$ let $w_B\in(z,0.452)$ solve
\[
 P(1)-N(w_B)=B(1-w_B).
\]
Put $\xi_B=1-(1+k)/B$, $J_B(u)=P(1)-B(1-u)$ and define
\begin{align}
 R_o(B)&=[S,U,N_{w_B},G]_B,\nonumber\\
 L(B)&=\int_{w_B}^1\big[g(u,J_B(u))+g(u,\min\{J_B(u),E(u)\})\big]\,\dd u .
 \label{eq:shortangle}
\end{align}
The first flank is a straight chord. The second has a single switch at $\xi_B$.

\begin{theorem}[First short outward path]\label{th:shortout}
There is exactly one zero $B_*$ of $L$ in $(2,2.4]$. Numerically,
\[
 B_*\simeq 2.381123958,\quad \sigma B_*\simeq89.93949\ \cunit,\quad
 T_*:=R_o(B_*)\simeq110.527139\ {\rm min}.
\]
For $2<B<B_*$ the time minimum is $R_o(B)$. At $B_*$ this value is an unattained infimum. The function decreases strictly from its right limit $T_2$ down to $T_*$. For $T_*\le T<T_2$ the peak infimum is $\sigma R_o^{-1}(T)$. It is attained for $T>T_*$ in this interval. A shorter deadline requires a cap strictly above $B_*$.
\end{theorem}

For the inward path let $d_B\in(0.445,0.452)$ be the upper-branch root $P(d_B)+1=B(1-d_B)$ for $3.20\le B\le3.32$. This root extends the earlier $v_c$ to the range of interest. Set $V_B=P_{d_B}$.

\begin{theorem}[An attained inward branch]\label{th:shortin}
For $3.20\le B\le3.32$ the exact time minimum is
\begin{equation}
 R_i(B)=[S,V_B,G,V_B,G]_B=C_B(S,V_B)+3C_B(V_B,G).
 \label{eq:inwardshort}
\end{equation}
The peak minimum is $\sigma R_i^{-1}(T)$ throughout
\[
 R_i(3.32)\le T\le R_i(3.20),
 \qquad 186.851426\ {\rm min}\ \text{to}\ 194.156563\ {\rm min}
\]
where the numerical endpoints are rounded. Every shorter deadline requires $B>3.32$ for feasibility. The two chosen cutoffs specify the interval of the comparison proof. No change of minimizing path at either cutoff is implied.
\end{theorem}

\begin{proof}[Proof of Theorems~\ref{th:shortout} and~\ref{th:shortin}]
Appendix~\ref{app:attained} derives the time and angle comparisons and treats the isolated endpoint at $B_*$. In Eq.~\eqref{eq:inwardshort} the chord $V_BG$ is traversed three times, with the charge maintained at $-B$. The first two passages form the loop. The third reaches the designated final state. The proof compares the two flanks separately and does not impose symmetry.
\end{proof}

The preceding examples use a common chord twice. That symmetry is a consequence of the minimizing profile on those intervals. It would be too restrictive to impose it on the entire problem. In particular, once a direct entry is available, the approach to the turn and the return need no longer follow the same graph.

\subsection{The full loop curves for the reference pair}\label{sec:allloops}
We now use the all-route comparisons of Notes I--IV. To avoid a notational ambiguity, $\Bdir=1/(2k)$ always denotes the direct transfer cap, and $\Bd=1/k$ the lower-cusp threshold. In particular $\Bdir$ is smaller by a factor of two. The symbol $T_\pm$ below refers only to the two loop time infima.

For $B\ge B_i$ in case A, let $P(d)=E(d)$, with $E=B(1-u)-1$, and put $L_d=C_B(P_d,G)$. The left endpoint $d$ is the intersection on $P$ reached by following $E$ from $G$. The following two tests determine the entry to, and the exit from, the attaining interval,
\begin{align}
 \theta_c(B)&=\int_d^1g(u,E)\,\dd u,\qquad \theta_c(B_c)=0,\quad B_c\simeq3.118429882, \label{eq:ic}\\
 A_e(B)&=\int_d^1[g(u,j_D)+g(u,E)]\,\dd u,\qquad A_e(B_e)=0,\quad B_e\simeq9.311550829 .\label{eq:ie}
\end{align}
Use the second test for $B\ge\Bdir$, with $j_D=\min\{E,\max(c,P(s)-B(u-s))\}$. For $B_i<B\le B_c$, let $p$ be the largest zero of $\Phi(B,p)$ on $[p_i,P(d)]$, $r=v(p)$ and define
\[
 R_{\rm in}^0(B)=C_B(S,P_r)+2T[H_p]+C_B(P_r,G).
\]
The larger zero is essential. In this range the angular constraint is active when the two prograde stops approach the intersection.

\begin{figure}[tb]
\centering
\includegraphics[width=.99\linewidth]{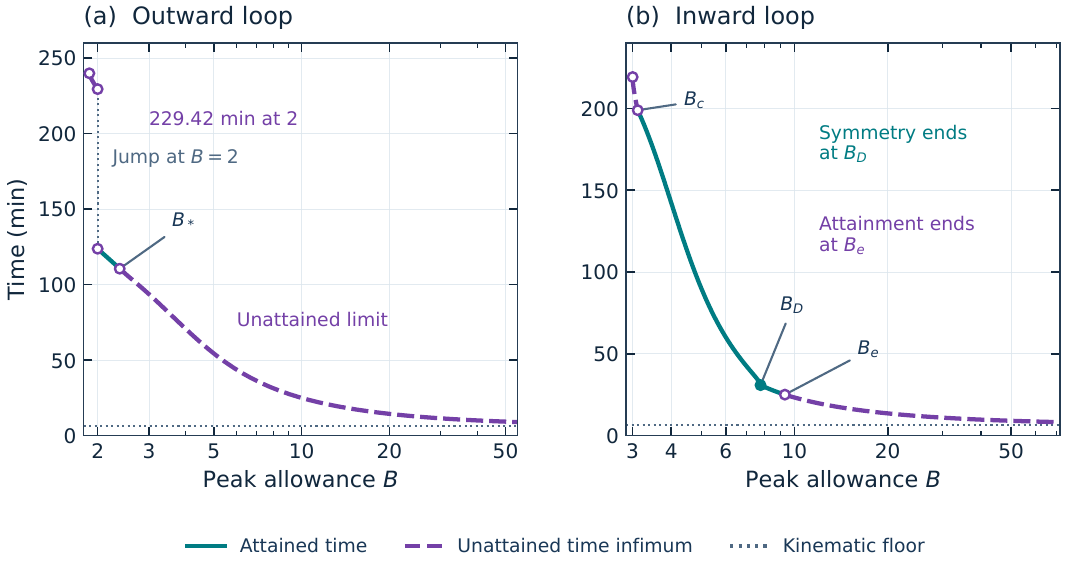}
\caption{Fixed-cap times for the two loops in case A. The horizontal scale is logarithmic. At $B=2$ the upper open point gives the outward time infimum at that cap. The lower open point gives the right limit. The inward time at $B_{\rm D}$ is attained. The common floor is approached at infinite cap.}\label{fig:complete}
\end{figure}

A useful way to read Fig.~\ref{fig:complete} is to fix a cap on the horizontal axis and ask two questions in sequence. The height gives the greatest lower bound on the time. The line style tells whether a trajectory realizes that bound. At a jump the one-sided limit and the value at the indicated cap are separate quantities. The two functions $V_+$ and $V_-$ in the theorem include the cost of any missing angle and are derived in Section~\ref{sec:shortcost}.

\begin{theorem}[Loop times in case A, computer-assisted]\label{th:curves}
With $V_+,V_-$ in Eqs.~\eqref{eq:outend} and~\eqref{eq:inend}, respectively, the full time infima are
\begin{align}
 T_+(B)&=\begin{cases}
 +\infty & B<B_0,\\
 H_o(B)&B_0\le B\le2,\\
 R_o(B)&2<B\le B_*,\\
 t_0 V_+(B)/B &B>B_* ,
 \end{cases} \label{eq:poswhole}\\
 T_-(B)&=\begin{cases}
 +\infty&B\le B_i,\\
 R_{\rm in}^0(B)&B_i<B\le B_c,\\
 C_B(S,P_d)+3L_d&B_c<B\le\Bdir,\\
 C_B(S,G)+2L_d&\Bdir<B\le B_e,\\
 t_0 V_-(B)/B &B>B_e .
 \end{cases}\label{eq:negwhole}
\end{align}
The time minima exist exactly for $2<B<B_*$ outward and $B_c<B<B_e$ inward. The finite parts are strictly decreasing, with a jump only at $2$ outward. All other junctions are continuous.
\end{theorem}

\begin{proof}
Theorems~\ref{th:outer} and~\ref{th:shortout} give the first two outward branches. We give the remaining chain of comparisons here and specify the supporting inequalities in Appendix~\ref{app:map}.

For an attained transverse minimum the openness argument of Proposition~\ref{prop:attain} permits projection on every full leg. An internal local minimum of $u$ can be moved toward the two larger neighbours unless at least one adjacent edge is a saturated chord joining opposite boundaries. The strict shortening is Eq.~\eqref{eq:leftcert}. At $\ell$ the two assignments of the shared endpoint must be tried. The shortening and endpoint cases are detailed in Notes I and II. Keeping the crossing free is important for this argument.

On $B_i<B\le B_c$, the angle estimate of Appendix~\ref{app:angle} is refined in Note II by including the crossing coordinate. The sign of $(\sqrt{d_p-v}\,\Phi_p)_p$ selects the descending zero. A crossing to the right of $r$ loses too much prograde angle. With $M(r)=r^2P(r)$, the density $M(r)f-g$, where $f=1/(u^2\sqrt F)$, is nonnegative to the left of $r$. To its right the upper envelope $H_p$ minimizes this density on the compensating portion. The retrograde loss and the two free connections give $R_{\rm in}^0$. Equality puts the crossing at the outer stops. Perturbing towards a positive half-angle gives strict loops at the same cap with times approaching the bound.

For $B_c<B\le\Bdir$ the two common flanks are the same chord. The first two traversals make the loop and a third reaches $G$. When $d=s$ the preparation disappears. For $B>\Bdir$ a projected direct entry can replace the preparation and first chord. It crosses the returning chord precisely while $A_e>0$ on this branch. Note II compares both alternatives with paths having other exterior stops, including returns through the lower boundary. Appendix~\ref{app:attained} gives the comparison in detail on a subinterval. At $B_e$ the last crossing has reached a stop. Beyond the two upper losses Note II excludes attainment, while the comparisons in Note III apply to the actual flights before any limit is taken. The bounds and recovery sequences are described below. Note IV selects the outward coordinate.

Projection strictly improves an unpriced leg if the cap is raised on the limiting branches. The same loop can then be recovered with arbitrarily small additional time. The rightmost angle root and the projected integrals have the one-sided limits indicated in the formulas. At $B_c$ the initial positive segment vanishes and $r=d$. At $\Bdir$ the projected direct graph equals the chord. The comparisons of Note II give strict decrease on the intervening branches. On the short-time branches continuity follows by regularizing the endpoints and using the compact reduced interval, as in Notes III and IV.
\end{proof}

\subsection{Short times and the missing angle}\label{sec:shortcost}
Why can the fastest leg construction fail in this range? For a transverse loop a small change of a leg merely shifts the intersection. At a limiting stop the intersection can disappear. Minimizing time separately on each leg can then save time by discarding the very angle that closed the loop. We retain a lower bound on the total angle by assigning a multiplier to it. In the following calculations the word \emph{price} means this multiplier, measured as time per unit angle in dimensionless variables.

The marked end of a limiting loop can have zero radial speed. Optimizing as though that endpoint were a free transverse crossing would remove an angular constraint. For this subsection scale both integrated time and angle by $B$, writing $\tau[j]=BT[j]/t_0$ and $\vartheta[j]=B\Theta[j]$. Let $M(t)=t^2P(t)$. A multiplier $\beta$ for the angle gives
\begin{equation}
 D_\beta=f-\beta g,\qquad
 (D_\beta)_j=\frac{(1-k\beta)j-c-\beta(2u-\lambda)}{F^{3/2}},
 \qquad R_\beta=c+\frac{\beta W}{1-k\beta}.
 \label{eq:price}
\end{equation}
On an interval where the angular sum must be nonnegative, the integrated $D_\beta$ gives a lower bound for $\beta\ge0$. A single flank need not have nonnegative angle. The bound is imposed on the sum. Write $\Pi_\beta(X,Y)$ for $R_\beta$ clipped between the two endpoint slope cones on the stated interval. The slope and boundary tests for this construction are part of Note III. The same formula with $\beta=0$ gives the unpriced projection.

\paragraph{Why a vanishing interval can cost finite time.}
At $P_t$ the maximum available angular speed on the allowed compensation region is $M(t)$. A remaining deficit $-\vartheta>0$ therefore costs at least $-\vartheta/M(t)$ in scaled time. Where $|P'(t)|<B$, a short additional arc with $r=|u-t|\in[0,\delta]$ and $j=P(u)-D_0 r(\delta-r)$ has limiting dimensional time
\begin{equation}
 \frac{\pi t_0}{t^2\sqrt{2t\sqrt{W(t)}\,D_0}}, \qquad D_0>0 .
 \label{eq:concentrate}
\end{equation}
This follows from $F=u^2(P-j)(j-N)$ after setting $r=\delta x$. Its angular speed tends uniformly to $M(t)$. Extend the mixed edge on the upper boundary away from the opposite endpoint, choose slightly more angle than necessary, and remove the intermediate contact by mixing with the chord of the extended interval. For fixed $\delta$, concavity of $F$ bounds the densities by integrable multiples of the original time density. The positive surplus gives a transverse crossing before the adjusted end. Let the mixing weight, span and surplus tend to zero in that order. The limiting extra time may therefore be positive even though the radial width is zero. Note III gives the edge directions and the one-sided endpoint cases.

\begin{figure}[htbp]
\centering
\includegraphics[width=.98\linewidth]{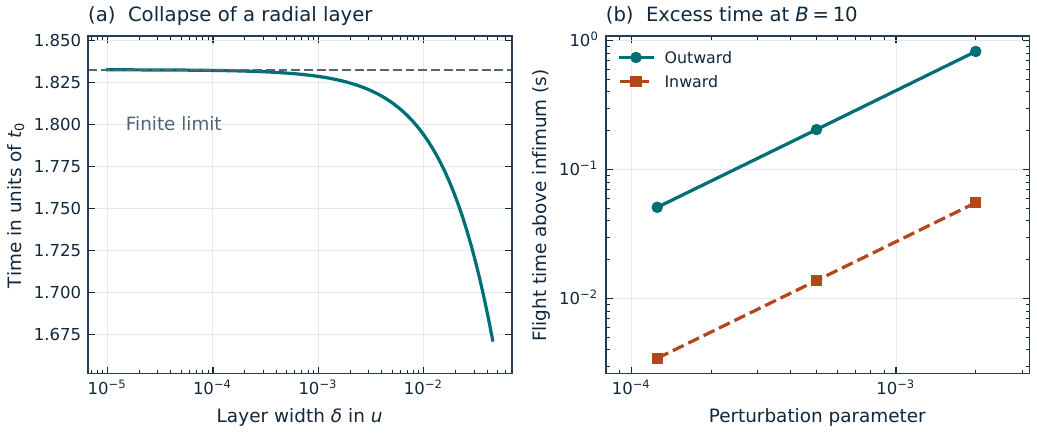}
\caption{A limiting flight and its approximation. (a) Time to traverse $t\le u\le t+\delta$ for the local profile preceding Eq.~\eqref{eq:concentrate}, with $t=0.72$ and $D_0=10$ in case A. The dashed line gives the analytic limit. (b) The positive time excess of transverse flights over the predicted infimum at $B=10$. The perturbation is the construction parameter of Supplementary Note III. Each point represents a complete flight. The two horizontal coordinates in (a) and (b) describe different tests.}\label{fig:recovery}
\end{figure}

There are two small factors in this construction. The distance between $j$ and $P$ is of order $\delta^2$, hence the radial speed is of order $\delta$ in the interior of the rescaled interval. Crossing a distance of order $\delta$ at that speed takes order-one time. Figure~\ref{fig:recovery} compares this mechanism with a separate numerical test of the recovery of strict loops.

\paragraph{Inward selection.}
Use $t=d$ and $X=(d,Q)$. For each $0\le\beta\le1/M(d)$ minimize over the feasible common ordinate $Q$ of the two first arcs in
\[
 \Pi_0(S,X),\quad \Pi_\beta(X,G),\quad
 \overline{GP_d},\quad \overline{P_dG}.
\]
A bar denotes a saturated chord. Minimize the sum of the four scaled times less $\beta$ times the angle $\vartheta$ of the middle two arcs. Only the first two costs depend on $Q$. The search interval is
\[
 Q_l=\max\{c(d),P(s)-B(d-s)\},\qquad Q_l\le Q\le\max\{Q_l,R_\beta(d)\}.
\]
At a free optimum the two ramp derivatives balance. The derivative from the unpriced part is increasing and the opposing derivative decreases (Note III, interface comparison). The angle of the selected profile is nondecreasing with $\beta$, as is seen by adding the optimality inequalities for two prices. Take zero price for a nonnegative initial angle, otherwise its first zero if one exists, and the ceiling for a persistent deficit. The answer is
\begin{equation}
 V_-(B)=\sum_{i=1}^4\tau_i+\frac{[-\vartheta]_+}{M(d)} .
 \label{eq:inend}
\end{equation}
The deficit first becomes strictly positive above $B\simeq51.68874852$. The scalar sign test at the ceiling is given in Note V.

\paragraph{Outward selection.}
Write $m=1/B$, $x=\sqrt{B(1-p)}$, $h=P(p)$ and let $N(y)=h-B(p-y)$ with $z\le y<p$. Use $J=h-B(p-u)$, $E=B(1-u)-1$. The winning limiting profile, in flight order, is $\Pi_0(S,P_p)$, $J$ to $N_y$, and $\min(J,E)$ from $N_y$ to $G$. Define
\begin{align}
 V(x)&=B C_B(S,P_p)/t_0+B\int_y^p f(u,J)\,\dd u+
 B\int_y^1 f(u,\min(J,E))\,\dd u,\nonumber\\
 A(x)&=B\int_y^p[g(u,J)+g(u,\min(J,E))]\,\dd u,\qquad
 \mathcal D(x)=V(x)-\frac{A(x)}{M(p)} . \label{eq:continuation}
\end{align}
The last part of the outgoing leg contributes time only. The derivative of $\mathcal D$ is the stationary test. Differentiate with the common junction split at $J=E$. Its moving boundary terms cancel. The terminal angle removed beyond $p$ has an integrable square-root singularity in $u$, made regular by $x$. Thus $\mathcal D'(0)=-2/[(1+2k)\sqrt{2(1+k)}]$. Let $x_D$ be the unique zero of $\mathcal D'$ in the retained bracket of Note IV. With $B_\dagger$ determined by $A(x_D)=0$,
\begin{align}
 x_*&=\begin{cases}
 \text{the root of } A(x)=0 \text{ in }[0,x_D],&B_*\le B<B_\dagger,\\
 x_D,&B\ge B_\dagger ,
 \end{cases}\nonumber\\
 V_+(B)&=V(x_*)+\frac{[-A(x_*)]_+}{M(1-x_*^2/B)},\qquad
 2.63239653680<B_\dagger<2.63239653681 .
 \label{eq:outend}
\end{align}
The derivative test alone would be insufficient. The time cuts in Note IV exclude the rest of the domain, and the comparison of priced interfaces justifies this continuation at the selected point. For example, at $B=5$ the endpoint $p=s$ is a one-sided local minimum since the preparation costs a positive multiple of $\sqrt{p-s}$ to leading order. Its time exceeds 82 min, while the point $p=1$ already costs less than 55 min. A claim of unimodality on the entire feasible interval would be false.

\subsection{Deadline inversion and numbers of switches}
Put $T_c=T_-(B_c)$, $T_e=T_-(B_e)$, $H_0=H_o(B_0)$, $H_2=H_o(2)$. In the table $T_{+,s}^{-1}$ is the inverse on $B>2$, extended to the limiting cap 2. The time $T_i$ is a right limit. Symbols $T_+$ and $T_-$ in this part denote dimensional times. Equation~\eqref{eq:inverse} gives Table~\ref{tab:dead} from Theorem~\ref{th:curves}. In particular, at 150 min the outward loop and upper cusp both give $75.54373\ \cunit$ to rounding. At 100 min the outward loop has an open threshold of $103.97083\ \cunit$, whereas the inward loop has an attained minimum of $180.07750\ \cunit$.

\begin{table}[tb]
\centering
\caption{Loop deadline costs in case A. Multiply column three by $\sigma$. The endpoint tests apply before rounding. Times in minutes are $H_0\simeq239.8904$, $H_2\simeq229.4214$, $T_2\simeq123.7332$, $T_*\simeq110.5271$, $T_i\simeq219.1459$, $T_c\simeq198.8890$ and $T_e\simeq25.0519$.}\label{tab:dead}
\small\medskip
\begin{tabular}{@{}lllc@{}}
\toprule
Loop & Deadline & Dimensionless peak infimum & Attained\\
\midrule
Outward & $T>H_0$ & $B_0$ & Yes\\
 & $H_2<T\le H_0$ & $H_o^{-1}(T)$ & No\\
 & $T_2\le T\le H_2$ & $2$ & No\\
 & $T_*<T<T_2$ & $T_{+,s}^{-1}(T)$ & Yes\\
 & $\Tmin<T\le T_*$ & $T_{+,s}^{-1}(T)$ & No\\
\midrule
Inward & $T\ge T_i$ & $B_i$ & No\\
 & $T_c\le T<T_i$ & $T_-^{-1}(T)$ & No\\
 & $T_e<T<T_c$ & $T_-^{-1}(T)$ & Yes\\
 & $\Tmin<T\le T_e$ & $T_-^{-1}(T)$ & No\\
Both & $T\le\Tmin$ & $+\infty$ & ---\\
\bottomrule
\end{tabular}
\end{table}

\paragraph{A worked deadline.}
Consider $T=150$ min in Table~\ref{tab:costs}. At $B=2$ the shortest upper-cusp flight takes $123.733236$ min. The outward-loop time infimum at this very cap is $229.421447$ min. As $B$ tends to 2 from above it tends to $123.733236$ min. Thus every cap just above 2 admits a strict outward loop within the deadline. Exactly 2 does not. The two entries have the same numerical boundary $2\sigma$ but differ in attainment. For $T=250$ min even an outward loop can be flown at $B_0$, since there is positive time slack.

\begin{table}[htbp]
\centering
\caption{Peak specific charge in $\cunit$ for case A. A dagger denotes an unattained infimum. An unmarked finite value is a minimum. A dash denotes infeasibility at every finite cap. The symbols refer to the unrounded values.}\label{tab:costs}
\small\medskip
\begin{tabular}{@{}rrrrr@{}}
\toprule
Deadline (min)&Outward loop&Inward loop&Upper cusp&Lower cusp\\
\midrule
30 & $314.906^{\dagger}$ & $300.340$ & --- & ---\\
80 & $134.727^{\dagger}$ & $199.343$ & $833.595$ & $833.595^{\dagger}$\\
100 & $103.971^{\dagger}$ & $180.077$ & $146.584$ & $586.955^{\dagger}$\\
120 & $79.353$ & $165.128$ & $84.013$ & $586.955^{\dagger}$\\
150 & $75.544^{\dagger}$ & $146.626$ & $75.544$ & $586.955^{\dagger}$\\
200 & $75.544^{\dagger}$ & $117.449^{\dagger}$ & $75.544$ & $586.955^{\dagger}$\\
235 & $72.460^{\dagger}$ & $113.438^{\dagger}$ & $73.072$ & $586.955^{\dagger}$\\
250 & $70.766$ & $113.438^{\dagger}$ & $70.766$ & $586.955^{\dagger}$\\
\bottomrule
\end{tabular}
\end{table}

\paragraph{What is counted as a switch.}

Count changes between $-B,+B,c'$ up to sets of measure zero, excluding initial charging and final neutralization. For attained loop time minima in case A, the comparison leaves at most four monotone legs and at most two changes of law. The outward sequence is $-B,+B,-B$. Inward it is $+B,-B$ below $\Bdir$, $-B$ at $\Bdir$, and $-B,c',-B$ above it. The centre law varies continuously. The statements concern surviving minimizers. With positive time slack at $B_0$, arbitrarily many short excursions near $S$ may be inserted into an outward peak minimizer. Their individual durations are $O(\sqrt{|\Delta u|})$. No finite count applies to all such flights.

\section{Critical behaviour and changes of the optimal route}\label{sec:critical}
The short list of controls suggests that the symmetry of a fastest loop might be lost exactly when its control law changes. To test that possibility we must locate a switch relative to the \emph{crossing}, since a switch outside the marked loop can change the preparation without affecting either flank.

\subsection{Reflection and control changes}
Reflect the inertial trajectory about the meridian through the turn and reverse time. In the marked loop this symmetry is equivalent to equality of the two momentum graphs when read away from the turn. Necessity follows from the radial and tangential velocities, and sufficiency from the common time and angle densities. The initial and final circles have different momenta. The symmetry concerns only the marked loop.

In case A the outward flanks agree up to $\xi_B$ in Eq.~\eqref{eq:shortangle}. After that point their angular sum is strictly increasing as a function of the common coordinate, as shown in Appendix~\ref{app:attained}. Hence the three equations
\begin{align}
 \chi(B)&=\int_{w_B}^{\xi_B}g(u,J_B)\,\dd u=0,\label{eq:sym}\\
 2\chi(B)&+\int_{\xi_B}^{1-1/B}[g(u,J_B)+g(u,E)]\,\dd u=0,\label{eq:axis}\\
 L(B)&=0\label{eq:endplus}
\end{align}
locate, respectively, the last symmetric crossing, a purely radial return velocity at the crossing and loss of attainment. In increasing order these caps are about $2.06518439$, $2.11341364$ and $2.38112396$. The charge sequence is unchanged across the first two tests. At the first test an existing switch moves through the crossing. At the second, one angular velocity vanishes while radial speed remains nonzero. Inward the symmetric interval ends at $\Bdir\simeq7.76973415$. Both switches of the new centre portion lie in the marked loop for $\Bdir<B<B_e$ (Note V). The charge remains negative.

\begin{figure}[tb]
\centering
\includegraphics[width=.985\linewidth]{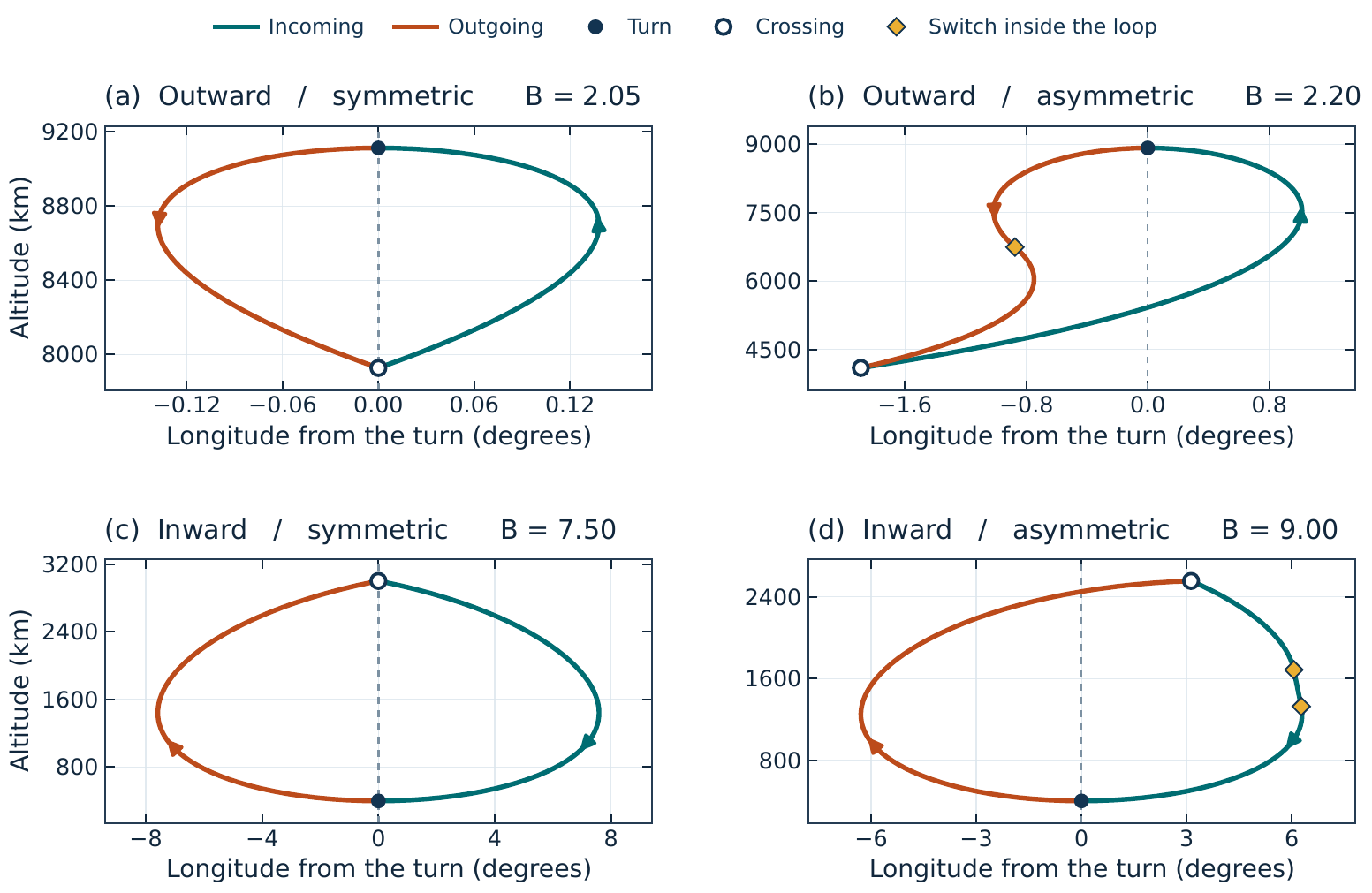}
\caption{Reflection of the fastest transverse loop in case A. The two parts run between the crossing and the retrograde turn. The diamond marks a change of law. In the last panel both changes occur at negative charge. The two axes have different scales. Physical intersection angles must be evaluated using velocities.}\label{fig:reflection}
\end{figure}

To compare the flanks in Fig.~\ref{fig:reflection}, place the retrograde turn on the zero meridian and reflect the incoming track about the vertical dotted line. For a symmetric loop the two arcs then coincide. In the outward example with $B=2.20$ the displaced crossing is visible even though the entire flight still has the same sequence of controls. In the inward example with $B=9$ the two diamonds delimit a segment on the centre curve. Both the geometry and the control structure have changed.

Let $\Delta\theta$ denote the absolute difference of the two signed angular integrals, both read away from the turn, and let $\delta=B-B_{\mathrm{sym}}>0$ with the corresponding threshold. For the outward path the angular zero moves by
\[
 x-\xi_B=\mathcal L\delta+O(\delta^2),\qquad
 \mathcal L=-\frac{\chi'(B_{\mathrm{sym}})}{g(\xi_{B_{\mathrm{sym}}},k)}>0 .
\]
On the additional interval $J_B-E=2B(u-\xi_B)$. Integration of the first variation gives
\[
 \Delta\theta_+=B_{\mathrm{sym}}g_j(\xi_{B_{\mathrm{sym}}},k)\mathcal L^2\delta^2+O(\delta^3).
\]
Inward, $E-[P(s)-B(u-s)]=(1-s)\delta$. This gap is already present over an interval of nonzero limiting length. If $x_D$ is the crossing at $\Bdir$ and $q_D$ the root $E(q_D)=c(q_D)$ there, then
\[
 \Delta\theta_-=(1-s)\delta\int_{x_D}^{q_D}g_j(u,E_{\Bdir}(u))\,\dd u+O(\delta^2).
\]
Here $E_{\Bdir}$ denotes $E$ at the direct cap. The opening centre portion has width $O(\delta)$ and contributes $O(\delta^2)$. In case A the leading coefficients are about 1.374 and 0.1130 rad, respectively. The difference in powers follows from the length on which the two controls have produced unequal momenta. These are one-sided expansions of the selected profiles. They require no assumption about a pair of mirror-related global solutions.

\subsection{How a time minimum is lost}
At the upper endpoint of the attaining band put $B_l=B_*$ or $B_e$. Let $h$ be the distance in reciprocal radius between the crossing and its limiting stop, measured from the appropriate moving endpoint. Regularization of the angle integral gives a term $C(B_l)\sqrt h$ from the omitted terminal segment. The complete overlap angle has a simple zero at $B_l$. For the two profiles in case A the endpoint coefficients do not cancel (Note V). Equating the two terms gives $h\sim \kappa (B_l-B)^2$. Outward both radial speeds tend to zero and the two tangent lines approach each other. Inward only one radial speed vanishes and the acute angle approaches approximately $49.06^\circ$. The approach to a radial stop alone can destroy admissibility. The one-sided expansions in Note V give continuous first derivatives of the two time curves at these losses, with unequal second derivatives.

This argument is local to the stated branches. For example, the sign $j<0$ at the turn can be lost even with a transverse intersection elsewhere. In case A let $y\downarrow z$, take the same graph on each flank, set $l=u-y$, and use $j=N(y)-l$ for $0\le l\le h$ followed by $j=N(y)+l-2h$ to $10h$, at cap 20. At $y=z$ the first part is retrograde for $l>0$. On the second part $F=(2+2k)l-4kh+O(h^2)$. The signed angle is negative at $2h$ and positive at $10h$ for small $h$, by scaling $l$ by $h$. The crossing persists for $y>z$ sufficiently close to $z$. At the limit the turn has zero angular momentum. The two local tests of radial stopping and tangency therefore do not exhaust all possible limits. The bounds of Note III compare flights prior to passage to a limit.

\begin{figure}[htbp]
\centering
\includegraphics[width=.98\linewidth]{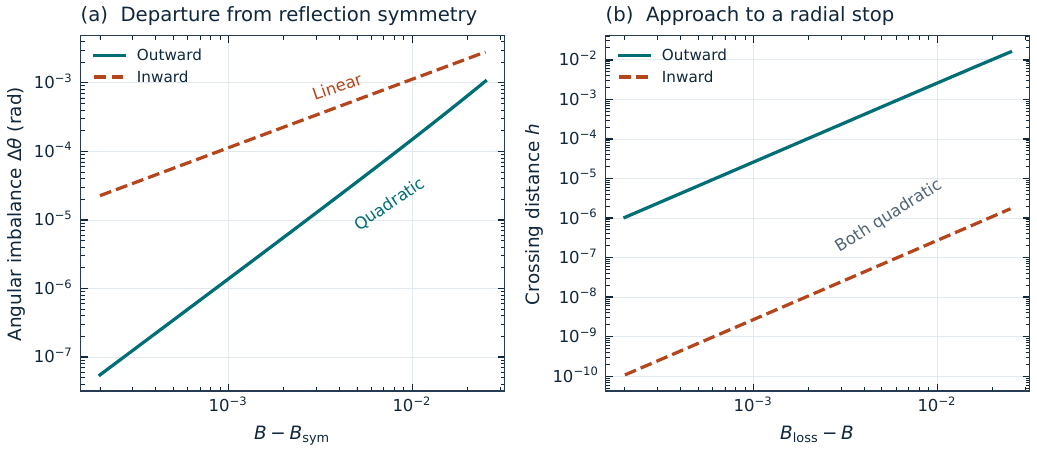}
\caption{Local behaviour of the selected loops in case A on logarithmic axes. (a) The angular imbalance grows quadratically for the outward loop and linearly for the inward loop. (b) The distance in $u$ from the crossing to the limiting stop vanishes quadratically in both cases. Here $B_{\rm loss}$ denotes $B_*$ or $B_e$. Numerical evaluations of the full profiles illustrate the expansions of Section~\ref{sec:critical}.}\label{fig:scaling}
\end{figure}

Figure~\ref{fig:scaling} separates these two local tests. The first starts with the last symmetric profile and follows it to larger $B$. The second approaches the loss of the minimizing loop from smaller $B$. In each panel an offset is measured from the corresponding event for that loop, so equal offsets do not mean equal caps.

\section{Competition between routes as the initial circle varies}\label{sec:competition}
\subsection{Why a two-parameter diagram is needed}

A critical point on a specified route affects the fastest transfer only while that route is competitive. A second route can become faster before the proposed transition. We therefore vary the initial frequency ratio as well as the cap. A \emph{route} specifies an ordered set of radial stops and the associated control segments. Its \emph{branch} is the resulting time as a function of the parameters. We refer to a curve where two competing time infima are equal as a \emph{tie}. Such a curve can separate two different limiting constructions, even if neither side has an attaining flight.

\begin{figure}[tb]
\centering
\includegraphics[width=.997\linewidth]{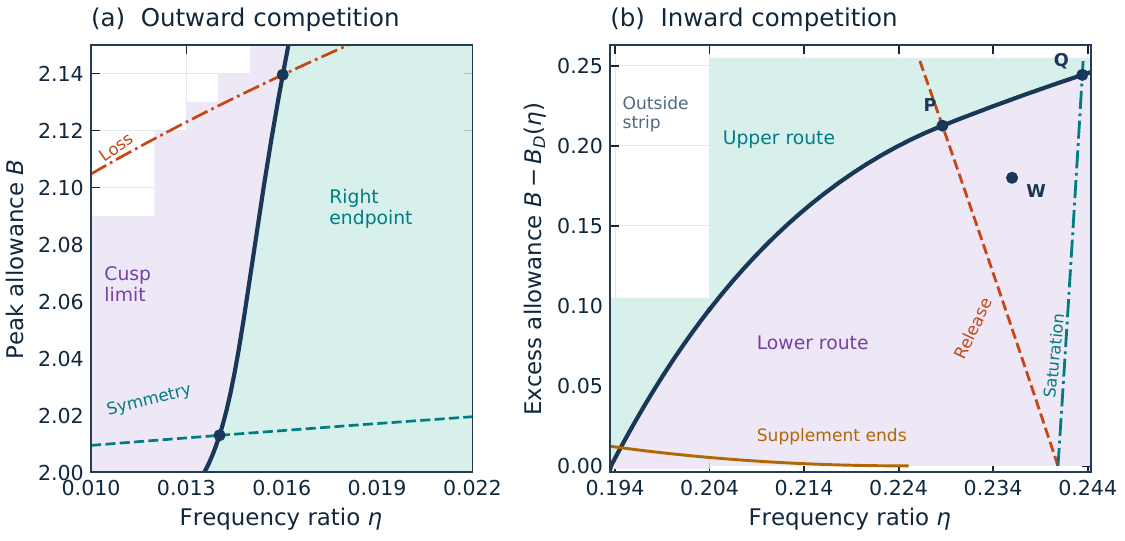}
\caption{Route comparisons in restricted domains. Navy curves show equal infima. (a) The cusp limit competes with the right endpoint of Eq.~\eqref{eq:outtie}. The dashed symmetry and dash-dotted loss curves describe the family through $U$, including portions on which it is slower. (b) The two strips of Notes IX and X. The angle supplement ends on the ochre curve. The interior turn lies between the dashed release curve and the dash-dotted saturation curve on the lower route. P and Q mark contacts with the tie. W is the strict witness. White regions are outside the indicated comparisons. The right ordinate measures the excess over the direct cap at each initial frequency ratio. The lines are numerical continuations of the defining equations. The proof domains are specified in the text and Table~\ref{tab:regions}.}\label{fig:regions}
\end{figure}

Figure~\ref{fig:regions} is a parameter diagram, sometimes called a phase diagram of the optimal routes. A point represents one control problem. Moving across the plot changes the inputs to that problem. In comparison, the state plane in Fig.~\ref{fig:triangle}a follows a particle during a single transfer. In either panel of Fig.~\ref{fig:regions}, a vertical line keeps the initial orbit fixed. Crossings of the dark solid line change the preferred route. A crossing of a subsidiary curve changes a property of a specified route, which can be slower there. White regions are outside the comparisons shown.
Using $\eta$ and $B$ as independent parameters removes the dimensional scale of the terminal orbit. A dimensional charge comparison at different $r_f$ must restore $\sigma$. Note VI gives the order $2<B_{\mathrm{sym}}<B_a<B_*<8/3$ on the outward family through $U$, with $B_a$ defined by Eq.~\eqref{eq:axis}. The projected direct inward family satisfies $\Bdir<B_e$. These statements locate changes on specified families. Other routes can be faster, or the preparation assumed in a construction can cease to be feasible.

\subsection{Outward loops at small frequency ratios}
In the following five regions the upper bound on $\eta$ is $.022$. The lower bound depends on the cap as follows,
\[
\begin{array}{c|ccccc}
 B&(2,2.09]&(2.09,2.12]&(2.12,2.13]&(2.13,2.14]&(2.14,2.15]\\
 \min\eta&.010&.012&.013&.014&.015 .
\end{array}
\]
Let $p_z$ solve $P(p_z)=B(p_z-z)$. Define $\mathcal T(p)=t_0V(x)/B$ and $\mathcal A(p)=A(x)/B$ using Eq.~\eqref{eq:continuation}, $p=1-x^2/B$, now with the new orbit parameters. Put $r=1$ for $\mathcal A(1)\ge0$ and otherwise take the root $\mathcal A(r)=0$ in $(p_z,1)$. In these regions Note VII bounds all other orders and gives strict concavity on the competitive interval. Thus
\begin{equation}
 T_+=\min\{\mathcal T(p_z),\mathcal T(r)\},\qquad
 \frac{\mathcal T(r)-\mathcal T(p_z)}{r-p_z}=0\quad\text{at a tie}. \label{eq:outtie}
\end{equation}
The left endpoint loses the retrograde turn. The right endpoint is a strict minimizer precisely if $\mathcal A(1)>0$ and $\mathcal T(1)\le\mathcal T(p_z)$. The tie meets the symmetry condition near $(.014043,2.012985)$ and the loss condition near $(.016032,2.139548)$. A tie after the loss can compare two distinct unattained limits.

\subsection{Inward loops and the sign of the time difference}
Measure time in units of $t_0$ for the remainder of this section. The upper route uses a prograde stop $P_d$ after the first visit to $G$. Its time $T_P$ is given by the corresponding chord or direct-entry expression in Eq.~\eqref{eq:negwhole}, divided by $t_0$. A lower route returns through $N_v$. In the parameter ranges of Table~\ref{tab:regions}, Notes VII--X give
\begin{equation}
 T_-/t_0=T_P+\min(0,\Delta),\qquad
 \Delta=T_N-T_P,\qquad
 \text{attainment}\ \Longleftrightarrow\ \Delta\ge0 . \label{eq:competition}
\end{equation}
Here $T_N$ denotes the competing lower-route limit as defined in each comparison. Only the upper route attains equality. A regular tie has slope $-\Delta_\eta/\Delta_B$ in the $(\eta,B)$ plane when $\Delta_B\ne0$. The two derivatives must use the same independent variables. Replacing $B$ by $\varepsilon=B-\Bdir(\eta)$ changes the slope by $-\Bdir'(\eta)$.
\begin{table}[tb]
\centering
\caption{Domains of all-route inward comparisons. Each row requires both restrictions and has its own supporting estimates. The rows are ordered by increasing initial frequency ratio.}\label{tab:regions}
\small\medskip
\begin{tabular}{@{}cll@{}}
\toprule
Note & Orbit restriction & Cap restriction\\
\midrule
VII & $.08812\le k\le.08858$ & $5.625\le B\le\Bdir+10^{-4}$\\
IX & $.1935\le\eta\le.204$ & $-.002\le\varepsilon\le.105$\\
X & $.204\le\eta\le.24433$ & $0\le\varepsilon\le.255$\\
VIII & $.24432\le\eta\le.24660$ & $5.3736\le B\le5.3753$\\
\bottomrule
\end{tabular}
\end{table}

\subsection{An interior radial turn on the lower route}\label{sec:bridge}
We give the selection rule in the strip of Note X. Define $S_0=P(s)-B(u-s)$, $L_y=N(y)+B(y-u)$, $J_v=N(v)+B(u-v)$ and $y_s$ by $L_{y_s}(s)=P(s)$. The route is $S,N_y,N_v,G$ with $y_s\le y\le1$ and $v=s-t^2$. The unknown $t$ in this paragraph parametrizes the lower stop. Using the density in Eq.~\eqref{eq:price}, define
\[
 j_U=\min\{L_y,\max(S_0,R_\beta)\},\quad
 j_R=\min\{J_v,L_y\},\quad
 j_X=\min\{c,J_v,E\}.
\]
The angle and the cost difference are
\begin{align*}
 H&=\int_s^y [g(u,j_U)+g(u,j_R)]\,\dd u,\\
 D&=\int_s^y f(u,j_U)\,\dd u+\int_v^y f(u,j_R)\,\dd u
    +\int_v^1 f(u,j_X)\,\dd u-T_P-\beta H .
\end{align*}
Only the angle between the limiting visits to $s$ enters $H$. The part of the return between $s$ and $v$ follows the second visit and carries no angle constraint. The symbol $D$ in this local calculation denotes a cost difference, distinct from the field coefficient.

Minimize the reduced expression at fixed $(\beta,y)$ by solving $D_t=0$ on $(0,.080)$. A bar denotes evaluation there. Let $\bar\Psi=\overline{D_y}$, solve $\bar\Psi(\beta_0(y),y)=0$, and put $J(y)=\bar H(\beta_0(y),y)$. At $\varepsilon>0$ the selection is
\begin{equation}
 y_*=\begin{cases}
 1&J(1)\le0,\\
 J^{-1}(0)&J(y_s)<0<J(1),\\
 y_s&J(y_s)\ge0 .
 \end{cases}\label{eq:select}
\end{equation}
At $\varepsilon=0$ the endpoints coincide. At the selected $y_*$ take the zero of $\bar H$ in price, or the ceiling $1/M(d)$ if a deficit remains. Then $\Delta=\bar D$. A deficit at the ceiling is possible only at $y_*=1$. Its disappearance is tested by $\bar H(1/M(d),1)=0$, separately from release of the turn, $J(1)=0$.

\paragraph{Monotonicity and support.}
The quantitative ingredient of Note X is the interval inequality with $\gamma=6.5$ on $.68\le\beta\le.99$,
\[
 D_{yy}+2\gamma H_y-\gamma^2(H_\beta+.099)>0 .
\]
In this range the minimizing $t$ is below $.035$, $D_{tt}>10$, $0<H_t<.99$ and $-4<D_{yt}\le0$. Consequently $(D_{yt}+\gamma H_t)^2/D_{tt}<.099\gamma^2$. Eliminating $t$ preserves strict positivity of $\bar\Psi_y+2\gamma\bar H_y-\gamma^2\bar H_\beta$. Since $\bar H_\beta>0$ and $\bar H_y=-\bar\Psi_\beta>0$, maximizing the quadratic over the tilt and differentiating the zero of $\bar\Psi$ give
\[
 J'=\bar H_y+\bar H_\beta\bar\Psi_y/\bar H_y>0 .
\]
An interior stationary point is therefore unique. Global support uses the price $\beta_*-\gamma(y-y_*)$ clipped to $[.68,.99]$, with constant prices beyond this range. Convexity on the tilted interval and the outward signs of the first derivative on the constant extensions give the lower bound. For $\beta_*<.56$ and $t>.060$ the return profile requires a separate comparison at $.56$ (Note X). The bound for this route has to be combined with the exclusions for the other orders and the strict recovery sequence before Eq.~\eqref{eq:competition} follows.

\paragraph{A strict test of the endpoint alternatives.}
At W, $(\eta,\varepsilon)=(.236,.18)$, a strictly crossing candidate takes less than $4.967385$ time units. At $y=1$ and $y=y_s$ the respective lower bounds exceed $4.969040$ and $4.972483$ (Supplementary Note X, endpoint comparisons). This strict separation rules out both endpoint choices. The limiting turn has $r_{\min}/r_f\simeq1.0068211$. At P and Q in Fig.~\ref{fig:regions} the tie meets the release and saturation curves, respectively, near $(.228629593,.212572555)$ and $(.243428383,.244309636)$ in $(\eta,\varepsilon)$. The local root boxes have nonzero crossing determinants. These tests do not count other possible intersections of secondary curves.

\begin{figure}[htbp]
\centering
\includegraphics[width=.98\linewidth]{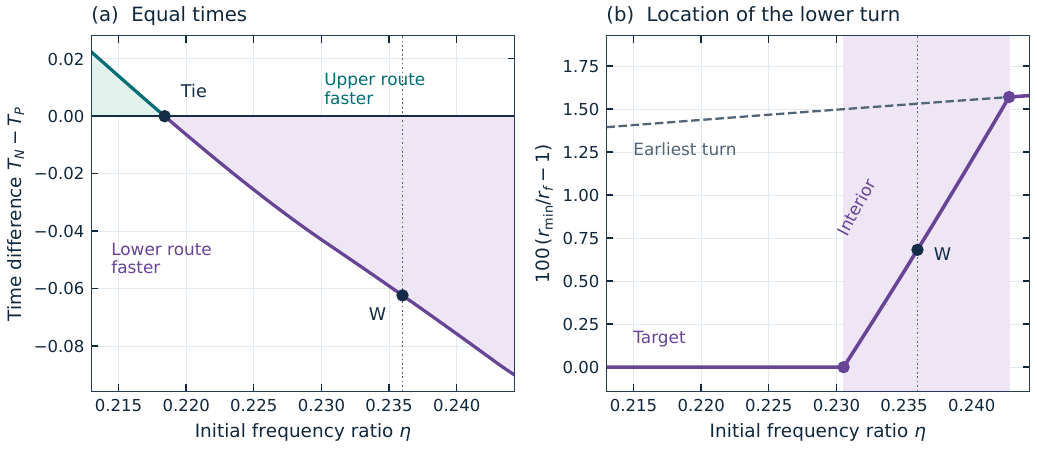}
\caption{Reading the inward diagram along $B-\Bdir=0.18$. (a) Positive $\Delta$ selects the upper route. Negative $\Delta$ selects the lower limiting time. The filled point on the zero line denotes an attained equality on the upper route. (b) Radius of the selected turn on the lower route, measured as a percentage above $r_f$. The dashed graph gives the earliest possible turn. The shaded interval contains an interior optimum. The vertical dotted line passes through W in both panels. The branch in (b) is shown even where the upper route wins in (a).}\label{fig:section}
\end{figure}

\paragraph{A section through W.}
Fix $\varepsilon=B-\Bdir=0.18$ and increase $\eta$. This is a horizontal cut through Fig.~\ref{fig:regions}b, so the dimensional charge and even the dimensionless cap vary along it. The numerical section in Fig.~\ref{fig:section} shows three distinct events. The time difference changes sign at $\eta\simeq0.21842$. On the winning lower route the turn leaves the target at $\eta\simeq0.23054$ and reaches the earliest admissible turn at $\eta\simeq0.24277$. The intermediate arc of this curve contains W. Thus a switch between routes is followed by two changes within one of them.

\paragraph{Why the projected ties move.}
At $\eta\simeq.2031026593$, the equality of two unpriced candidates occurs at $B\simeq5.53519513$. The angle supplement disappears at $5.5409335<B<5.5409337$ and the actual switch occurs at $5.6260746<B<5.6260748$ on the section specified in Note IX. On the section $B\simeq5.374462126$ a projected contact near $\eta=.24432868$ lies strictly inside the lower-route region. The route tie occurs at $.24639876<\eta<.24639879$ (Note VIII). The step at which a particular trajectory loses its crossing can therefore occur away from the boundary at which the fastest route changes.

\paragraph{Coverage of the equal-time curve.}
At $\eta=.204$, Notes IX and X give $B_{\rm eq}\simeq5.62264150$. The domains of Notes X and VIII also overlap, but their certified comparisons do not connect the entire tie. At $\eta=.24433$ the evaluation from Note X gives $B_{\rm eq}\simeq5.38744031$, above the cap range of Note VIII. At $B=5.3753$ the tie of Note VIII is near $\eta=.24626895$. As a numerical check we continued the two cost formulas at 15 intermediate ratios from $.24436$ to $.24618$. Both gave the same candidate cap within $3\times10^{-14}$, for example $B\simeq5.38163967$ at $\eta=.24527$. They share the same saturated construction there. This agreement tests the evaluation of a proposed continuation only. The all-route inequalities have not been established on the intervening portion of the tie.

\section{Discussion}\label{sec:discussion}

\subsection{What changes when the charge can vary?}

Using the dust parameter $L_*$ of \citet{Jontof2012}, the direct transfer has $L_*=1/2$. Equation~\eqref{eq:direct} then gives the local Kepler speed along the whole leg. For a varying charge the total speed need not have this property. The preserved quantity is the mechanical Jacobi integral. The angular momentum can then be redistributed among several legs, even though the energy difference between the circles is fixed.

For case A a monotone descent requires $293.48\ \cunit$. The minimum over arbitrary radial excursions is $70.77\ \cunit$, about $24.1\%$ of the direct value. This comparison allows different flight times. The direct path reaches its release state in about $10.29$ min. A completed loop imposes a second visit to the crossing. Even at the same value of the charge, these two operations can have quite different durations (Table~\ref{tab:release}).

\subsection{The physical meaning of an open endpoint}

There are several ways to approach a boundary of the admissible set. At the lower-cusp threshold the radial acceleration at rest vanishes. At the inward-loop threshold there is just enough angular range to meet at a stop. At large caps a nonzero angular increment can concentrate in a layer of vanishing radial width. These mechanisms have different consequences for an observation or a trajectory design. A specified minimum excursion would exclude the first type of shrinking construction. A lower bound on both radial crossing speeds would exclude the second. A cost on charging rate would also affect the rapidly varying profiles used to approach a limiting time.

The number of turns between the marked visits has a separate effect. In case A a crossing enclosing three turns is possible at the unrestricted minimum, whereas a crossing enclosing a single retrograde minimum requires a strictly greater peak (Section~\ref{sec:compound}). Additional turns \emph{outside} the marked loop are already admitted in both problems. Thus the difference persists even if the preparation time and the number of preparations are unrestricted.

\subsection{Scope of the comparisons}

Table~\ref{tab:evidence} identifies the domain of each inference. A comparison described as global includes every admissible competitor for the specified inputs. Extending the same result to other inputs requires new bounds. For instance, tracing the two times into the gap between the domains of Notes VIII and X provides a candidate equality. A third route could still have a smaller time there.

\begin{table}[htbp]
\centering
\caption{Scope of the main results. The radial floor is $r_f$ for the peak and deadline comparisons. The reachability test allows any floor at or below $r_f$.}\label{tab:evidence}
\small\medskip
\begin{tabular}{@{}p{.27\linewidth}p{.30\linewidth}p{.362\linewidth}@{}}
\toprule
Question & Range & Evidence\\
\midrule
\raggedright What marks a loop or a cusp? & \raggedright Regular crossings and local rest with fixed nonzero charge nearby & \raggedright Angular closure, tangent test and a local Taylor expansion\tabularnewline[4pt]
\raggedright Which circles can be paired? & \raggedright All positive frequency ratios & \raggedright Mechanical invariant, forbidden interval and explicit transfer\tabularnewline[4pt]
\raggedright Can more turns lower the peak? & \raggedright $0<\eta<1$, any finite number of exterior turns & \raggedright Geometric lower bound and construction. Inward angular comparison also uses interval signs\tabularnewline[4pt]
\raggedright What does a deadline cost? & \raggedright Four events in case A & \raggedright Reduction of radial orders, interval bounds and recovery by strict flights\tabularnewline[4pt]
\raggedright Which route wins? & \raggedright Restricted domains of Section~\ref{sec:competition} & \raggedright Bounds on competing orders. Numerical continuation supplies the plotted coordinates\tabularnewline[4pt]
\raggedright How do the two inward comparisons join? & \raggedright Intermediate portion of the proposed tie & \raggedright Agreement at 15 numerical sections. A comparison against all routes is open\tabularnewline
\bottomrule
\end{tabular}
\end{table}

The attainable region of a grain with a specified charging law is contained in the one considered here if its dynamics obey the same force law and charge bound. The large dimensional values in case A set a reference scale. Application to a particular grain or vehicle requires its charging and discharge dynamics, the field geometry and the relevant perturbations. The analysis excludes a tilted or time-dependent dipole, motion out of the equatorial plane, drag, charge-induced recoil and a prescribed terminal longitude. It optimizes peak specific charge. No conclusion about the required electrical energy or the stability of a controlled trajectory under disturbances follows from the peak alone.

The interval comparisons concern the stated mathematical model and parameter domains. The trajectory integrations check endpoint velocities and crossings in that model. Their small residuals do not quantify model error. The two-parameter results allow a comparison with every admissible route in the specified strips. They leave open portions of the equal-time boundary and the number of secondary contacts outside the local root enclosures.

\section{Conclusions}\label{sec:conclusions}

The ability to change the charge does not remove the constraint linking a pair of oppositely directed Kepler circles. When the paired radius is accessible, a finite transfer exists exactly inside synchronous orbit. The same equations give a slope bound in a reduced state plane. A single compulsory passage through that plane fixes the minimum peak even after arbitrary finite radial excursions.

The four geometric events separate three mechanisms. An outward loop and an upper cusp can be appended at the unrestricted minimum if an earlier charged visit to the target is allowed. A lower cusp requires a strict local acceleration inequality. A single inward loop requires enough positive angle to obtain a transverse crossing. This last obstruction depends on both flanks and leads to a scalar test valid for all admissible initial circles.

For the reference pair the four deadline relations specify both the cost and its attainment. A fastest loop can lose reflection symmetry before it ceases to exist. Its last crossing can fail at a nonzero intersection angle. Varying the initial circle introduces a further change in the identity of the fastest route. The interior-turn comparison shows why the optimum can be missed by comparing only the two limiting choices of turn radius.

\Needspace{16\baselineskip}
\section*{Statements and declarations}
\noindent\textbf{Funding.} The author received no specific funding for this work.

\noindent\textbf{Competing interests.} The author declares no competing interests.

\noindent\textbf{Data and code availability.} The software, numerical data, interval enclosures and source tables for the figures are associated with the Zenodo record \archive\ \citep{HestaphinData}. All data are generated from the model. No observational data were used.

\noindent\textbf{Supplementary information.} The accompanying mathematical supplement contains the proofs of the route comparisons, the construction of strict approximating flights and the parameter ranges for the computational inequalities. Appendix~\ref{app:map} relates those arguments to the main results.

\Needspace{11\baselineskip}
\appendix
\numberwithin{equation}{section}
\section{Comparison of inward-loop angles}\label{app:angle}

\subsection{Boundary geometry and admissible candidates}

In this appendix derivatives of graphs are with respect to their arguments. Implicit differentiation for $J=P$ or $N$ gives
\begin{equation}
 J'=\frac{1-uJ^2}{u^2J-k},\qquad
 J''=-\frac{J^2+4uJJ'+u^2(J')^2}{u^2J-k}. \label{eq:boundaryprime}
\end{equation}
On $[z,1]$, $-1\le N\le0$ since $F(u,-1)=-(1-u)^2$ and $N(1)=-1$. Thus $N$ decreases and is convex there. On $[\ell,z)$, $N>0$ decreases because $uc^2=k^2/u^3<1$. The branch $P$ increases up to $s$ and then decreases. Indeed a stationary point satisfies $uP^2=1$ and corresponds to a prograde neutral circle. On the upper branch $u^{3/2}>k$ and the prograde circular value of $\mathcal J$ is strictly monotone there, giving just $S$.

For the smaller root $v(p)$, write $v_p=v'(p)$. Then
\begin{equation}
 v_p=\frac{v^2p-k}{1-vp^2},\qquad
 v''(p)=\frac{v^2+4vpv_p+p^2v_p^2}{1-vp^2} . \label{eq:vprime}
\end{equation}
The outer root has $1-vp^2>0$ for $0\le p\le p_U$. The turning point of $v$ occurs at $p_0$ when this point is in the search range. Where $v_p\le0$, $v\ge\ell>kp$ implies $-k\le v_p\le0$. Where $v_p>0$, $v''>0$. For the positive part of $N$ extending to $p_0>p_U$ the same lower estimate on $v_p$ follows from $\ell>kp_0$ and $vp^2<1$.

Write $v_U=v(p_U)$. The interval checks in Appendix~\ref{app:interval} yield
\begin{align}
 0.30&<v_U<0.56,\qquad 2.58<B_U<3.61,\nonumber\\
 -N(2/3)&>B_U(2/3-z),\qquad
 1-v_U p_U^2-B_U(v_U^2p_U-k)>0 . \label{eq:cert}
\end{align}
Hence $v\le\max(z,v_U)<0.56$. The crude bound $\mathcal B(p)<1.807/0.44$ gives $1+\mathcal B(p)v'(p)>0$, proving that $\mathcal B$ increases strictly. This proves existence and uniqueness of $p_c$. On the required upper branch up to $v_c$ when $p_c>p_0$, Eq.~\eqref{eq:cert} and $v''>0$ give $P'>B$. Wherever $N>0$, $N'\le-1/k<-B$.

The final line $E$ satisfies the identity
\begin{equation}
 F(u,E)=(u-v_c)(1-u)
 \left[B^2u^2+B(1-p_c)u+\frac{1-2kB}{v_c}\right] . \label{eq:factorE}
\end{equation}
All three coefficients are positive. Thus $N<E<P$ on $(v_c,1)$. For $\ell\le u<v_c$ one has $E>P$ if $p_c>p_0$ and $E<N$ if $p_c<p_0$. At equality $v_c=\ell$. The initial rising line of $H_p$ stays below $P$ on $(v,v_c]$ when present, and above $N$ until the switch. Its intersection with $E$ satisfies $d_p\ge v_c$ by $Bv'<1$ on the upper branch. These facts establish feasibility and simple endpoint roots for all the candidate graphs.

\subsection{The unavoidable retrograde angle}

Let the radial minimum of an arbitrary inward loop be $N_y$, with $n=n(y)=-N(y)>0$ and crossing coordinate $x<y$. On each flank,
\[
 j(u)\le L_y(u)=-n+B(y-u),\qquad u_0=y-n/B .
\]
Closure requires a positive contribution on at least one flank. Thus $x<u_0$ and $u_0\ge z$, because $j=0$ requires $u\ge z$. Convexity of $N(u)+B(u-z)$ on $[z,1]$, its zero at $z$ and its strictly negative value at $2/3$ imply $y>2/3$. Further, $N(y)+By\le B-1$ by the same convexity and $B(1-z)>1$. In particular $L_y\le E$ and $u_0\le u_1=1-1/B$.

On $[u_0,y]$, $N\le L_y\le0$ by convexity. For $j<0$,
\begin{equation}
 g_j=\frac{2u-\lambda+kj}{F^{3/2}}>0, \label{eq:gj}
\end{equation}
because the numerator is $F+u^2j^2-kj$. Setting $L_y=-nt$ bounds the lost angle on each flank below by
\begin{align}
 m_B(y)&=\int_{u_0}^y\frac{-L_y}{\sqrt{F(u,L_y)}}\,\dd u
 =\frac1B\int_0^1\frac{t\,\dd t}{\sqrt{(1-t)\mathcal Q(y,t)}},\nonumber\\
 \mathcal Q(y,t)&=(1+t)(y/n)^2+\frac{2t^2}{B}(y/n)
 -\frac{(1-t)t^2}{B^2}-\frac{2(1/B-k)}{n^3} . \label{eq:mBy}
\end{align}
Here $n\le1$, $n'\ge0$, $1/B>k$ and
\[
 n-yn'=\frac{3y-2\lambda-3kn}{y^2 n+k}>0\quad (y>2/3).
\]
Consequently $\mathcal Q$ increases strictly with $y$ and $m_B(y)\ge m_B(1)$, with equality only at $y=1$. At fixed $y=1$, increasing $B$ raises $E$ and shortens the negative part of the interval, so $m_B(1)$ decreases strictly.

\subsection{The greatest available prograde angle}\label{app:positive}

Extend each flank from the crossing outwards to the adjacent radial stop $(v,p)$, where $v\le x$. Initial and final circular states count as stops. Extending the graph can only add to the integral of its positive part. The bound $j\le E$ holds along this extension by the slope constraint from $N_y$. We bound the positive contribution by the maximum of $\int_{v(p)}^{u_1}g(u,H_p)\,\dd u$ over $I_B$.

\paragraph{Upper boundary.}
If the outer end is on $P$, Eq.~\eqref{eq:factorE} requires $p_c\ge p_0$ and $v\le v_c$. The slope bounds imply $p-B(u-v)\le j\le H_p$. Even on the portion $u<z$ one has
\[
 2u-\lambda+kj\ge p(v^2p-k)+(2-kB)(u-v)\ge0 .
\]
Thus Eq.~\eqref{eq:gj} permits raising the graph to $H_p$. This step is needed since $g_j$ can be negative elsewhere in the positive-momentum region.

\paragraph{Lower boundary at or inside the rest radius.}
In this range $g$ increases for $j\ge0$. If $v\ge v_c$ use $E$ starting at $v_c$. If $v<v_c$ feasibility requires $p_c>p_0$. Replacing the initial ordinate by $P(v)$ gives the upper-boundary comparison. Both replacements give upper bounds on the prograde angle.

\paragraph{Lower boundary outside the rest radius.}
Here $0<p\le p_*=\min(p_0,p_c)$ and $h_0=p+Bv\le B-1$. The numerator of Eq.~\eqref{eq:gj} increases along the actual graph at rate at least $2-kB>0$. It is nonpositive at $v$ and nonnegative at $z$. Let $r$ be its zero and let $q_m=j(r)-Br$. Compare the graph with
\begin{equation}
 \widehat j(u)=\min\{E(u),\max(h_0-Bu,q_m+Bu)\}. \label{eq:hat}
\end{equation}
Up to $r$ the two inner lines lie below the actual graph and increase the integral by lowering $j$. Beyond $r$ the rising line bounds the actual graph from above until clipped by $E$, which itself is an upper bound. Raising $j$ now increases the positive contribution. The declining line lies above $N$ until $z$ by $N'<-B$. Where $v<v_c$, $P'>B$ controls the upper constraint up to $v_c$. Elsewhere Eq.~\eqref{eq:factorE} controls it. For $u\ge z$ only the nonnegative portion is needed.

Hold $q_m$ fixed and increase $p$ to $p_*$. Then $v$ decreases, $h_0$ increases, and the break $w_0=(h_0-q_m)/(2B)$ moves right with $\widehat j(w_0)=(h_0+q_m)/2>0$. The line after this break and its clipped continuation are independent of $p$. The preceding feasibility comparisons persist. In the declining piece use $\xi=u-v(p)$, $J=p-B\xi$. The numerator of the derivative of $g$ with respect to $p$ at fixed $\xi$, with denominator $F^{3/2}$, is
\begin{align}
 D_1&=2u-\lambda+kJ-J(1-uJ^2)v',\qquad D_1(0)=0,\nonumber\\
 \frac{\dd D_1}{\dd\xi}
 &=2-kB-v'(-B-J^3+3BuJ^2)\ge2-2kB-kp^3>0.
\end{align}
The last inequality uses $-k\le v'\le0$ and $0\le J\le p\le0.807$. The derivative is integrable at $\xi=0$ since $F$ has a simple root. Boundary terms at the moving break cancel except for $-v'g(w_0,\widehat j(w_0))\ge0$ from the translation. Hence increasing $p$ cannot reduce the angle. At $p_*=p_c$ the envelope is $E$. At $p_*=p_0$ the two boundaries meet and the upper-boundary comparison applies.

A prograde dwell cannot increase this bound. On the positive part of $P$ with $P\le E$ the required slope exceeds $B$, and on the positive part of $N$ it is below $-B$. At the common endpoint $u=\ell$ the radial acceleration is nonzero for every bounded charge. Negative dwells only decrease the signed angle.

\subsection{Strictness, the transition and the number of switches}

Subtracting $m_B(1)$ from the largest prograde contribution gives exactly $M_k(B)$. At zero total angle with $M_k=0$, equality in both comparisons requires $y=1$ and the full positive part of a maximizing graph on each flank. A crossing inside either such prograde portion would omit a strictly positive angle. The two outer stops would therefore have to coincide with the visits to the crossing, contradicting nonzero radial velocity.

The largest positive contribution is nondecreasing with $B$. Indeed an earlier maximizing graph remains admissible at any larger bound, and the preceding comparison applies to its positive part. The loss $m_B(1)$ decreases strictly. The interval $I_B$ varies continuously, and removing the integrable endpoint square roots gives continuity of $\Phi$, also when the first segment shrinks to zero. Thus $M_k$ is continuous and strictly increasing. Appendix~\ref{app:interval} establishes $M_k(\Bmin)<0<M_k(B_U)$.

Suppose $p_c>p_0$. Put $\delta=d_p-v$, $Q(\xi)=F(v+\xi,p+B\xi)/\xi$ and $f(p,\xi)=(p+B\xi)/\sqrt{Q(\xi)}$. The substitution $\xi=\delta t^2$ on the rising piece and cancellation at $d_p$ give
\[
 \sqrt{\delta}\,\partial_p\Phi=
 2\delta\int_0^1 f_p(p,\delta t^2)\,\dd t-v'(p) f(p,\delta).
\]
At $p_0$, $v'=0$ and $Q_p<0$ for $\xi>0$, so this derivative is positive. At the other end,
\[
 \lim_{p\uparrow p_c}\sqrt\delta\,\partial_p\Phi
 =-\frac{v'(p_c)p_c}{\sqrt{2[1-v_cp_c^2-B(v_c^2p_c-k)]}}<0.
\]
The maximizer is interior. This establishes a positive initial segment without assuming a unique maximizing $p$.

The transition occurs at $p_c=p_0$, or $B=1/\ell$. With $u=\ell+(1-\ell)t$ the sign of the pure negative half-angle there is the sign of
\begin{align}
 &\int_0^1\frac{m-t}{\sqrt{t(1-t)(t^2+a_1t+a_2)}}\,\dd t,\label{eq:transition}\\
 &m=\frac{1-2\ell}{1-\ell},\qquad
 a_1=\frac{5\ell-1}{1-\ell},\qquad
 a_2=\frac{2\ell(4\ell-1)}{(1-\ell)^2}.\nonumber
\end{align}
As $\ell$ increases, $m$ decreases. The normalized weighted mean of $t$ increases because $a_1,a_2,a_2/a_1$ increase. In fact the derivative of the logarithm of the weight with respect to $\ell$ is increasing in $t$, and its covariance with $t$ is positive. The sign changes at most once. The two opposite signs certified in Appendix~\ref{app:interval} and $\eta=(1-2\ell)/(8\ell^2)$ locate $\eta_t$. For small $\eta$, the pure angle at $p_0$ is negative and the root requires $p_c>p_0$. For larger $\eta$ the root is on the pure negative branch. If $p_0>p_U$, the whole search already lies on this latter branch. Indeed $\dd p_0/\dd k=1/[\ell^2(4\ell-1)]>1.65$, and $p_0<p_U$ at the transition.

\section{Monotone time minimization beyond the projection range}\label{app:projection}

Consider $[a_1,a_2]$ in Eq.~\eqref{eq:envelope}. For any admissible graph put $q_j=j+Bu$ and $\chi=c+Bu$. The former is nondecreasing with slope at most $2B$. The latter is strictly convex with minimum at $m$, allowing either endpoint. For a scalar $h\ge\chi(m)$ define
\begin{equation}
 q_h(u)=\begin{cases}h,&u\le m,\\ \max\{h,\chi(u)\},&u\ge m,\end{cases}
 \qquad
 j_h(u)=\min\{H(u),\max\{L(u),q_h(u)-Bu\}\}. \label{eq:qproj}
\end{equation}
Then $C_B(X,Y)$ is the infimum of $T[j_h]$ over the feasible members of this family.

To see this, compare $q_j$ with $\chi$ on the decreasing part of $\chi$. If the two meet at $r$, take $h=\chi(r)$. Before $r$, $q_j\le h\le\chi$. From $r$ to $m$, $q_j\ge h\ge\chi$. On the increasing portion, $q_j\ge h$ until $\chi$ exceeds $h$, after which $q_h$ equals $\chi$. If $q_j$ is everywhere above on the decreasing part choose $h=\chi(a_1)$. If it is everywhere below there choose $h=\chi(m)$. In all cases $q_h$ lies at least as close to $\chi$ as the original $q_j$. On the right $0\le\chi'\le B$, so $q_h-Bu$ obeys the slope bound. Clipping it to $[L,H]$ preserves the endpoints and cannot increase the distance to $c$ beyond that of $j$. This proves the claim by Eq.~\eqref{eq:F}. The test includes $F>0$ in the open interval and finite integral at either endpoint.

\section{Exclusion of faster cusp detours in case A}\label{app:time}

Use dimensionless time in this appendix. Since $s>z$, the portions connecting $Z$ to $S$ and $Z$ to $G$ can be compared independently. We give the bounds for $B\ge\Bd$.

\subsection{Three endpoint intervals}

Equation~\eqref{eq:boundaryprime} gives $P''<0$ up to $s$. For $s\le u\le1$ put $X=uP^2$, $\rho=uP'/P$, so $-\rho=(X-1)/(X-kP)$. The inequalities $P\le P(s)$, $X<1.390$ and $kP<0.076$ first give $-\rho<0.30$, hence $X$ increases. The stronger bound $X\le P(1)^2<1.275$ yields $-\rho<0.230<2-\sqrt3$. Thus $P''<0$ on the whole open component, and $N''>0$ since $N=2c-P$. On $[0.65,1]$ we use the bounds
\begin{equation}
 |P'|<0.26,\quad |P''|<8,\quad 0\le -N'<1.20,\quad
 \sqrt W/u\ge1,\quad N(0.65)<-0.866 . \label{eq:num}
\end{equation}
The first derivative estimates follow from monotonicity and the endpoint values. For the second derivative use $P\le1.179$ and $u^2P-k=u\sqrt W\ge0.65^2$. The inequality for $W$ follows by concavity of $W-u^2$ on this interval and positivity at both ends.

The fastest monotone graphs meet $c$ at the three coordinates specified by
\begin{equation}
 B(x_Z-z)=c(x_Z),\quad P(s)-B(s-x_S)=c(x_S),\quad
 -1+B(1-x_G)=c(x_G). \label{eq:layers}
\end{equation}
Substitution at $\Bd$ and monotonicity give $x_Z<0.46$, $x_S>0.65$, $x_G>0.9$ and $h=s-x_S<1.055/B$. The endpoint intervals are disjoint. Between them every path must cross all the intermediate layers at speed at most $u^2\sqrt W$.

\subsection{Departure from rest and arrival at the retrograde circle}

Measure total radial variation from $Z$ by $d=\int|\dd u|$. Until $d=x_Z-z$ one has $u\le z+d$ and $j\le Bd$. At fixed $d$ the largest possible $|u'|^2$ under this momentum bound is
\[
 u^4 F(u,\min\{c(u),Bd\}).
\]
This expression increases with $u$ on the feasible part. On the $c$ portion use $W'>0$. On the constant portion use $u(Bd)^2\le k^2/u^3<1$. Thus the first variation interval costs at least the time of the straight $+B$ leg from $Z$ to $x_Z$. Starting towards $u<z$ makes this comparison strict. The rest of the path still has to reach the layers beyond $x_Z$.

For the arrival at $G$ take the last inward crossing of each layer $x_G<u<1$. The remainder must stay at coordinates at least $u$. An upper-boundary contact would force a subsequent leg joining the two boundaries in this narrow interval. Their ordinate separation exceeds 2, whereas the allowed change is at most $B(1-x_G)=1+c(x_G)<1.1$. Thus the next stop is $N_t$ for $u\le t\le1$. Convexity gives $N(t)\le E(t)$ on $[x_G,1]$, so $j(u)\le N(t)+B(t-u)\le E(u)$. This is exactly the endpoint restriction of the projected approach to $G$.

\subsection{Departure from the prograde circle}

Let $t$ denote the largest $u$ reached from $S$ before the first arrival at $x_S$. This is a radial stop or $S$ itself. On the way from $t$ to $x_S$, choose an outward crossing of each layer $u$ from a stop with coordinate $w_0\in[u,t]$. An upper stop gives $j(u)\ge P(w_0)-B(w_0-u)$. For a lower stop, $c(u)\ge c(w_0)$ gives the same lower bound on distance from $c$. Using $P'<B$ yields
\[
 |j(u)-c(u)|\ge [P(t)-B(t-u)-c(u)]_+,\qquad [a]_+=\max\{a,0\}.
\]
For $0\le l\le h$ and $u=t-l$, put
\[
 f_t(l)=\frac1{u^2\sqrt{F(u,\max\{c(u),P(t)-Bl\})}} .
\]
The segment covering $[t-h,t]$ costs at least $\int_0^h f_t(l)\,\dd l$. We bound the possible saving from translating it. On the straight portion $F=u^2(P-j)(j-N)$, $P(t-l)-P(t)+Bl\ge(B-0.26)l$, $|P'(t-l)-P'(t)|\le8l$, $j-N\ge1$ and $P'(t)\le0$. Thus
\begin{equation}
 \partial_t\log f_t(l)\ge
 -\frac{3}{0.65}-\frac{8}{2(B-0.26)}-\frac{1.20}{2}>-5.8 .
\end{equation}
Direct differentiation of $W$ gives the same bound on the $c$ portion. At $t=s$, use $P(s)>1.178$ and Eq.~\eqref{eq:num} to obtain
\[
 \int_0^h f_s(l)\,\dd l
 \le\frac{2\arcsin\sqrt{1.055/(1.178+0.866)}}{0.65^3\sqrt{B(B-0.26)}}<0.38 .
\]
The saving is therefore at most $5.8(0.38)(t-s)$. The additional travel from $s$ to $t$ and from $t-h$ to $s-h$ costs at least
\[
 \frac{1}{\sqrt{W(1)}}\left(\frac{\Delta}{st}
       +\frac{\Delta}{(s-h)(t-h)}\right)
 \ge\frac{2\Delta}{s\sqrt{W(1)}}>2.6\Delta,\qquad \Delta=t-s>0 .
\]
This exceeds any possible saving. When $t=s$ the original comparison is direct. These three endpoint bounds, together with the intermediate transit bounds, give Eq.~\eqref{eq:HZ}. A smaller cap than $\Bd$ gives a uniform strict loss on a positive interval of the departure from $Z$ compared with the cap $\Bd$. All other comparisons for $\Bd$ still apply to such a path, which proves the endpoint assertion of Theorem~\ref{th:time}.

\section{Interval verification and numerical methods}\label{app:interval}

\paragraph{From numerical evidence to a sign proof.}
A small residual at one sampled point cannot settle a strict inequality on a continuum. For each inequality we cover the required parameter domain by closed boxes. On each box an interval extension encloses the range of the expression, allowing for roundoff and quadrature error \citep{Moore2009}. A box passes a positive sign test only if its lower endpoint is strictly positive. Otherwise we refine it, remove it by a proved domain constraint, or leave the test unresolved. A sign test on a discretized curve alone would say nothing about competitors off that curve.

\paragraph{The inward-loop threshold.}

We verified Eq.~\eqref{eq:cert} and the signs used in Theorem~\ref{th:inward} with integer interval endpoints at scale $10^{-42}$, with outward rounding of arithmetic and square roots. The parameter boxes include the limits $k=0$ and $k=1/8$ for enclosure purposes. The physical theorem uses the open interval only.

At the lower allowance the sole candidate is $p_c=k$, and interval evaluation places $\Phi(\Bmin,k)$ strictly below zero. At the upper allowance we take $p_c=p_U$. For $0\le k\le0.09$ we check $v(p)^2p>k$ at $p=p_U-0.08$ and obtain a positive split angle for that trial. For $0.09\le k\le1/8$ the pure trial $p=p_U$ suffices. Two additional evaluations bracket the transition. At $\ell=0.36759687340$ the pure angle lies between $3.4109$ and $3.4111$ times $10^{-11}$ rad. At $\ell=0.36759687341$ it lies between $-3.8626$ and $-3.8624$ times $10^{-11}$ rad.

For the pure line the substitution $u=(v_c+t^2)/(1+t^2)$ removes the endpoint singularities. Split at $t=1$ and invert $t$ in the second integral. For the split angle use $u=v+(d_p-v)t^2$ on the initial piece, then subtract the interval $[v_c,d_p]$ from the full pure integral. Each reduced integral has a polynomial numerator and a positive polynomial under a square root. After mapping a subinterval to $[-1,1]$, write the denominator polynomial as $Q(\xi)=\sum_i q_i\xi^i$. Bisect until $\sum_{i>0}|q_i|2^i\le q_0/2$ holds with interval bounds. On the complex disk of radius two, $Q^{-1/2}$ is then analytic and bounded by $\sqrt{2/q_0}$. Cauchy's estimate bounds the omitted Taylor tail after degree $m$ on the unit interval by $2^{-m}\sqrt{2/q_0}$. Multiplying by the absolute coefficient sum of the numerator and the interval length encloses the integral remainder. Parameter boxes are subdivided until every required sign is strict. This computation verifies the stated signs, independently of floating-point maximization.

\paragraph{Independent numerical diagnostics.}
For decimal estimates we removed the endpoint square roots, applied 96-point Gauss--Legendre quadrature on regularized legs and solved the maximization in $p$ and the scalar equation~\eqref{eq:bin}. We checked examples at 21 caps by time integration with DOP853 \citep{Virtanen2020}. A Cartesian integration checks the releases in Section~\ref{sec:case}. A further test compares Eqs.~\eqref{eq:smallangle} and~\eqref{eq:local} with 48 short arcs at six frequency ratios, including $\eta=1/2$ and $0.99$. These comparisons test the implementation and the size of local errors. The sign proof above concerns the inequalities and transition bracket only. The following appendices specify separate enclosures for time comparisons.

\section{Comparison lemmas and the upper-cusp path}\label{app:upper}

\subsection{Radial stops and departure layers}

This appendix and the subsequent comparison appendices concern case A. In dimensionless time let $f(u,j)=1/(u^2\sqrt F)$. Write $J=P$ or $N$ and use $e=1$ or $-1$, respectively. In this case $P$ is strictly concave, $N$ strictly convex, $P'\ge-4k$, $N'\le0$, and $|c'|<1.688<\Bmin$. These facts follow from Appendix~\ref{app:time}. The admissible region between the two graphs is convex. A chord of admissible slope between different radial levels has $F>0$ in its interior and integrable endpoint singularities. Projection between the two endpoint cones alone suffices in Eq.~\eqref{eq:fast}, since the projected value lies between the chord and $c$.

We record three comparisons. First, a path from $P_a$ with $a\le s$ or from any $N_a$ reaching a larger coordinate $t$ must pay at least the cost of its left departure layer. Here a layer ends when the slope of magnitude $B$ directed towards $c$ first meets $c$, or earlier at a prescribed cutoff. As in Appendix~\ref{app:time}, use the total variation $d$ starting at $a$. We have $u\le a+d$ and $|j-J(a)|\le Bd$. The upper bound on $u^4F$ with this momentum constraint is nondecreasing in $u$ up to $a+d$ during the active layer. For a lower start with active upper bound $j=N(a)+Bd$, if this value is negative then $|j|\le1$. If positive and below $c$, $uj^2\le k^2/u^3<1$. For an upper start, $(a+d)[P(a)-Bd]^2\le1$ on the active portion since $aP(a)^2\le1$ and the product decreases while the momentum stays positive. Thus $\partial_u F\ge0$ at the constraining momentum. The unconstrained part uses $W'>0$.

Second, any crossing at $u$ with a right endpoint $J_b$, $u\le b\le t$, has
\begin{equation}
 |j(u)-c(u)|\ge[P(t)-B(t-u)-c(u)]_+ . \label{eq:rightcap}
\end{equation}
At $b$ this follows from $c(u)\ge c(b)$. For extension from $b$ to $t$, an admissible chord from smaller coordinate to an upper stop implies $P'(b)\le B$ by concavity. For a lower stop the chord implies $N'(b)\ge-B$ and hence $P'(b)=2c'(b)-N'(b)\le B$. Concavity then permits extension to $t$. Here and below a crossing can be selected in either time direction.

Combining the first two comparisons bounds the time from $P_a$ ($a\le s$) or $N_a$ to a largest attained stop at $t$ below by $C_B(J_a,P_t)$ whenever that edge is feasible. The departure comparison is used only until its restriction ceases to dominate. Subsequently the remaining layers must still be crossed, and Eq.~\eqref{eq:rightcap} gives the other restriction. For two upper endpoints the switch is the intersection of the two lines or an interval on $c$. For opposite endpoints the two active layers are disjoint. The result applies to $S\to P_t$ for any $t\ge s$.

Third, the left endpoint of a feasible fastest edge can be moved towards its right endpoint on the same chosen branch with a strict saving of time, as long as the intermediate choices are feasible. To prove this let $p=J(a)$, $m=1/B$, $d=B(u-a)$, $u=a+md$, $j=p-ed$. Differentiation of $u^4F(u,j)$ with respect to $a$ at fixed $d$ has the sign of
\begin{align}
 &a\sqrt{W(a)}\{4m-4ek-m(3u+2a)p^2+3eu^2(p+j)\}\nonumber\\
 &\hspace{12mm}+u\{u^2-em(u+a)p\}(1-ap^2) .
 \label{eq:leftcert}
\end{align}
The factor removed is positive for $a>\ell$, $d>0$. The interval test below verifies positivity when $e(u^2j-k)\ge0$. Consequently the time density in the translated left layer decreases. In differentiating the integral, the terms at the moving junction cancel by equality of the two densities, leaving an additional negative lower-limit term from translation. More explicitly, if a left layer has length $L$ and a continuous junction with the remaining graph, the derivative is $\int_0^L\partial_a f(a+l,J(a)-eBl)\,\dd l-f(a+L,J(a)-eBL)$. The rest of the projected graph is independent of $a$ at fixed $u$. Limits give the endpoint cases, including a saturated chord. For a fixed right endpoint, admissible left coordinates on a given branch form an interval by concavity or convexity and $P'\ge-4k$, $N'\le0$.

A chain whose stops all lie on one branch can now be shortened to at most two edges via its largest coordinate. Remove an intermediate stop lying between its two neighbours by the monotone projection. If it is a strict minimum of the three coordinates, the edge from that minimum to the larger neighbour can be shortened from the left to the other neighbour. The chord remains admissible by the preceding interval property, since both ends are on the same branch. This eliminates the strict minimum. Iteration leaves at most one interior maximum. When the original largest coordinate is an endpoint the result is a single edge.

\subsection{A lower stop followed by final circularization}\label{app:arrival}

For $y\ge z$ the fastest connection from $N_y$ to $G$ has cost $C_B(N_y,G)$ even when other radial stops are allowed. The departure comparison already covers the first restriction. Where the arrival restriction is active we have
\begin{equation}
 E(u)\le c(u),\qquad E(u)\le N(y)+B(u-y)\le B(u-z).
 \label{eq:ER}
\end{equation}
After the last inward crossing of such a layer an upper stop would force a transition $P_p\to N_w$ with $p,w\ge u$. If $p<w$ the bound $N(w)\le E(w)$ from convexity implies $P(p)\le E(p)$, impossible since $E(p)\le c(p)$. For $p>w$ concavity in $p$ rules out the transition if $P(1)-N(w)>B(1-w)$. It suffices to prove $E(u)<2k-N(u)$. For $u\le0.46$, Eq.~\eqref{eq:ER} gives $E(u)\le(u-z)/(1+z-2u)<0.05<2k$. For $u\ge0.46$, $c(u)\le c(0.46)<2k-N(0.46)$. The two restrictions therefore hold along the required final crossings. The case $y=z$ gives the optimal exit from the upper cusp.

We also use $C_B(P_a,G)$ for $\ell\le a\le0.452$ and $3\le B\le3.32$ whenever this chord is feasible. Here $N\le E$ throughout by convexity and $E(\ell)>P(\ell)$. The arrival layer has $u>0.60$, where the preceding exclusion with $E\le c$ applies. The upper start has $a<s$ and its departure layer is covered by the first comparison.

\subsection{Reduction of the incoming path}

Let $t\ge s$ be the largest coordinate before the designated upper cusp. If $P(t)\le B(t-z)$, the two comparisons from $S$ and $Z$ to $t$ give $[S,P_t,Z]_B$ as a lower bound. It is attainable for that $t$. The condition is possible precisely when $B\ge2$, with $t\ge t_B$ for $2\le B\le B_s$ and $t\ge s$ for $B\ge B_s$.

Otherwise $B<B_s$ and $P(t)>B(t-z)$. Consider the last transition from $P_p$ to $N_v$ before the cusp. Assign a stop at $\ell$ to the upper branch. A transition $p<v$ would imply $P(p)+Bp\le N(v)+Bv$. The left side is at least $P(\ell)+B\ell$. By convexity the right side is at most the larger of $N(\ell)+B\ell$ and $N(t)+Bt$. But
\[
 N(t)+B(t-\ell)<2c(t)+B(z-\ell)
 \le2c(s)+B_s(z-\ell)<P(\ell).
\]
Strict convexity excludes equality for an interior $v$. Thus $p>v$. Let $t'$ be the largest coordinate before that lower stop. Extending the right endpoint of the mixed chord to $t'$ gives $P(t')-N(v)\le B(t'-v)$. Since $P(t')>B(t'-z)$ this forces $v<z$. The all-lower chain from $N_v$ to $Z$ must reach an inner stop $N_h$, $h>z$. Its cost is at least $[N_v,N_h,Z]_B$. Convexity gives $N(h)+B(h-z)>0$ and hence $h>0.64$ for $B\le B_s$.

For $2\le B<B_s$ such an excursion costs at least $T_Z+2K(z,0.64)>131$ min including the exit to $G$, whereas $[S,U,Z,G]_2<124$ min. The two strict estimates are enclosed in the accompanying interval program. The detour therefore cannot improve on the best direct choice.

For $B<2$ rename $t'$ as $t$. A lower bound on the complete path is
\begin{equation}
 [S,P_t,N_v,N_h,Z,G]_B,\qquad
 P(t)-N(v)\le B(t-v),\qquad N(v)-N(h)\le B(h-v).
 \label{eq:long}
\end{equation}
For the middle edge $P_tN_v$, Eq.~\eqref{eq:rightcap} supplies its upper-end restriction. The $N_v$ restriction can only be active for $u<p$, since $N(v)+B(p-v)\ge P(p)$. On these layers the final mixed edge itself provides the required crossing. This argument permits earlier detours even to coordinates smaller than $v$. All edges in Eq.~\eqref{eq:long} are realizable.

For fixed $t,h$, increasing $v$ reduces both adjacent times by Eq.~\eqref{eq:leftcert}. The second constraint remains valid because $N'(v)<-B$ up to $z$. Thus choose the largest $v$, which saturates the first constraint. Necessarily $N(v)\le E(v)$, using the second constraint and convexity on $[h,1]$ (the entering chord gives $N'(h)\ge-B$). Direct substitution then gives
\begin{equation}
 0.428<v\le z,\qquad 0.929<t\le1,\qquad 0.933<h\le1 . \label{eq:smallbox}
\end{equation}
Indeed $N(0.428)>2(1-0.428)-1$, $P(t)+1\le2(1+t-2v)$ and $N(h)+2(h-z)>0$. Increasing $h$ to one preserves feasibility. With $h=1$, increasing $t$ along the saturated chord increases $v$ and preserves the other constraint. The derivative tests below show that these two changes minimize the total time. At $t=h=1$ the two adjacent slopes at the designated $Z$ equal $+B$. This proves the low branch in Eq.~\eqref{eq:upperall}.

\subsection{Derivative tests and reproducible enclosures}\label{app:cert2}

For a right endpoint $p=J(t)$ put $m=1/B$, $r=B(t-u)$, $j=p-er$ and
\[
 Q(r)=-2m-2ek+m(t+u)p^2+eu^2(2p-er),\qquad F=rQ .
\]
If the active layer ends at $r=R$, its contribution to the derivative of the complete dimensionless time with respect to $t$ is
\begin{align}
 D_e(t,m,R)&=\frac{1}{(t-mR)^2\sqrt{RQ(R)}}\nonumber\\
 &\quad+2m\sqrt R\int_0^1\frac{-2/u-Q_t/(2Q)}{u^2\sqrt Q}
 \bigg|_{r=Rw^2}\,\dd w .\label{eq:Dend}
\end{align}
Here $Q_t$ is at fixed $r,m$. This follows by translating the terminal interval, with the junction terms cancelling against the earlier portion. Differentiating in $R$ gives the sign of $(j-c)(J'(t)-eB)$, so $D_e$ decreases with $R$ while the terminal layer is active. We use this only on the inner ranges in Eq.~\eqref{eq:smallbox} or $t\ge s$.

The following three strict inequalities suffice. All times in the derivative tests are divided by $t_0$. For $p=P(t)$, let $R_c$ solve $p-R_c=c(t-mR_c)$ and $R_s=[B(t-s)+p-P(s)]/2$.
\begin{enumerate}
\item For $B\ge2$, $s<t\le1$, $P(t)\le B(t-z)$,
\[
 D_+(t,m,\min\{R_s,R_c\})+D_+(t,m,R_c)>0.
\]
The terms differentiate $C_B(S,P_t)$ and $C_B(Z,P_t)$, respectively. The test also covers $B\ge3$ without the chord condition, whenever the terminal layer is used as a lower derivative bound. As $t\downarrow s$ the first term tends to positive infinity. This selects the smallest permitted $t$.
\item For $0.933\le h\le1$ and $1/2\le m\le0.534$, $D_-(h,m,0.8)<0$. The layers ending at $N_h$ from either $N_v$ or $Z$ extend past $0.8$, since $N(h)+0.8<0$ and the opposing line meets the terminal one at $R=[B(h-v)+N(v)-N(h)]/2>0.8$ (use $v=z$ for $Z$). The same estimate holds for $z\le v\le0.445$. This proves strict decrease with $h$.
\item On Eq.~\eqref{eq:smallbox}, $1/2\le m\le0.534$ and $P(t)-N(v)=B(t-v)$,
\[
 D_+(t,m,R_s)+\frac{\dd}{\dd t}\bigl(C_B(N_v,P_t)/t_0\bigr)<0 .
\]
Here the two upper endpoint lines meet above $c$, and $v'=(P'(t)-B)/(N'(v)-B)$. For the mixed derivative use $u=v+(t-v)x$ and
\[
 \frac{F}{(u-v)(t-u)}=
 B^2u^2+B[P(t)+N(v)]u+\frac{\lambda-2k[P(t)-Bt]}{vt}.
\]
Differentiate under the integral at fixed $x$ after removing the endpoint factors. The other term depending on $v$ in Eq.~\eqref{eq:long} decreases by the left-layer comparison. This selects $t=1$.
\end{enumerate}

We verified Eq.~\eqref{eq:leftcert} by the integer interval arithmetic of Appendix~\ref{app:interval}. The boxes cover $a=\ell+\xi^2$, $0\le\xi\le0.76$, $0\le m\le0.534$ and $0\le d\le2$, discarding boxes outside the allowed domain or inactive layer. The range of $d$ covers the full momentum change up to $c$. Formula~\eqref{eq:barrier} avoids subtraction at $\ell$. For the positive and negative signs respectively, 768 and 257 positive boxes cover the active tests after subdivision.

For the endpoint derivatives we used IEEE binary64 arithmetic, enclosing each operation and square root by adjacent representable values. Fast-math transformations and fused contractions are disabled. For Eq.~\eqref{eq:Dend} we partitioned $[0,1]$ into 32 to 256 subintervals and summed interval ranges times widths. Both halves of the mixed integral use $x=w^2/2$ and $x=1-w^2/2$, respectively. The root $R_c$ is enclosed by monotone bracketing with independent interval endpoints for $p,t,m$. The cap interval includes $m=0$ by bounding the first positive term of Eq.~\eqref{eq:Dend} from below using the upper endpoint of $R$. In tests 1, 2 and 3 the respective numbers of accepted boxes were 3062, 512 and 12. Failed signs trigger bisection or a hard error at the depth limit. Coarse time separations are verified separately with 2048 subintervals. These are computer-assisted sign proofs. Floating-point searches independently test the predicted stops.

\section{Proofs of the limiting loop times}\label{app:looplow}

\subsection{Low-peak outward loop}

At the designated maximum $N_y$ one has $y>z$. A preceding upper stop $P_p$ with $p>y$ is impossible because $P(p)-B(p-z)\ge0$ whereas $N(y)-B(y-z)<0$. The last transition from the upper to the lower boundary before this maximum must therefore occur earlier. The proof of Eq.~\eqref{eq:long} still applies, with $v\le z$ (equality only at $B=2$). In particular the all-lower chain between $N_v$ and $N_y$ reaches a largest coordinate $h>0.933$. Its first edge leaving $v$ cannot go to smaller coordinates because $N'<-B$ there. A following upper stop immediately after $N_y$ is likewise impossible.

The adjacent inner endpoints $N_b$ on the two flanks lie at $b>y$. Convexity gives $N(b)\le E(b)$. Hence both flanks satisfy $j\le L_y^+$. A positive angle somewhere requires $y+n(y)/B<u_1$, or $y<y_0$, where $n=-N$. Since $N$ decreases, the root $y_0$ is unique and $y_0<0.445$ follows by substitution at $B=2$. No prograde dwell is available under this envelope. On $[y,u_1]$ it lies below $c$, as $u_1\le1/2$ and its maximum is at most $[B(1-z)-1]/2\le k$. The continuation to $G$ follows $E\le0$ after $u_1$. The whole envelope is the fastest graph for $N_yG$.

On $u\ge y>z$ the integrand $g$ increases with $j$. The greatest possible one-sided accumulated angle away from the turn, apart from the trivial zero at the turn, is bounded by the maximum of the primitive of $g(u,L_y^+)$ on the overlap. The primitive first decreases, then increases up to $u_1$, and then decreases. A transverse crossing thus requires $\Psi_B(y)>0$. If equality holds, any zero away from the turn requires both flanks to follow the envelope up to $u_1$ and both angular momenta to vanish at the crossing. For strict positivity the symmetric envelope gives a transverse zero on the increasing part.

At $y=z$ the integral is positive, and at $y=y_0$ it is negative. To prove strict decrease, the positive part shrinks and its integrand cannot increase as $y$ rises. On the negative part set $u=y+l$, $J=-n(y)+Bl$. The derivative of $-g(u,J)$ with respect to $y$ at fixed $l$ has numerator
\[
 n'(2u-\lambda+kJ)+J(1-uJ^2)
\]
over $F^{3/2}$. This numerator vanishes at $l=0$. Its $l$ derivative is $n'(2+kB)+B-J^3-3BuJ^2>0$ because $u\le1/2$ and $|J|\le -N(0.445)<0.123$. The lost angle therefore increases strictly. Endpoint regularization gives continuity. This proves uniqueness of $y_*$.

For any feasible $y$ the incoming and departing time is bounded below by
\[
 [S,P_t,N_v,N_h,N_y,G]_B .
\]
The first four stops follow the reduction of Eq.~\eqref{eq:long}, using the all-lower chain through its maximum. The final edge follows Appendix~\ref{app:arrival}. The same three derivative tests apply, including test 2 with $y<0.445$, so the least cost at given $y$ is $[S,U,N_{v_B},G,N_y,G]_B$. This choice supplies the symmetric flanks that also meet the angle requirement. By Eq.~\eqref{eq:leftcert} the cost decreases strictly up to $y_*$. The strict threshold prevents attainment. At fixed $y$ increasing $B$ raises both bounding lines on the open flank and extends the primitive to the new $u_1$. In particular $y_*$ increases, and the improving projections and left-layer comparison give the asserted strict decrease.

\subsection{The critical inward flank}

For case A the maximum-angle calculation gives the enclosures
\[
 3.00324064722<B_i<3.00324064724,\qquad
 0.62588654<p_i<0.62588657 .
\]
For completeness, in the notation of Appendix~\ref{app:angle} set $a_1=(1+Bv')/(2B)=-\delta'$. In $3\le B\le3.01$ a direct interval test on $0.357\le p\le0.700$, $0\le\xi\le\delta$ gives
\[
 Q>1.14,\qquad \delta f_{pp}<0.72a_1 f_p,\qquad Q_p-a_1Q_\xi<-1.04,\qquad Bv'<1 .
\]
The intervals have widths $0.007$ in $p$ and $1/8$ in $\xi/\delta$. The polynomial coefficients give $f_p,f_{p\xi}>0$. Thus $\delta f_p(p,\delta t^2)$ decreases with $p$, while $v'f(p,\delta)$ increases. The scaled derivative $\sqrt{\delta}\,\partial_p\Phi$ has only one zero. Interval bisection isolates this zero. Evaluation there gives the opposite signs of the maximum at the two caps above. In particular $v_i=v(p_i)\simeq0.43190852<z$ and $p_0<p_i<p_c$.

For example, the derivative bounds use $49\times8=392$ boxes. At the two quoted cap endpoints, in increasing order, the maxima satisfy
\[
 -4.331<10^{12}M_k(3.00324064722)<-4.325,\qquad
 5.797<10^{12}M_k(3.00324064724)<5.806 .
\]
Although both angles in radians are extremely small, each interval excludes zero. Strict monotonicity then gives the bracket for $B_i$ independently of any floating-point root estimate.

Consider a sequence of transverse loops with $B\downarrow B_i$. By the angular comparisons in Appendix~\ref{app:angle}, each one-sided angle is at most $M_k(B)\to0$ and their sum is zero, including any negative dwell. The strict loss comparison forces $y\to1$. Lower-branch starts below $z$ are bounded by the $p_0$ trial in this parameter range. Lower starts at or above $z$ are bounded by the pure trial or by upper starts with $p\ge P(z)>p_i$. All have a uniform gap from the unique maximum. Thus the adjacent outer stops on both sides must approach $V$. The crossing coordinate tends to $v_i$, since omitting any fixed initial positive portion of the maximizing graph gives a strict angular loss.

On compact subintervals of $(v_i,1)$ the momentum graphs are equi-Lipschitz and bounded. Any uniform subsequential limit is bounded above by the limiting envelope. A strict deficit on an open portion where the envelope is positive costs a positive angle by the upper-start comparison. A strict deficit in the negative portion increases the unavoidable loss. Thus the limit agrees with $H_{p_i}$ throughout the interior. Positivity of the time integrand and restriction to compact subintervals give a lower limit of at least $2T[H_{p_i}]$ for the pair. This argument allows different controls on the two sides.

For outer stops $P_v$ near $V$ the direct chords $SP_v$ and $P_vG$ have strict slope slack. Appendix~\ref{app:arrival} gives the fastest final leg. For the initial connection, split at the largest coordinate $t\ge s$. Both ends admit the departure comparison. The result is bounded below by $[S,P_t,P_v]_B$. Its derivative with respect to $t$ is bounded below by test 1 of Appendix~\ref{app:cert2}, since the second terminal layer ends at or before $R_c$. Here $B\ge3$, and the chord from $P_v$ stays feasible as $t$ increases. Hence $t=s$ minimizes this expression. This proves the lower bound in Eq.~\eqref{eq:innertime}.

For the upper bound retain $V$, use both copies of the critical graph and project the two free connectors at the larger cap. Their cost decreases strictly. Choose a smooth nonnegative bump supported in the positive part with $u>z$, away from the switch and endpoints. Add a sufficiently small multiple on both copies to respect the new slope limit. By Eq.~\eqref{eq:gj} the signed half-angle becomes positive, and the extra time can be made smaller than the connector saving. The crossing is transverse and the added time tends to zero with the cap increment. This proves Theorem~\ref{th:innerlimit}. In minutes the three costs in that formula are approximately $52.339518$, twice $57.030001$, and $52.746395$.

\section{Comparison proofs for attained loop minima}\label{app:attained}

\subsection{The outward loop above the first jump}

Take $2<B\le2.4$. Let $P_p\to N_v$ be the last change of branch before or at the designated maximum $N_y$. Assign $\ell$ to $P$. We first exclude two possible detours.

The adjacent inner stops on the flanks give $y<0.465$. Indeed an upper stop $P_b$ with $b>y$ implies $P(1)-N(y)\le B(1-y)$ and hence $y\le w_B<0.452$. With two lower stops the bound by $E$ on both sides gives $N(y)+B(1-y)>1$, by the same positive-momentum requirement as in Appendix~\ref{app:looplow}. The function on the left is decreasing and its value at $0.465$ is smaller than one.

If $p<v$, then $P(p)+Bp\le N(v)+Bv$. Convexity on $[\ell,1]$ gives $P(p)+Bp\le B-1$, since $P+B u$ increases and $N(\ell)=P(\ell)$. This forces $p<0.425<z$. The same convexity on $[\ell,0.84]$ gives $v>0.84$. If instead $p>v$ and $v<z$, the all-lower chain from $N_v$ to $N_y$ must first move to an inner stop $N_h$ with $h>0.84$. Indeed $N'<-B$ up to $z$, and $N(0.84)+B(0.84-z)<0$. Both detours cost at least
\[
 K(s,z)+K(z,0.84)+K(0.465,0.84)+K(0.465,1)>126\ {\rm min}.
\]
This exceeds $T_2$.

In the remaining case $p>v\ge z$. Let $t$ be the largest coordinate before reaching $N_v$. The comparisons leading to Eq.~\eqref{eq:long} and Appendix~\ref{app:arrival} bound the time below by $[S,P_t,N_v,G]_B$. Feasibility gives $P(t)-N(v)\le B(t-v)$, so $t>0.914$. Increasing $v$ to the unique value saturating this inequality decreases the cost, and $v\le w_B$. Along the saturation curve $v$ increases with $t$. Derivative test 3 of Appendix~\ref{app:cert2} also holds for $0.914\le t\le1$, $z\le v\le0.452$, $2\le B\le2.4$. Thus the first two costs decrease with $t$. The third decreases by Eq.~\eqref{eq:leftcert}. This proves the lower bound $R_o(B)$, with strict comparison unless $t=1$ and $v=w_B$. At equality the incoming mixed chord must start at $U$, since decreasing its upper coordinate breaks feasibility. The final graph must be the time projection from $N_{w_B}$ to $G$. The strict velocity comparison excludes any additional traversals. The projected time $R_o$ is continuous and strictly decreasing, since the old endpoints remain feasible at larger cap and both costs adjacent to $N_{w_B}$ decrease when this stop moves right. Its limit at two is $T_2$.

The incoming chord and departing graph agree from $w_B$ up to $\xi_B$, where their common momentum is $k$. The projection on the departing graph never reaches $c$. Both momenta pass once from negative to positive before $\xi_B$. After $\xi_B$ the sum of their angular densities stays strictly positive. In the part with $E<0$ this follows by squaring, since $J_B+E=2k$ and
\[
 2u-\lambda+J_BE=2u-\lambda+k^2-B^2(u-\xi_B)^2>0
 \qquad(\xi_B\le u<1).
\]
The quadratic is concave, positive at $\xi_B$ and zero at one. Thus a transverse crossing occurs precisely if $L(B)>0$. Equality gives a meeting only at zero radial velocity.

For the sign test use $w=w_B$ as parameter, $B=[P(1)-N(w)]/(1-w)$. We obtain $\dd L/\dd w<0$ on $[z,0.452]$ by differentiating the regularized integrals with interval arithmetic. On the full chord put $x=(u-w)/(1-w)$ and use the two substitutions in Appendix~\ref{app:cert2}. On the outgoing pieces put $u=w+(\xi_B-w)a^2$ and $u=1-(1-\xi_B)a^2$ for $0\le a\le1$. The derivative test uses four parameter boxes with 128 integration intervals. Direct enclosures with 32768 intervals give opposite signs at $w=0.4503$ and $0.4507$, with $2.37<B_*<2.39$. The extended time derivative test above uses ten accepted boxes. The lower bound for the detours uses 2048 integration intervals per term.

It remains to decide equality at $T_*$. Replace $U$ by $P_t$ with $t=1-\delta$ and use the saturated mixed chord to its corresponding lower stop, followed by the fastest graph to $G$. The time is $R_o(B)+O(\delta)$ uniformly near $B_*$. All junctions vary smoothly after endpoint regularization. The angular sum up to $t$ is
\[
 L(B)+a(B)\sqrt{\delta}+O(\delta),\qquad a(B)>0 .
\]
Indeed the two full integrals change by $O(\delta)$, but the outgoing arc loses its final negative-angle interval of length $\delta$ in $u$ at a simple endpoint. Since $P(t)-B(t-u)>J_B(u)$ the positive derivative on the final overlap persists. The common initial interval still has a single sign change. At $B=B_*$ this gives an approaching sequence of transverse loops. At $B=B_*+\rho$, $\rho>0$, take $\delta=C\rho^2$ with $C$ sufficiently large. The gain in angle covers the $O(\rho)$ deficit. The time saving in $C_B(S,U)$ alone is at least a positive constant times $\rho$, by strict improvement on a fixed subinterval of its active layer. The remaining two costs cannot increase. This gives times below $T_*$ at caps arbitrarily close to $B_*$. It proves the open peak infimum at this deadline.

\subsection{An inward branch with a saturated chord}

Let $3.20\le B\le3.32=:\bar B$. For clarity write $d=d_B$ and $V=P_d$ in this proof. Let $N_y$ be the designated minimum and $J_v$ an adjacent outer stop on either side. The retrograde loss argument applies with $B$ in this range. Indeed $N(0.71)+\bar B(0.71-z)<0$ forces $y>0.71$. Then $N(y)+By\le B-1$ by convexity, and the bound $j\le E$ applies. The monotonicity of the loss in Eq.~\eqref{eq:mBy} still holds since $1/B>k$. The identity for $n-yn'$ is positive here. We now bound the four successive pieces of a general flight, allowing the adjacent stops and controls to differ.

\paragraph{Excluding lower starts at or inside the rest radius.}
Suppose $J_v=N_v$, $v\ge z$. Then $x\ge v$ and the positive part of the angular integral is bounded by the one starting at $Z$ with graph $\min\{\bar B(u-z),\bar B(1-u)-1\}$. This follows from $N(v)\le0$ and monotonicity of $g$ at $u\ge z$. The loss is at least $m_{\bar B}(1)$, so the entire one-sided angle is at most the integral of that graph from $z$ to one. This integral is less than $-0.19$ radians.

For the opposite flank the angle is less than $0.18$ radians. To see this, if the exterior stop is at $v<z$ one may start the positive comparison at $z$ with ordinate $P(z)$, because $x\ge z$. If it is on the upper branch at $v\ge z$ then $v\le d$. In either case the positive-angle bound of Appendix~\ref{app:positive} applies at $\bar B$ with an upper start. A lower start at $v\ge z$ has just been handled. On the upper part with $P\le E$ one has $P'>6>B$, excluding a prograde dwell. The two enclosures below rule out closure. The remaining possible starts are $P_v$ with $v\le d$, or $N_v$ with $v<z$.

\paragraph{Upper starts.}
For an upper start the free initial connector costs at least $C_B(S,V)$. Indeed, split at the largest coordinate $t\ge s$ to obtain $[S,P_t,P_v]_B$. The chord $SP_v$ is feasible, as is seen first at $v=\ell$ and then by shortening. Chords to $P_t$ remain feasible for increasing $t$. Derivative test 1 puts the minimum at $t=s$ as in Appendix~\ref{app:looplow}. Shortening from $v$ to $d$ gives the assertion. For the final connector the arrival argument of Appendix~\ref{app:arrival} applies unchanged. Here $E(\ell)>P(\ell)$ and the arrival restriction is active only above $0.60$. Thus the final connector costs at least $C_B(V,G)$.

For the flank ending at $N_y$, choose the largest feasible $v$ at fixed $y$ by Eq.~\eqref{eq:leftcert}. The chord is then saturated and its endpoints satisfy
\begin{equation}
 p=P(v),\quad h=N(y),\quad p+Bv=h+By,\qquad
 \frac{\dd y}{\dd p}=\frac{1+Bv'(p)}{B+N'(y)} .
 \label{eq:innsat}
\end{equation}
The relation implies $y>0.82$, by convexity and $N(0.82)+\bar B(0.82-\ell)<p_0$. Both endpoints move to larger coordinates as $p$ increases. The dimensionless chord time decreases with $p$ up to the endpoint $y=1$. To verify the sign use $u=v+(y-v)x$ and
\[
 \frac{F}{(u-v)(y-u)}=
 B^2u^2-B(p+h)u+\frac{\lambda-2k(p+Bv)}{vy}.
\]
Differentiate the regularized integral at fixed $x$, using Eq.~\eqref{eq:innsat}. Its derivative is less than $-0.007$ by the enclosure below. This gives $C_B(V,G)$ as a lower bound on this flank as well.

\paragraph{Lower starts beyond the rest radius.}
An outer stop $N_v$ with $v<z$ costs too much time. For the free connection to $S$, follow the path from $N_v$ to its largest coordinate $t\ge s$. For a flank ending at $N_y$ use $t=y>0.71$, and for the free connection to $G$ use $t=1$. Relax the cap to $\bar B$ and cut the time comparison at $x_0=1/2$.

From $v$ to $x_0$ apply the departure comparison, using the centre after the active layer. Translating the left endpoint to $z$ can only decrease this lower bound. The proof of Eq.~\eqref{eq:leftcert} applies with a fixed cutoff and no right constraint. If the translated layer ends at the cutoff before reaching the centre, the upper-limit term is again negative. At $z$ the line stays below $c$ up to $x_0$. For the remaining layers to $t$ use Eq.~\eqref{eq:rightcap} on the free connection to $S$ and the actual endpoint cone on a monotone flank to $N_y$. On the free connection to $G$ the arrival comparison of Appendix~\ref{app:arrival} applies at $\bar B$, since $E(\ell)>P(\ell)$ and the active layer lies above $0.60$. This gives a time lower bound
\begin{equation}
 t_0\left[\int_z^{x_0} f(u,\bar B(u-z))\,\dd u
       +\int_{x_0}^t f(u,j_e(u))\,\dd u\right],\qquad
 \begin{cases}
 j_+=\max\{c,P(t)-\bar B(t-u)\},\\
 j_-=\min\{c,N(t)+\bar B(t-u)\}.
 \end{cases}\label{eq:cut}
\end{equation}
The first sign gives more than $47.70$ min, the second more than $48.90$ min. At $B=3.20$ the respective comparison costs $C_B(S,V)$ and $C_B(V,G)$ are below $47.65$ and $48.87$ min. They decrease strictly as $B$ increases by projection and shortening, since $d_B$ increases. This excludes a time advantage from either lower start.

Adding the four comparisons proves Eq.~\eqref{eq:inwardshort}. The angular integral of the saturated chord $VG$ is positive throughout the indicated range. The symmetric return therefore gives a transverse crossing. Equality requires a saturated chord and hence cannot hold at any smaller cap. This also proves the inverse relation at the long endpoint of the interval.

\paragraph{Reproducible enclosures.}
We use the arithmetic of Appendix~\ref{app:cert2}. At $\bar B$ we enclose the angle of the lower trial from $Z$ by subtracting the initial straight part of $E$ from its full angle and adding the rising part. For the upper trial we perform the same replacement for $p_0\le p\le P(d_{\bar B})$, in 38 accepted boxes. Six boxes give a positive lower bound on the chord angle throughout the cap range. Seven accepted boxes in $(p,B,y)$ verify the derivative sign in Eq.~\eqref{eq:innsat}, discarding boxes inconsistent with that equation. In Eq.~\eqref{eq:cut} substitute $u=t-(t-x_0)a^2$ on the right. Where the active restriction is uncertain take the larger upper bound on $F/(t-u)$ to bound the time from below. Adaptive subdivision of $t$ gives 391 and 1620 accepted boxes for the two signs. The time comparisons use the unrounded interval endpoints.

\section{Supporting comparisons and verification}\label{app:map}
\subsection{Why a finite list of exterior orders suffices}
The following details specify the dependence of Theorem~\ref{th:curves} on the supporting proofs. Fix the two exterior stops and the marked loop. The free connectors to $S$ and $G$ have no angular constraint. At fixed $B$ and an upper time $H$, consider any mixed edge at $a<t$. Its endpoint separation gives
\[
 \sqrt{W(t)}/t+\sqrt{W(a)}/a
 \le (B+\|c'\|_\infty)(t-a).
\]
Since $W$ increases, this edge takes at least $t_0(t-a)/(t^2\sqrt{W(t)})\ge t_0/(B+1.688)$ in case A. Thus the number of mixed edges on the connectors is bounded by $H(B+1.688)/t_0$. Between mixed edges a same-branch chain reduces to at most two edges by Appendix~\ref{app:upper}. With the endpoints fixed a minimizing connector now follows by compactness, dropping collapsed edges and applying Fatou's inequality to noncollapsed projections. Its internal minima of $u$ have a saturated mixed neighbour. A junction that continues in the same radial direction can be removed by mixing with the chord on the combined interval, preserving a regular crossing under a small perturbation. No time bound independent of $B$ is needed.

In the two short-time ranges the adjoining loop stops must remain free during this step. Applying the last and first mixed-transition comparisons of Note II gives the orders in Table~\ref{tab:words}. A string lists consecutive radial stops, and the designated $Y$ is inserted between the prefix and suffix. Each letter $P$ or $N$ has its own radial coordinate. Endpoints reachable in either assignment at $\ell$ are covered by taking both descriptions. Repeated coordinates are permitted as limits. Equality of consecutive coordinates alone never establishes a strict loop.
\begin{table}[htb]
\caption{Templates after shortening the free connectors. Row order is the numbering of the prefixes and suffixes in Note III. The counts refer to combinations before the angular and time tests.}\label{tab:words}
\centering\small\medskip
\begin{tabular}{@{}clll@{}}
\toprule
 & Prefixes ending before $Y$ & Suffixes after $Y$ & Count\\
\midrule
Outward & $S,\ SP,\ SN,\ SPN,$ & $G,\ PPG,\ PNG$ & $7\times3=21$\\
 & $SPPN,\ SNN,\ SPNN$ & &\\
Inward & $S,\ SP,\ SN,\ SPN,$ & $PG,\ PPPG,\ PPNG,\ NG$ & $8\times4=32$\\
 & $SNN,\ SPNN,\ SNNN,\ SPNNN$ &&\\
\bottomrule
\end{tabular}
\end{table}

The list controls the search after replacing free connectors. It does not bound all minimizing sequences. On an attained solution the open crossing property additionally allows the adjacent minima to be moved. It is this stronger fact that gives the smaller switch count.

\subsection{Comparison steps behind the two reduced formulas}
For the outward orders with $B>B_*$ the one-stop prefix $S$ and the prefixes ending on $N$ are ruled out by the time cuts and the negative-ramp bounds of Note III. For example, with a lower neighbour $N_h$, a positive angular contribution on the overlap requires the two slope cones to leave a positive portion. Integrating the two forced negative ramps gives a time cost plus an angular deficit. The latter has to be paid at a bounded angular speed. For two upper neighbours the extra upper excursion or mixed transition supplies a separate terminal delay. The tests use different estimates on $B\le8$ and on $1/B\le1/8$. The surviving order is $S,P_p,Y,G$. On this order a priced left-layer comparison moves $y$ to the saturated value $w(p)$. Its derivative is bounded above by the larger of the derivatives for $\beta=0$ and the ceiling, by convexity of the endpoint comparison in price. Both are negative. This is the step that forces the incoming chord used in Eq.~\eqref{eq:continuation}.

For the inward orders with $B>B_e$, first discard the eight exits through $N$. Of the remaining 24 combinations, the two longer suffixes have an extra terminal excursion or an extra mixed delay. The seven other prefixes can be bounded by a direct priced entry. In the remaining order $S,Y,P_v,G$, the derivative comparisons first move $v$ to the mixed intersection with the cone from $Y$, then move $y$ to 1. Note III treats the one-sided derivative at the active intersection. The resulting $S,G,P_d,G$ gives Eq.~\eqref{eq:inend}. Dropping the angular constraint on both legs at the outset would invalidate these comparisons.

Pairing the seven prefixes with the three suffixes for an outward loop gives 21 orders. For an inward loop the corresponding product is $8\times4=32$. Supplementary Note III groups these orders by the branches adjacent to the loop. The dependencies of the proof are as follows.
\begin{enumerate}
\item Notes I and II shorten the connectors and exclude attainment for the orders with an open endpoint. The cap-lowering argument controls the inverse deadline problem. For the inward branch the comparisons separate the low-cap and high-cap regimes. Ten cap subdivisions cover the intermediate test. The outward estimates bound the cost of excursions that bypass the candidate stops.
\item Note III uses time and angle bounds for each surviving pair of neighbouring stops. Where the angular constraint is active a multiplier gives a lower bound for the sum of flank times. The scalar reduction requires both a lower bound for every order and a sequence satisfying the original strict constraints.
\item In Note IV the upper limits for the bracket in $x^2$ are $.08,.20,.45,.80,1.04,1.80$ on successive cap intervals with endpoints $B_*,2.8,4,7,11,15,\infty$. The last limit can be tightened to $\min(1.80,.075B)$. The signs of $\mathcal D'$ at the two ends are opposite. The interval disjunction at each point is $\mathcal D'\ne0$ or $\mathcal D''>0$, with both one-sided tests at a change of formula. Thus each zero crosses upwards and the zero is unique. Convexity on the entire bracket is unnecessary and would fail for some caps. The angle and competing-interface tests select between the two rows in Eq.~\eqref{eq:outend}. The wider domain is excluded by a separate time bound.
\item Note V analyzes switches, local expansions and the two loss angles. The small brackets for $B_c$, $B_e$ and the symmetry and angle tests use regularized Taylor bounds. In particular $3.11842988230<B_c<3.11842988260$ and $9.31155082880<B_e<9.31155082920$.
\item Note VI examines specified families of orbits. Notes VII--X add comparisons with alternative orders in the domains of Section~\ref{sec:competition}. In Note X the contraction tests are local. The signs on the continuous strip and the lower bounds on alternative orders are separate tests.
\end{enumerate}

\subsection{Numerical and logical qualifications}
The supplementary notes use local notation. In their multiplier calculations the symbol $\eta$ or $\alpha$ may stand for the price of angular displacement. Here $\eta$ always denotes the frequency ratio and $\beta$ the multiplier. Notes I and II treat attained solutions. Notes III and IV resolve the remaining limiting times in case A, summarized in Eqs.~\eqref{eq:poswhole} and~\eqref{eq:negwhole}.

An interval computation certifies the implemented inequality under its stated arithmetic assumptions. Its use also requires an analytic derivation of the comparison, domain coverage and recovery at any open endpoint. The sign tests use integer intervals or IEEE binary64 with outward enlargement, square roots, no fused contraction and no reassociation. The numerical root finders and propagation tests are independent consistency checks on formulas. Floating-point signs of time differences at computed ties are not used to identify the minimizer. In particular an upper route at equality in Eq.~\eqref{eq:competition} is recorded as attaining, even if the approximate residual is slightly negative.

\Needspace{12\baselineskip}
\phantomsection
\end{document}